\documentclass[fleqn,usenatbib]{mnras}

\usepackage{newtxtext,newtxmath}

\usepackage[T1]{fontenc}

\DeclareRobustCommand{\VAN}[3]{#2}
\let\VANthebibliography\thebibliography
\def\thebibliography{\DeclareRobustCommand{\VAN}[3]{##3}\VANthebibliography}

\usepackage{graphicx}	
\usepackage{amsmath}	
\usepackage{orcidlink}
\usepackage{tablefootnote}
\usepackage{caption}
\usepackage{upgreek}
\usepackage{multicol}
\usepackage{multirow}
\usepackage{longtable}
\usepackage{booktabs}
\usepackage{array}
\usepackage{supertabular}
\usepackage{pdflscape}

\newcommand{\magphys}{{\sc magphys}}
\newcommand{\halpha}{H$\alpha$}
\newcommand{\hbeta}{H$\beta$}
\newcommand{\nii}{[N\,{\sc ii}]}
\newcommand{\oiii}{[O\,{\sc iii}]}

\newcommand{\kms}{km\,s$^{-1}$}

\usepackage{pifont}
\usepackage{xcolor}
\usepackage{placeins}

\newcommand{\cmark}{\ding{51}}
\newcommand{\xmark}{\ding{55}}

\DeclareCaptionLabelFormat{notes}
{%
    #1 Notes}

\title[KAOSS NIR-spectroscopy of ALMA SMGs]{The KMOS+ALMA Observations of Sub-mm Sources (KAOSS) Survey: Testing the Link Between High Redshift Submillimetre Galaxies and Local Massive Early-types}

\author[D.\,J.\ Taylor et al.]
{\parbox[h]{\textwidth}{
D.\,J.\ Taylor,$^{1}$
A.\,M.\ Swinbank,$^{1}$\thanks{E-mail: a.m.swinbank@durham.ac.uk} 
Ian Smail,$^{1}$
U.\ Dudzevi\v{c}i\={u}t\.{e},$^{2,3}$
J.\,E.\ Birkin,$^{4}$
Fang Xia An,$^{5}$
Scott C.\ Chapman,$^{6,7,8,9}$ 
Chian-Chou Chen,$^{10,11}$
C.\,J.\ Conselice,$^{12}$
J.\,S.\ Dunlop,$^{13}$
D.\ Farrah,$^{14}$
B. Gullberg$^{2,3}$
J.\,A.\ Hodge,$^{15}$
Zefeng Li,$^{1}$
Y.\ Matsuda,$^{16}$
A.\ Puglisi,$^{17}$
E.\ Schinnerer,$^{18}$
Kai Wang,$^{1}$
R.\ Wang,$^{19}$
\& P.\,P.\ van der Werf.$^{15}$
}
\vspace*{6pt}\\
$^{1}$Centre for Extragalactic Astronomy, Department of Physics, Durham University, South Road, Durham DH1 3LE, UK \\
$^{2}$DTU-Space, Elektrovej, Building 327, 2800 Kgs. Lyngby, Denmark\\
$^{3}$Cosmic Dawn Center (DAWN), Copenhagen, Denmark\\
$^{4}$Department of Physics and Astronomy and George P.\ and Cynthia Woods Mitchell Institute for Fundamental Physics and Astronomy, Texas A\&M University, US\\
$^{5}$Yunnan Observatories, Chinese Academy of Sciences, Kunming 650216, People's Republic of China\\
$^{6}$Department of Physics and Atmospheric Science, Dalhousie University, Halifax, NS, B3H 4R2, Canada\\
$^{7}$NRC Herzberg Astronomy and Astrophysics, 5071 West Saanich Road, Victoria, BC, V9E 2E7, Canada\\ 
$^{8}$Department of Physics and Astronomy, University of British Columbia, Vancouver, BC, V6T 1Z1, Canada\\
$^{9}$Eureka Scientific Inc., Oakland, CA 94602, USA\\
$^{10}$Academia Sinica Institute of Astronomy and Astrophysics (ASIAA), No. 1, Sec. 4, Roosevelt Road, Taipei 106319, Taiwan \\
$^{11}$East Asian Observatory, 660 N. A'ohoku Pl., Hilo, HI 96720, USA \\
$^{12}$Jodrell Bank Centre for Astrophysics, University of Manchester, Oxford Road, Manchester M13 9PL, UK\\
$^{13}$Institute for Astronomy, University of Edinburgh, Royal Observatory, Edinburgh, EH9 3HJ, UK\\
$^{14}$Department of Physics and Astronomy, University of Hawaii at Manoa, 2505 Correa Rd., Honolulu, HI 96822,USA\\
$^{15}$Leiden Observatory, Leiden University, PO Box 9513, NL-2300 RA Leiden, The Netherlands\\
$^{16}$National Astronomical Observatory of Japan, 2-21-1 Osawa, Mitaka, Tokyo 181-8588, Japan\\
$^{17}$School of Physics and Astronomy, University of Southampton, Highfield, Southampton SO17 1BJ, UK\\
$^{18}$Max–Planck–Institut fur Astronomie, Konigstuhl 17, D-69117 Heidelberg, Germany\\
$^{19}$Kavli Institute for Astronomy and Astrophysics, Peking University, Haidian District, Beijing 100871, People’s Republic of China
}

\date{Accepted ----. Received ---; in original form ----.}
\pubyear{2026}

\begin{document}
\label{firstpage}
\pagerange{\pageref{firstpage}--\pageref{lastpage}}
\maketitle

\begin{abstract}
We present near-infrared spectroscopy from VLT/KMOS of 88
ALMA-identified submillimetre galaxies.  These lie at a median redshift of
$z$\,$=$\,2.2\,$\pm$\,0.1 and multi-wavelength spectral energy
distribution fitting indicates median star-formation rates and stellar
masses of 215\,$\pm$\,17\,${\rm M}_\odot$\,yr$^{-1}$ and
$10^{11.1 \pm 0.1}$\,M$_\odot$, placing
them at the massive end of the star-forming main sequence.
Their ionised gas has a median FWHM of
480\,$\pm$\,30\,km\,s$^{-1}$, confirming these are massive
star-forming systems which exhibit a diverse range of rest-frame
$H$-band morphologies as seen in a subset with {\it JWST} imaging.
Multi-wavelength diagnostics indicate that $\sim$\,20\,per cent of
this emission-line-selected sample show evidence for hosting an AGN.
Among the star-formation-dominated sources, the [N\,{\sc
    ii}]/H$\alpha$ strong-line diagnostic yields a median metallicity
of 12\,+\,$\log(\mathrm{O/H})$\,$=$\,8.66\,$\pm$\,0.02
($\sim$\,0.9\,$Z_\odot$), indicating chemically mature systems that
lie firmly within the ISM grain-growth regime, in agreement with their
dust-to-gas ratios.  The trends of metallicity with gas fraction
(estimated from both CO and dust mass) are in agreement with
 models including moderate feedback in high-mass halos.
Combining the stellar masses with their dynamics, the
submillimetre galaxies lie on the local Faber-Jackson relation for massive early-type galaxies, while their near-solar metallicities are also consistent with those of
this chemically enriched local population.  These results indicate that submillimetre galaxies possess the properties expected of local early-type progenitors, with a volume density at $z\sim$\,2 sufficient to account for the entire local population of massive early-type galaxies.
\end{abstract}


\section{Introduction}

In recent decades, a population of highly obscured, dusty star-forming
galaxies (DSFGs) has been revealed using (sub)millimetre facilities,
initially with the Submillimetre Common-User Bolometer Array (SCUBA)
on the James Clerk Maxwell Telescope
\citep[e.g.,][]{Smail_1997,Barger_1998,Hughes_1998,Eales_1999}, and
subsequently with more sensitive instruments such as SCUBA2
\citep{Holland13}, NIKA2 \citep{Adam18} and the Atacama Large
Millimeter/submillimeter Array (ALMA). These high-redshift ($z \sim
$\,1--5) systems, commonly referred to as submillimetre galaxies
\citep[SMGs;][]{Blain_2002,Casey_2014,Hodge_2020}, are characterised by infrared
luminosities $L_{\rm IR} \gtrsim 10^{12}$\,L$_\odot$ and
star-formation rates $\gtrsim $\,100\,M$_\odot$\,yr$^{-1}$, placing
them among the most vigorously star-forming systems that have ever
existed.

Numerical simulations suggest that SMG-like systems could potentially
be formed in massive, gas-rich galaxies sustained by continuous gas
accretion \citep[e.g.,][]{Narayanan_2015,McAlpine_2019}. 
However, different simulations display varying degrees of
success in reproducing the observed properties of SMGs and the broader galaxy
population at high redshift. For example, \citet{Lovell_2021} show that {\sc simba}
overpredicts the bright-end submillimetre number counts, with
disagreements becoming more pronounced at high flux densities, while
\citet{Hayward_2021} show that {\sc IllustrisTNG} underpredicts the
bright-end counts, a trait it shares with the {\sc eagle} simulation
\citep{Schaye_2015,McAlpine_2019}.  These  studies
underline the potential importance for constraining galaxy formation
models of massive dusty star-forming galaxies at $z\gg $\,1.

There are a range of observational  properties of 
SMGs which can be used to constrain theoretical galaxy formation models, beyond simple submillimetre counts. 
For example, surveys of molecular
gas in SMGs indicate substantial gas reservoirs
\citep[e.g.,][]{Bothwell_2013,Birkin_2021,Liao_2024, McKay26}, broadly
consistent with those needed to support their high star-formation rates, although inferred gas
fractions vary significantly depending on the adopted conversion
factors and sample selection, complicating comparisons to model predictions.  

Gas-phase metallicities
offer another route to compare to models, as well as providing
an empirical window into the evolutionary state of  SMGs.  Recent spectroscopic studies have demonstrated near-solar or
super-solar abundances in SMGs at $z \sim $\,2
\citep[e.g.,][]{Shapley_2020,Sanders_2021}, including new measurements with
{\it JWST} by \citet{Gillman_2026}, which all suggest that
substantial metal enrichment has already occurred in these systems.   However, the observational samples remain small and so provide only weak constraints on models.

The extent of the star-formation activity within these
systems also constrains the processes
driving the strong star formation and rapid enrichment in these systems. High-resolution submillimetre
imaging shows that the star formation within SMGs is strongly concentrated  in a compact, highly-obscured component \citep[e.g.,][]{Simpson_2015,Ikarashi_2015,Hodge_2016,Hodge_2019,Gullberg_2019,Puglisi_2021,Tadaki_2023}. But whether this is driven by secular processes in a  smoothly accreting gas disc or from mergers remains an open question.  Indeed, very high-resolution ALMA and \emph{JWST} observations show a diversity of dust and gas morphologies and dynamics in the SMG population, with a significant fraction of disc-like systems, with bars and ordered kinematics, although a non-negligible fraction also display apparently major merger features, especially in the more active systems \citep[e.g.,][]{Hodge_2016,Gullberg_2019,Zavala_2018,Lelli_2021,Birkin_2024,Gillman_2024,McKay25,McKinney25}.   

The evolutionary endpoint of SMGs is still an open question. Their
co-moving number densities, stellar masses, star-formation timescales,
and clustering properties have all been suggested as consistent with those
expected for the progenitors of massive local early-type galaxies
\citep[e.g.,][]{Swinbank_2006,Hickox_2011,Simpson_2014,Miettinen_2017,Dudzeviciute_2020,Wilkinson21}.
This connection is further supported by their  high
central stellar densities \citep[e.g.,][]{Hodge_2016,Smail_2023,Li26}, and
dynamical masses \citep[e.g.,][]{Birkin_2024,Amvrosiadis_2025}.  In
this framework, the rapid, dust-obscured star formation in SMGs builds
the majority of the stellar mass in what will become present-day
massive early-type galaxies, before feedback quenches star formation
and the system relaxes into a spheroidal form. However, a direct
comparison of the chemical enrichment, dust content, gas reservoirs,
and kinematics of SMGs with the properties expected for early-type
galaxy progenitors has been limited by the lack of large samples with
simultaneous constraints on all of these quantities.

The KMOS+ALMA Observations of Submillimetre Sources (KAOSS) survey was
designed to address some of these limitations by obtaining
near-infrared integral-field spectroscopy for a large sample of
ALMA-identified SMGs.   Previous IFU studies of SMGs were
limited to individual sources or small samples \citep[e.g.,][]{Swinbank_2005,Swinbank_2006,Alaghband_2012,Harrison_2012,Menendez_2013,Olivares_2016,Chen_2020}.  The new KAOSS observations provide precise
spectroscopic redshifts,  measurements of restframe optical emission-line
properties and ionised gas kinematics across a sample of $\sim$\,100 SMGs.

\citet{Birkin_2024} presented the analysis of the resolved kinematics
for a subset of 27 galaxies from early observations for the KAOSS survey.  They found that the
velocity fields in roughly two thirds of these resolved sources could
be modelled by disc-like kinematics and were rotationally dominated,
with the remainder either pressure-supported or chaotic.  They derived
typical dynamical masses within a $\sim$\,15\,kpc diameter aperture of
$\sim$\,10$^{11}$\,M$_\odot$ and showed that the kinematics of these
systems broadly follow the $z\sim$\,0 stellar Tully-Fisher relation
and that their baryonic and dynamical masses are consistent with a
model where they evolve into massive, early-type galaxies at the
present day.

This work presents an analysis of the full KAOSS survey, combining
spectroscopic measurements with multiwavelength constraints to
investigate their star-formation activity, gas kinematics, and
interstellar medium properties. The aim is to place SMGs in the
context of other high-redshift galaxy populations and to assess their
links to potential descendant populations at $z\sim$\,0.  The paper is
structured as follows. Section~\ref{sec:sample} details the sample
selection, observations, and data reduction of KAOSS SMGs.
Section~\ref{sec:analysis} describes the analysis including line
identification, spectral fitting, redshift measurements, and
determination of kinematics, gas-phase metallicities, stellar, dust,
and gas masses. Section~\ref{sec:results_discussion} explores the
implications of these results for SMG evolution, and
Section~\ref{sec:conclusions} summarises the findings.

We assume a flat $\Lambda$CDM cosmology with $\Omega_{\rm m} =
$\,0.32, $\Omega_\Lambda = $\,0.68, and $H_0 =
$\,67\,km\,s$^{-1}$\,Mpc$^{-1}$ \citep{Planck_2018}. All magnitudes
are on the AB system \citep{Oke_1983}, and a \citet{Chabrier_2003}
initial mass function (IMF) is assumed.

\section{Sample, Observations and Data Reduction}
\label{sec:sample}

%
%
\begin{figure}
\centering
	\includegraphics[width=1\columnwidth]{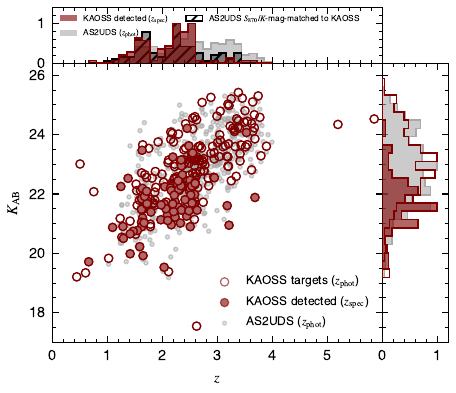}
    \caption{$K$-band magnitude versus redshift of the KAOSS targets
      and those with reliable spectroscopic redshifts (${\rm SNR} >
      $\,3), compared to the distribution of SMGs from the AS2UDS
      survey (\citealt{Dudzeviciute_2020}).  The AS2UDS sample is
      restricted to sources with $K_{\rm AB} \leq $\,26\,mag and
      $z=$\,1--4 to provide a consistent comparison.  The plot also
      show the redshift and $K$-band magnitude distributions of the
      KAOSS SMGs with reliable redshifts and the corresponding
      distributions for AS2UDS in the top and right panels,
      respectively.  In addition the top panel shows the photometric
      redshift distribution of a subset of AS2UDS sources that has
      been matched in 870-$\mu$m flux density and $K$-band brightness
      to the KAOSS sources with reliable redshifts to illustrate the
      influence of the emission line coverage of KMOS on the KAOSS
      redshift distribution.  The right panel show the distribution of
      $K$-band magnitude for the full KAOSS sample, the subset with
      measured redshifts and the purely submillimetre-selected AS2UDS
      sample.  Each distribution is normalised to its peak bin to
      compare relative shapes.  }
    \label{fig:sample}
\end{figure}

\subsection{Sample selection}

The ESO/VLT KAOSS Large Programme (ESO Programme ID: 1103.A-0182) was
designed to target the rest-frame optical emission of 394
ALMA-identified SMGs in three well-studied extragalactic fields: UDS,
GOODS-S/ECDFS, and COSMOS. The parent sample is drawn from five
complementary ALMA 870-$\upmu$m surveys, all selected in the same
submillimetre band but differing in area coverage and depth:

\begin{enumerate}
    \item[{\bf AS2UDS}] \citep{Stach_2019}: ALMA 870-$\upmu$m
      follow-up of 716 sources from the 0.96-deg$^2$ SCUBA-2 Cosmology
      Legacy Survey \citep[S2LCS,][]{Geach_2017} 850-$\mu$m map of the
      UKIDSS Ultra-Deep Survey (UDS) field, yielding 707 SMGs with a
      median continuum sensitivity of $\sigma_{870} \sim
      $\,0.25\,mJy\,beam$^{-1}$ at $\sim$\,0.3\,arcsec resolution.

    \item[{\bf ALESS}] \citep{Hodge_2013}: ALMA 870-$\upmu$m study
      of the $\sim$\,0.25-deg$^2$ 850-$\mu$m LABOCA Extended
      \textit{Chandra} Deep Field-South (ECDFS) Submillimetre Survey
      (LESS; \citealt{Weiss_2009}), at a typical sensitivity of
      $\sigma_{870} \sim $\,0.4\,mJy\,beam$^{-1}$ and
      $\sim$\,1.6\,arcsec resolution.

    \item[{\bf BASIC}] \citep{Cowie_2018}: ALMA 870-$\upmu$m
      observations of 850-$\mu$m SCUBA-2 sources in the
      $\sim$\,0.05-deg$^2$ GOODS-S field with a typical sensitivity of
      $\sigma_{870} \sim $\,0.3\,mJy\,beam$^{-1}$ at
      $\sim$\,0.5\,arcsec resolution.

    \item[{\bf AS2COSMOS}] \citep{Simpson_2020}: pilot ALMA follow-up
      of the 182 brightest sources from the 1.6-deg$^2$ S2COSMOS
      850-$\mu$m SCUBA-2 map \citep{Simpson_2019}, resolving these
      into 260 individual SMGs at $\sim$\,0.8\,arcsec resolution and a
      typical sensitivity of $\sigma_{870} \sim
      $\,0.1\,mJy\,beam$^{-1}$.

    \item[{\bf A$^{3}$COSMOS}] \citep{Liu_2019}: analysed all
      available ALMA archive observations in the COSMOS field,
      providing a uniformly reduced catalogue of $\sim$\,700
      ALMA-detected galaxies at $z\sim$\,0.5--6.  The heterogeneous
      nature of the archival data means that the source selection,
      passbands, sensitivities and angular resolutions vary across the
      catalogue.
\end{enumerate}

The primary selection criteria for KAOSS targets were an ALMA
870-$\upmu$m detection and a near-infrared counterpart with
$K_\mathrm{AB} \lesssim 25$, the latter imposed to improve the
probability of detecting rest-frame optical emission lines within the
KMOS $H\!K$-band coverage ($\sim$\,1.5--2.4\,$\upmu$m), which allows
observation of one or more of \halpha, \hbeta,
\nii$\lambda\lambda$6548,6583, and \oiii$\lambda\lambda$4959,5007
across $z \sim $\,1.2--3.8 (covering the redshift range where the bulk of the SMG population are expected to lie, e.g., \citealt{Dudzeviciute_2020}). No photometric redshift cuts or {\sc
  magphys}-derived property selections were applied, ensuring that the
KAOSS sample is not biased toward any particular physical parameter
regime beyond the 870-$\mu$m and $K$-band limits.  

An additional three pointings from a pilot programme (ID: 0101.A-0871)
comprising 27 KAOSS sources previously analysed by \citet{Birkin_2024}
are included here and reanalysed self-consistently.  The survey also
includes a subset of 21 targets in COSMOS  identified through
machine-learning association with SCUBA-2 sources by \citet{An_2018,An19}, which are
included as filler targets. These
 were included to improve the efficiency of the COSMOS
observations given the relatively low surface density of (typically
bright) ALMA-identified SMGs in COSMOS. The selection
function for these sources differs from the main catalogue and their
properties should be interpreted with caution, although only two of
these sources make it through to the final sample with reliable
redshifts (MLCOS850.0572.4 and MLCOS850.0794.1).   

The target list for KAOSS comprises 394 submillimetre sources: 249 in
UDS, 74 in ECDFS/GOODS-S, and 71 in COSMOS.  Figure~\ref{fig:sample}
shows the $K$-band magnitude and redshift distribution of the KAOSS
targets.   Of the 394, 373 are  ALMA-identified SMGs and the remaining 21 targets in the COSMOS field are photometrically-identified candidate SMGs from \citet{An19}.

\subsection{KMOS observations}
\label{sec:kmos_obs}

The total KMOS observing time used for KAOSS was
$\sim$\,250\,hrs, using the $H\!K$ grism, providing continuous
wavelength coverage from $\sim$\,1.46--2.45\,$\upmu$m at a spectral
resolution of $R \sim $\,1800.

Targets were observed in object--sky nodding mode (ABAABA
sequences), with dedicated sky exposures at an offset position to
permit accurate sky emission subtraction. For a subset of targets in
lower density regions an alternative beam-switching strategy was
adopted, alternating pairs of IFUs between science targets and nearby
sky positions. Individual observation blocks (OBs) were typically
$\sim$\,1\,hr in duration, with individual targets integrated on
average for a total of $\sim$\,5\,hr.  A subset of 23 sources were
observed in multiple (overlapping) pointings, increasing their total
exposure time to a maximum of 19\,hr.

Observations were taken in queue mode during 2018--2022, enabling
execution under the atmospheric conditions required by the
programme. The observations were obtained predominantly under ESO
weather grades A and B, with a median seeing of 0.73\,arcsec (16$^{\rm
  th}$--84$^{\rm th}$ centile range of 0.53--1.00\,arcsec) and a
median airmass of 1.24 (and range of 1.1--1.6).

\subsection{Data reduction}
\label{sec:reduction}

Raw data were reduced using the ESO Recipe Execution Tool
\citep[EsoRex][]{ESO_2015}, producing reconstructed data cubes sampled
at a pixel scale of 0.1\,arcsec\,pixel$^{-1}$ and flux calibration
applied via standard star zeropoints obtained during
observations. Residual sky emission was removed using {\sc zap}
\citep{Soto_2016}, an enhanced principal component analysis
sky-subtraction tool adapted for KMOS (Mendel et al., in prep.), using
a central mask radius of 0.8\,arcsec chosen to optimise
signal-to-noise. Individual exposures were then combined using
\texttt{kmos\_combine} with median stacking.

Observations from individual OBs were aligned and stacked by fitting a
two dimensional Gaussian profile to the continuum of a bright
reference source. In $\sim$\,75 per cent of pointings, a dedicated
reference star was placed on one of the IFUs.  In the remaining
pointings, the brightest continuum-detected target was used to
register the IFUs.  The median shift between pointings across all
OBs was 0.2 arcsec.

\section{Analysis}
\label{sec:analysis}

\subsection{Spectral line identification}
\label{sec:line_id}

Spectroscopic emission lines were identified through an iterative
procedure.  Firstly, one-dimensional spectra were extracted from
circular apertures of radius 0.3\,arcsec (0.5\,arcsec for sources
without detectable continuum), centred on the peak continuum spaxel
(averaged over 1.5--1.7\,$\upmu$m and 2.0--2.2\,$\upmu$m). 

In addition each three-dimensional IFU cube was reformatted into a
two-dimensional wavelength-versus-spatial-pixel image by flattening
the spatial dimensions. This allows the identification of emission
lines which appear as coherent features across multiple spatial
pixels.  This procedure was applied to both the median-combined and
mean-combined OB stacked cubes.

%
%
\begin{figure*}
    \centering
    \includegraphics[width=1\linewidth]{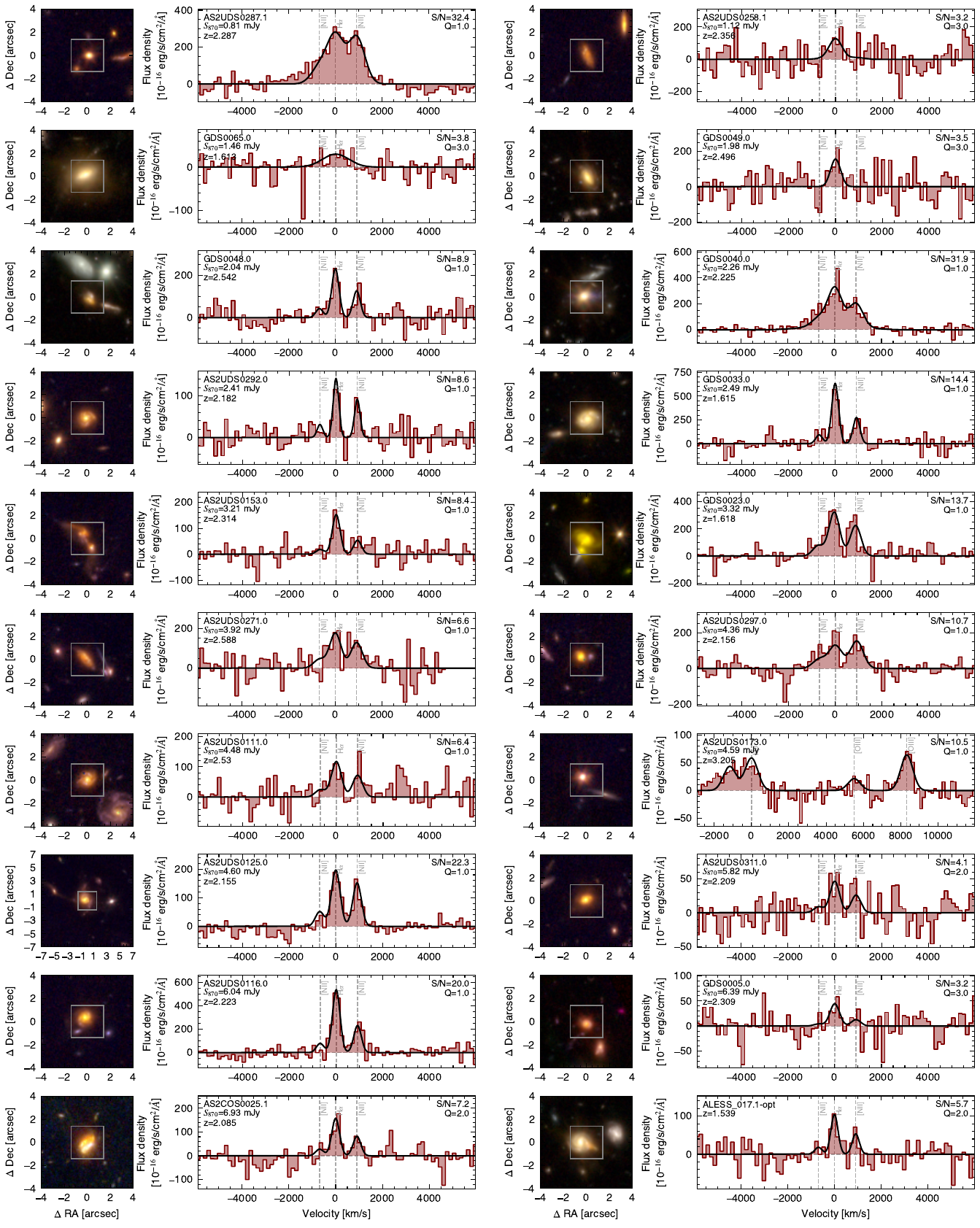}
\caption{Example KMOS spectra and {\it JWST}/NIRCam images of 20 KAOSS
  SMGs with reliable redshifts (emission line ${\rm S/N} > 3$), sorted by increasing
  870\,$\upmu$m flux.\protect\footnotemark[2] The panels show the
  continuum-subtracted integrated KMOS spectra extracted using
  optimised apertures. Key emission lines are marked by dashed lines
  and solid curves show the best-fitting H$\alpha$+[N\,\textsc{ii}] or
  H$\beta$+[O\,\textsc{iii}] models.  IDs, 870-$\mu$m flux densities,
  spectroscopic redshifts, S/N, and quality flags are listed in the
  spectral panels.  Alongside these are the corresponding {\it JWST}
  thumbnails using F090W+F115W+F150W as blue, F277W+F356W as green,
  and F444W as red, with the KMOS IFU footprint indicated by a white
  box.  Each panel is $8''\times8''$ apart from AS2UDS0125.0 which is
  $14''\times14''$ to show its interacting companion.}
    \label{fig:kaoss_jwst_spectra1}
\end{figure*}

The visual inspection was performed primarily on the
median-combined stacked cubes, with the corresponding mean-combined
stacks consulted where necessary. Detections were assigned quality
flags: $Q = 1$ (confident, emission detected in both two- and
one-dimensional spectra); $Q = 2$ (clear emission in one- and two-
dimensional spectra, but uncertainty in the line identification); $Q =
3$ (weak line).  Where independent archival redshift information
confirmed the identification, values of $Q = 1.1$, 2.1, or 3.1 are
used.

Probable emission lines were initially identified in the spectra of
121 of the 394 KAOSS SMGs ($\sim$\,31 per cent). Of these, 36 were
classified as $Q = 1$(.1), 42 as $Q = 2$(.1), and 43 as $Q =
3$(.1). This modest detection rate likely reflects a combination of
sensitivity limits, the redshift windows accessible within the $H\!K$
band, and the heavy dust obscuration that can suppress rest-frame
optical emission even in strongly star-forming galaxies.

Figure~\ref{fig:kaoss_jwst_spectra1} shows a representative subset of
20 KAOSS SMGs which have archival {\it JWST}/NIRCam imaging.  These
illustrate the spectra, and revealing a range of rest-frame optical
morphologies from compact systems and mergers to disc-like galaxies.

\subsection{Spectral analysis}
\label{sec:spectral_analysis}

Emission lines were modelled with Gaussian profiles plus underlying
continuum to derive line fluxes and signal-to-noise, redshifts, and
kinematic properties. For spectra with H$\alpha$ detections, we
simultaneously fit H$\alpha$ and [N\,{\sc
    ii}]$\lambda\lambda$6548,6583, while for [O\,{\sc iii}] detections
we simultaneously fit H$\beta$ and [O\,{\sc
    iii}]$\lambda\lambda$4959,5007.  Within each fitted species, all lines share
a common redshift and full width at half maximum (FWHM), and flux
ratios for the doublets were fixed to their theoretical values, with
[N\,{\sc ii}]$\lambda6583$/[N\,{\sc ii}]$\lambda6548 =$\,2.94 and
[O\,{\sc iii}]$\lambda5007$/[O\,{\sc iii}]$\lambda4959 = $\,2.98
\citep{Osterbrock_1981}.

Given the potential for broad emission lines, two models were
considered for H$\alpha$: (i) a single  component with FWHM
$\lesssim $\,5000\,\kms, and (ii) a combined narrow and broad
component, with the former constrained to FWHM $\lesssim
$\,5000\,\kms.  The preferred model was selected using the Bayesian
Information Criterion \citep[BIC;][]{Schwarz_1978}, penalising the
additional free parameters in the two-component model.

Wavelength-dependent weights were applied during fitting to account
for atmospheric absorption and residual sky emission
features. Signal-to-noise ratios (S/N) were estimated both from the
improvement of the Gaussian fit over a continuum-only model and
independently from the median flux within the line relative to the
local noise, scaled by the number of contributing spectral bins.

Based on visual inspection, we impose an additional quality cut for
our final KAOSS sample requiring a combined signal-to-noise ratio for
any detected lines of ${\rm S/N} > 3$ or $Q<3$. This yields 88 SMGs
with reliable redshifts, including 35 $Q=1$(.1), 36 $Q=2$(.1), and 19
$Q=3$(.1), which form the basis for subsequent analyses.  The derived
spectroscopic redshifts are used to constrain the spectral energy
distribution (SED) modelling and enable stacking analyses of
emission-line ratios.  The emission line properties, including line
identifications, redshifts, and signal-to-noise measurements for the
KAOSS SMGs are provided in Table~\ref{tab:kaoss_redshifts} and example
spectra and best-fitting emission-line models are shown in
Figure~\ref{fig:kaoss_jwst_spectra1}.  The full set of spectra for all
SMGs with measured redshifts is shown in
Figure~\ref{fig:kaoss_all_spectra}.

The spectral fitting of twelve SMGs did not reliably decompose the
H$\alpha$+[N\,{\sc ii}] line complex due to low [N\,{\sc ii}]
signal-to-noise, producing [N\,{\sc ii}]/H$\alpha \lesssim 0.02$.  for
these sources $3\sigma$ upper limits on [N\,{\sc ii}]/H$\alpha$ are
reported. One of these, A3COS\_z12\_18, has an extremely broad
H$\alpha$ profile (FWHM \,$\sim $\,4000\,km~s$^{-1}$) so the H$\alpha$
and [N\,{\sc ii}] contributions cannot be robustly separated.  We
therefore do not measure a [N\,{\sc ii}]/H$\alpha$ ratio or limit for
this source.

Since the multiwavelength SEDs of the SMGs in this sample have been
previously studied, we note that the comparison of the spectroscopic
redshift measurements to the photometric redshift estimates from
AS2UDS \citep{Dudzeviciute_2020}, AS2COSMOS \citep{Simpson_2020}, and
the {\it JWST} Advanced Deep Extragalactic Survey (JADES,
\citealt{Robertson26}) for 75 KAOSS SMGs yield good agreement, with
$\Delta z / (1 + z_{\rm spec}) \sim 0.008$.

The median submillimetre flux density for the spectroscopic KAOSS
sample is $S_{870}=$\,3.3\,$\pm$\,0.4\,mJy with a 16$^{\rm
  th}$--84$^{\rm th}$ centile range of 1.8--5.8\,mJy.  Around
$\sim$\,75 per cent of the spectroscopic sample lie below the knee of
the submillimetre counts at $S_{870}\sim$\,5\,mJy, rising to
$\sim$\,80 per cent for those with H$\alpha$ detections.\footnote{Using the results from  \citet{McKay26}, we estimate that a KAOSS-sized 12-m ALMA spectroscopic survey in bands 3 and 4 would require an on-sky exposure time of $\geq$\,250\,hrs, similar to the KMOS allocation, but would yield a line detection rate around twice that of KAOSS.}

\subsection{Physical properties from SED fitting}
\label{sec:magphys}

For the KAOSS spectroscopic sample, we model the
multi-wavelength SEDs to constrain their  physical properties
(such as stellar and dust masses, star-formation rates, etc) using the
Multi-wavelength Analysis of Galaxy Physical Properties
(\textsc{magphys}) code \citep{daCunha_2008,daCunha_2015}.  {\sc
  magphys} includes energy balance between the optical and
far-infrared and its performance on large samples of SMGs has
previously been extensively tested 
(\citealt{daCunha_2015}; see also \citealt{Dudzeviciute_2020}).  For both consistency and
comparison with \citet{Dudzeviciute_2020} we adopt the same model
assumptions, although we note that fixing the redshifts at the
spectroscopic values in the SED fitting removes degeneracies between
redshift, dust attenuation, and star-formation history, improving
constraints on the derived physical parameters.  The SED fitting also
provides an independent consistency check on the association of the
spectroscopic redshifts to the photometric counterparts.

Multi-wavelength photometry spanning the optical to far-infrared was
compiled from the AS2UDS and AS2COSMOS parent catalogues
\citep{Dudzeviciute_2020,Simpson_2020}, supplemented in ECDFS/GOODS-S
with {\it JWST}/NIRCam photometry from the JADES survey
\citep{Robertson26} and shallower optical/near-infrared imaging from
the Multiwavelength Survey by Yale-Chile (MUSYC)
\citep{Cardamone_2010} when necessary (see \citealt{Simpson_2014}).

In the SED fitting, we follow \citet{Dudzeviciute_2020} and adopt
wavelength-dependent prescriptions for photometric non-detections. For
optical and near-infrared bands, we assign flux densities of $0 \pm
3\sigma$, where $\sigma$ corresponds to the local photometric
uncertainty.  At longer wavelengths ($\lambda \gtrsim 10\,\upmu$m),
where these far-infrared-bright sources are expected to lie close to
the confusion limit, we instead adopt $1.5 \pm 1.0\sigma$.  We
additionally impose a minimum fractional uncertainty of 10 per cent on
all flux densities to prevent individual measurements from dominating
the $\chi^2$ minimisation.

%
%
\footnotetext[2]{The H$\alpha$ detection for ALESS017.1-opt is for an
  optically-bright galaxy at $z=$\,1.539 \citep{Danielson_2017},
  associated with a {\it Chandra} X-ray source
  \citep{Wang_2013}, which lies $\sim$\,0.8\,arcsec to the east
  of the bright submillimetre   source ALESS017.1 ($S_{\rm 870\mu m}=$\,8.8\,mJy)
  at $z=$\,2.574 \citep{Westoby_2026}, 
    visible as the red extension in
  Figure~\ref{fig:kaoss_jwst_spectra1}.
  Nevertheless, ALESS017.1-opt is also
  detected by ALMA with $S_{\rm 870\mu m}=$\,0.55\,$\pm$0.15\,mJy
  \citep{Westoby_2026} and so is included in the sample.}
\setcounter{footnote}{2}

%
%
\begin{figure}
    \centering
    \includegraphics[width=\columnwidth]{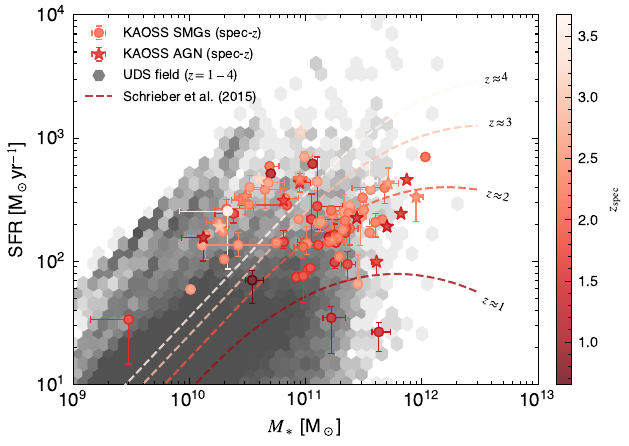}
\caption{Star-formation rate versus stellar mass from
  spectroscopically constrained, multi-wavelength \textsc{magphys} SED
  fitting of the KAOSS SMGs. We compare the KAOSS SMGs to a $K$-band
  selected sample of $z = $\,1--4 field galaxies with photometric redshifts in the UDS field
  (hex-bins, grey scale clipped at 1\,$\sigma$) from
  \citet{Dudzeviciute_2020}.  KAOSS SMGs are coloured by their
  spectroscopic redshifts as indicated by the colour bar, and compared
  to the $z \sim$\,1--4 main-sequence relations from
  \citet{Schreiber_2015}, shown as dashed lines.  Potential AGN-host SMGs are
  flagged.}
    \label{fig:main_sequence}
\end{figure}

We used {\sc magphys} to model the SEDs of the sample of KAOSS SMGs
with reliable redshifts, fixing the spectroscopic redshifts during the
fitting procedure. The model SED fits provide good fits to the multiwavelength
photometry at the spectroscopic redshifts, providing additional evidence that the
measured redshifts correspond to the SMGs. The resulting SEDs and {\sc magphys} best
fit models for every source in the sample are shown in
Figure~\ref{fig:kaoss_seds}, while the inferred physical properties
from the models are summarised in Table~\ref{tab:kaoss_redshifts}.

The distribution of SED-based star-formation rates and stellar masses
are shown in Figure~\ref{fig:main_sequence}.  The KAOSS SMGs with
spectroscopic redshifts have a median star-formation rate of SFR\,$=
215 \pm 17$\,M$_\odot$yr$^{-1}$ (16$^{\rm th}$--84$^{\rm th}$
percentile range 95--430\,M$_\odot$yr$^{-1}$).  There are relatively
few systems with SFR\,$\lesssim$\,50\,M$_\odot$yr$^{-1}$ reflecting
the typical submillimetre flux density limits of the parent ALMA
surveys, while there are only three sources with 
SFR\,$\sim$\,700\,M$_\odot$yr$^{-1}$ due to the low surface
density of bright submillimetre galaxies, coupled with the aim of maximising the multiplex benefit of KMOS in the survey by focusing on deeper submillimetre fields with the 
corresponding higher source surface densities.  The median stellar mass of
the sample is $\log_{10}(M_\ast/$M$_\odot) = 11.1 \pm 0.1$ (16$^{\rm
  th}$--84$^{\rm th}$ percentile range 10.4--11.5).  The median dust mass  is $\log_{10}(M_{\rm dust}/$M$_\odot) = 8.77 \pm 0.05$ (16$^{\rm
  th}$--84$^{\rm th}$ percentile range 8.49--9.11).

The stellar masses and star-formation rates  of
the KAOSS SMGs place them amongst the most massive and strongly star-forming
galaxies at $z \sim $\,1--4.
Figure~\ref{fig:main_sequence} also compares the KAOSS SMGs to the
evolving main-sequence relation from \citet{Schreiber_2015}. This shows
that the majority of KAOSS SMGs are consistent with the main sequence
at their respective redshifts, this is particularly true of the SMGs
with stellar masses of $M_\ast \gtrsim$\,10$^{11}$\,M$_\odot$.  This
behaviour agrees with previous ALMA studies which show that many SMGs
fall at the massive, dusty end of the main sequence rather than
forming a distinct starburst population
\citep[e.g.,][]{daCunha_2015,Dudzeviciute_2020}. In contrast most of
the lowest mass (and typically slightly higher redshift) systems have
star-formation rates that place them above the main sequence at their
redshifts.

\subsection{Spectroscopic incompleteness}
\label{sec:incompleteness}

To understand the spectroscopic completeness of the KAOSS sample we compare the derived properties of the sources with spectroscopic redshifts to those where we were unable to derive a redshift, where the latter rely on photometric-redshift fits \citep{Dudzeviciute_2020,Robertson26,daCunha_2015,Simpson_2020}.
The KAOSS targets without a spectroscopic redshift have median 870-$\mu$m flux densities, star-formation rates and stellar masses which are consistent with those with redshift identifications:  $S_{\rm 870\mu m}=$\,3.7\,$\pm$\,0.2\,mJy,  SFR\,$= 260$\,$\pm$\,30\,M$_\odot$yr$^{-1}$ and $\log_{10}(M_\ast/$M$_\odot) = 11.0$\,$\pm$\,0.1.  However, they are fainter in the $K$-band, $K=$\,22.79\,$\pm$\,0.12 compared to $K=$\,21.67\,$\pm$\,0.09, lie at higher redshifts, $z=$\,2.58\,$\pm$\,0.04 against $z=$\,2.22\,$\pm$\,0.06,   and have higher inferred dust extinction, $A_V=$\,2.59\,$\pm$\,0.07 versus $A_V=$\,2.24\,$\pm$\,0.05.   The latter  differences are as expected as  all three factors influence the detectability of bright emission lines in the $H\! K$ grating's wavelength coverage -- with the $K$-band brightness being the most significant  (hence longer integrations would have increased the redshift yield).

We note that there is a slightly stronger bias against  higher-$A_V$ galaxies at $z>$\,2.6 where redshift measurement relies on the detection of [O{\sc iii}], rather than H$\alpha$ at $z\lesssim$\,2.6. The median $A_V$ for [O{\sc iii}]-detected sources is $A_V=$\,2.31\,$\pm$\,0.19, while the targetted SMGs at  $z>$\,2.6 without line detections have $A_V=$\,2.73\,$\pm$\,0.09. In contrast, for the 
H$\alpha$ detected sources at $z\sim$\,1.2--2.6 the median dust extinction is $A_V=$\,2.24\,$\pm$\,0.06,  with the target galaxies without line detections in this photometric redshift range having $A_V=$\,2.50\,$\pm$\,0.08.    The influence of this bias can be seen in the comparison of the  $z>$\,2.6 tail in the KAOSS
sample  with the $S_{870\mu m}$/$K$-matched sample from AS2UDS in Figure~\ref{fig:sample}, as discussed in Section~\ref{sec:spectroscopic_properties}.

Overall, the KAOSS spectroscopic sample appears to be broadly representative of the $K\lesssim$\,23 faint submillimetre population, but with a bias against more obscured sources at $z>$\,2.6.

\subsection{Emission-line properties}
\label{sec:emission_lines}

The [N\,{\sc ii}]$\lambda6583$/H$\alpha$ emission line ratio is a
widely used diagnostic of the physical conditions within the ionised
interstellar medium \citep[ISM, e.g.,][]{StorchiBergmann94}.  For
star-forming systems the ratio can be used to trace the metallicity of
the ISM.  However, harder ionising radiation associated with AGN or
fast radiative shocks can elevate the [N\,{\sc ii}]/H$\alpha$ ratio
relative to that produced by H\,{\sc ii} regions \citep{Kewley_2001,
  Kewley_2013, Newman_2014}, forming the basis of classical optical
diagnostic diagrams \citep{Baldwin_1981, Kewley_2001}.  Moreover, the
[N\,{\sc ii}]/H$\alpha$ line ratio is subject to degeneracies with ISM
pressure, and evolving excitation conditions at high redshift, which
can elevate [N\,{\sc ii}]/H$\alpha$ even in the absence of AGN
activity \citep{Erb_2006, Kewley_2013, Steidel_2014,LeReste26}.

The [N\,{\sc ii}]/H$\alpha$ line ratios of KAOSS SMGs
(Table~\ref{tab:kaoss_redshifts}) span a wide range, from $\sim
$\,0.1--1.6, suggesting genuine variations in chemical enrichment and
photoionisation conditions.  The median ratio is [N\,{\sc
    ii}]/H$\alpha = 0.61\pm0.06$, with a significant number of sources
in the range [N\,{\sc ii}]/H$\alpha \sim $\,0.8--1.2.  The median is
consistent with previous measurements for massive, metal-rich
star-forming galaxies and SMGs at $z \sim$\,1--3
\citep[e.g.,][]{Swinbank_2004, Swinbank_2006,Erb_2006}.

As we show below, the ranges in line ratios even in SMGs that host an
AGN underline both the fact that the presence of an AGN does not
necessarily lead to a correspondingly high ratio for the
source-integrated [N\,{\sc ii}]/H$\alpha$ emission (likely due to high
extinction for some of these AGN), but also that elevated
\nii/\halpha\ ratios observed in many star-formation-dominated SMGs
($\sim$\,30 per cent are consistent within 1-$\sigma$ with [N\,{\sc
    ii}]/H$\alpha$\,$=$\,1) are potentially a consequence of genuine
chemical enrichment.

In addition to constraining ionisation conditions, the emission-line
velocity profiles reflect the kinematic state of the ionised gas,
tracing  gravitational motions, turbulence, and potential outflows. We
therefore characterise the kinematic properties of the KAOSS SMGs
using the FWHM of the H$\alpha$ emission line.  Line widths are
determined from Gaussian profile fits to the H$\alpha$+[N\,{\sc ii}]
emission in the best-fitting models described in
Section~\ref{sec:spectral_analysis}.  For sources where the preferred
model includes both narrow and broad H$\alpha$ components, we adopt
the FWHM of the narrow component for this analysis.  The measured
FWHMs are corrected for instrumental broadening and are expressed as
velocities in the rest frame of each galaxy
(Table~\ref{tab:kaoss_redshifts}).

The KAOSS SMGs have a median line width and bootstrap uncertainty of
FWHM \,$\sim 480\pm30$\,km\,s$^{-1}$ (16$^{\rm th}$--84$^{\rm th}$
percentile range 250--740\,km\,s$^{-1}$), indicative of significant
motions in the ionised gas in these systems.  We find no significant
variation in FWHM with any of the source properties listed in
Table~\ref{tab:kaoss_redshifts}.  These line widths agree with
previous measurements for SMGs at similar redshifts, which typically
exhibit large line widths indicative of massive galaxies 
\citep[e.g.][]{Swinbank_2006,Alaghband_2012,Casey17}.  Such broad line
widths may arise from a combination of rotational motions,
merger-induced kinematic complexity, turbulent gas motions, or, in
some systems potential outflows.  While spatially resolved kinematic
modelling is required to disentangle these contributions
\citep[e.g.,][]{Birkin_2024}, the observed FWHM distribution
demonstrates that KAOSS SMGs host ionised gas reservoirs
characteristic of massive and strongly star-forming systems at
$z$\,$\sim$\,2.

\subsection{AGN diagnostics and classification}
\label{sec:agn}

%
%
\begin{figure}
\centering
	\includegraphics[width=1\linewidth]{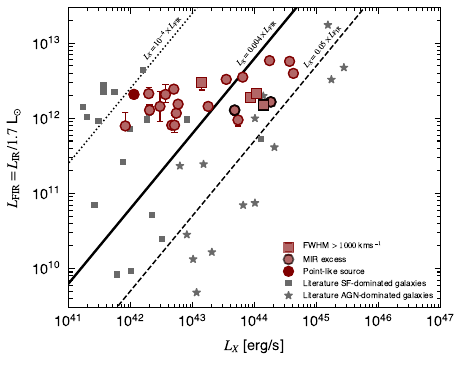}
    \caption{ X-ray (2--10\,keV) luminosity versus far-infrared
      luminosity for 24 KAOSS SMGs with published X-ray detections.
      Lines indicate the empirical relations indicating
      star-formation- or AGN-dominated regimes from
      \citet{Alexander_2005}; we adopt $L_X \geq 0.004 L_{\rm FIR}$ as
      the threshold for identifying X-ray AGN in SMGs. Literature
      samples from \citet{Alexander_2005} are also shown.  The symbols
      used for the KAOSS SMGs indicate additional AGN diagnostics:
      broad H$\alpha$ emission (FWHM \,$> 1000$\,km s$^{-1}$),
      mid-infrared excess, or point-like {\it JWST}/NIRCam
      morphology. SMGs exhibiting additional AGN diagnostics
      preferentially show elevated $L_X$ relative to $L_{\rm FIR}$.  }
    \label{fig:Lx_Ld}
\end{figure}

Previous studies have shown that a moderate fraction of SMGs host AGN,
identified through X-ray, mid-infrared, or spectroscopic signatures,
even when their bolometric output is dominated by star formation
\citep[e.g.,][]{Alexander_2005,Pope_2006,Wang_2013,Casey17,Cowie_2018,Stach_2019,Uematsu_2025}.

While the KMOS emission-line diagnostics provide potential evidence
for AGN activity in the KAOSS SMGs, they are subject to degeneracies
with metallicity, excitation conditions, and kinematic complexity,
particularly at high redshift. Moreover, AGN emission can influence
both the observed line ratios and the global physical properties
inferred from SED fitting, as {\sc magphys} does not explicitly model
AGN contributions.  Given the strong and variable obscuration
characteristic of this population (and the partial coverage of some
observational tracers), a multi-diagnostic approach is likely to be
more robust than any single indicator of AGN activity
\citep[e.g.,][]{Uematsu_2025}.  We therefore adopt such a
multi-diagnostic approach to identify potential AGN contributions
within the KAOSS SMGs, combining information from X-ray emission,
mid-infrared and radio SEDs, emission-line widths, and source
morphology where available.

AGN contributions were assessed using five independent diagnostics,
applied in combination to minimise the incidence of misclassification:

\begin{enumerate}

\item \textit{X-ray emission}: The least ambiguous indicator of the
  presence of an AGN in an SMG comes from a high ratio of X-ray to
  far-infrared luminosity \citep[e.g.,][]{Alexander08}.  X-ray
  coverage of varying depths is available for 62 KAOSS SMGs from:
  X-UDS \citep{Kocevski_2018}, covering part of the UDS field; 7\,Ms
  \textit{Chandra} Deep Field--South \citep{Luo_2017}, covering all of
  GOODS-S, with \citet{Lehmer_2005} covering the  wider  ECDFS; and C-COSMOS \citep{Elvis09}, covering part of
  COSMOS (for COSMOS, we adopt the SMG classifications from
  \citet{Uematsu_2025}).  
  Figure~\ref{fig:Lx_Ld} shows the X-ray luminosity versus
  far-infrared luminosity for the X-ray detected KAOSS SMGs, with the
  empirical boundaries from \citet{Alexander_2005} at
  $L_{\mathrm{X}}/L_{\mathrm{FIR}} = 10^{-4}$, 0.004 and
  0.05. Far-infrared luminosities are derived from SED-inferred total
  8--1000\,$\mu$m infrared luminosities and converted using a factor
  of 1.7 \citep{Dale_2002}. We adopt $L_{\mathrm{X}}/L_{\mathrm{FIR}}
  \geq $\,0.004 as the threshold for flagging galaxies that host an X-ray AGN.  This ratio was determined empirically by \citet{Alexander_2005} who use mid-infrared diagnostics to measure the properties of obscured AGN in local galaxies, and appears to provide a reasonable boundary that separates galaxies hosting AGN from those without when multiple multi-wavelength diagnostics are available to confirm the selection, e.g., \citet{Hickox_2018}.   For the 62
  SMGs in our sample with X-ray coverage, 24 have published X-ray detections and of
  these 14 meet the X-ray criterion of hosting AGN.

\item {\it Mid-infrared SED excess}:  Bright mid-infrared emission may indicate the presence of a dusty AGN torus \citep[e.g.,][]{Hainline_2011}.  However, strong PAH emission  and warm dust from the highly reddened and strongly star-forming regions within SMGs can also contribute significantly at these wavelengths \citep[e.g.,][]{Delmestre_2009}, making this diagnostic more ambiguous for dusty, highly star-forming galaxies.  Hence to provide a conservative test of the presence of an AGN we fit the SEDs using {\sc magphys} which does not include an AGN component and so provides an indication of the maximum likely contribution from star formation to the mid-infrared emission.  We then assess whether there is any significant mid-infrared excess above this best-fit star-formation-only {\sc magphys} SED at 3.6--24\,$\mu$m, which is a strong indication that an AGN is present. Of the 88 SMGs, 12 show a significant mid-infrared flux excess suggesting the  presence of significant warm dust above that expected from star formation and so potentially associated with an  AGN.

\item {\it Radio SED excess}: SMGs with radio luminosities exceeding
  the canonical far-infrared--radio relation assumed by {\sc magphys}
  by a factor of $f_{\rm 1.4GHz}/f^{\rm fit}_{\rm 1.4GHz} > 3$ are
  flagged.  However, the significant scatter in the
  far-infrared--radio relation for SMGs and its potential evolution
  with redshift makes this an uncertain diagnostic
  \citep[e.g.,][]{Algera20}.  Of the 88 SMGs, five show a significant
  radio flux excess suggesting the potential presence of a
  radio-bright AGN.

\item {\it Broad emission lines}: H$\alpha$ emission lines in the KMOS
  spectra with FWHM $> 1000$\,km s$^{-1}$ and a combined S/N $> 5$ are
  flagged as potentially indicating nuclear activity.  Again, the
  significant dynamical masses of SMGs and potential for complex
  kinematics in merging systems, as well as starburst-powered outflows
  of ionised gas driven by their intense star formation, mean this
  diagnostic is not unambiguous.  Of the 50 SMGs with H$\alpha$
  detections and combined ${\rm S/N} > $\,5, seven satisfy this
  criterion.

\item {\it JWST morphology}: SMGs that appear unresolved in {\it
  JWST}/NIRCam F444W imaging are flagged, as a dominant nuclear
  component may indicate non-stellar emission, although bright compact
  stellar continuum emission on scales of $\lesssim$\,1\,kpc can
  masquerade as a point source. Of the 25 SMGs with available {\it
    JWST}/NIRCam imaging (Figure~\ref{fig:kaoss_jwst_spectra1}), three
  are judged to contain a point-like component in F444W.
\end{enumerate}

To combine these AGN diagnostics into a single classification, we use
a hierarchical scheme. Galaxies with no diagnostics satisfied are
classified as star-formation dominated (``SF'').  Sources with an
X-ray luminosity indicating $L_{\rm X}/L_{\rm FIR} > 0.004$ (or
identified by \citealt{Uematsu_2025}) are classified as AGN-hosts
(``AGN'').  For galaxies that do not meet this threshold or do not
have X-ray coverage to apply the criterion, these are classed as AGN
if two or more diagnostics are satisfied, if only a single diagnostic
is satisfied they are classed as intermediate (``Int'').  No KAOSS
SMGs satisfy all five AGN diagnostics simultaneously.  The diagnostics
and resulting classification for each KAOSS SMG are listed in
Table~\ref{tab:kaoss_agn_properties}.

%
%
\begin{table}
\centering
\caption{Summary of the diagnostics for the KAOSS SMGs used to
  identify potential AGN hosts.  ``Maybe'' refers to cases where the
  diagnostic is flagged but the combined ${\rm S/N} < 5$ and so the
  property may be biased.  ``Unknown'' indicates that there was
  insufficient information to use the property as a diagnostic, e.g.,
  there was no relevant coverage.  The percentage is defined as the
  number flagged out of the total number covered, i.e.\ ${\rm Yes} /
  ({\rm Yes} + {\rm No})$.  The AGN host row shows the number of
  sources classed as AGN (``Yes''), Star-forming (``No'') or
  Intermediate (``Maybe'') and the percentage of galaxies hosting AGN
  in the sample.}

\begin{tabular}{cccccc}
\hline\hline
Type & Yes & No & Maybe & Unknown & \% \\
\hline
$L_{\rm X}/L_{\rm FIR} \geq 0.004$             & 14 & 48 & 0  & 26 & $23\pm6$ \\
Mid-infrared excess                         & 12 & 76 & 0  & 0  & $14\pm4$ \\
Radio excess                                & 5  & 83 & 0  & 0  & $6\pm3$ \\
FWHM $_{\rm H\alpha}$\,$>$\,1000\,km\,s$^{-1}$ & 7  & 43 & 27 & 10 & $14\pm5$ \\
{\it JWST} point source                     & 3  & 22 & 0  & 63 & $12\pm7$ \\
\hline
AGN host                                    & 18 & 63 & 7  & 0  & $22\pm5$ \\
\hline
\end{tabular}
\label{tab:kaoss_agn_summary}
\end{table}

A summary of the AGN classifications for the sample is given in
Table~\ref{tab:kaoss_agn_summary}.  Applying this scheme to all KAOSS
SMGs with reliable spectroscopic redshifts, 63 SMGs ($72 \pm 9$ per
cent) are classified as star forming, seven ($8 \pm 3$ per cent) as
Intermediate, and 18 ($20 \pm 5$ per cent) as AGN hosts.  The AGN-host
fraction we find, 22\,$\pm$\,5 per cent, for KAOSS is consistent with
the AGN incidence reported in previous X-ray studies of
ALMA-identified SMGs \citep[$\sim $\,15--20 per cent;
  e.g.,][]{Wang_2013,Cowie_2018,Uematsu_2024}.

Of the 18 AGN hosts, 14 are X-ray selected, with two of the remaining
four having $L_{\rm X}/L_{\rm FIR} < 0.004$ and two not covered by
X-ray observations.  The latter four sources were flagged as AGN hosts
due to either broad lines or mid-infrared excesses.  The seven
intermediate sources are identified as potential AGN hosts through
either mid-infrared or radio excesses, with six of the seven having no
X-ray coverage.

\subsection{Spectral stacks and BPT}
\label{sec:BPT}

To further assess the relative contributions of star formation and AGN
activity in the SMGs hosting AGN we investigate the dominant
ionisation mechanisms using the Baldwin--Phillips--Terlevich (BPT)
diagnostic diagram \citep{Baldwin_1981}, comprising the line ratios
[O\,{\sc iii}]$\lambda5007$/H$\beta$ and [N\,{\sc
    ii}]$\lambda6583$/H$\alpha$.  Firstly, we note that all four lines
are only covered in our KMOS $H\!K$ spectra in sources at
$z\sim$\,2.2--2.6.  This limited wavelength coverage combined with
the relative sensitivity across the $H$ and $K$ bands means that we  detect both H$\alpha$
and [O{\sc iii}]$\lambda$\,5007 lines in just six  sources, only one of which have detectable H$\beta$ (AS2UDS0287.1).  We flag these sources in Table~A1.  However, we  note that the small fraction of sources with multi-line detections suggest that these
sources are potentially unrepresentative of the full SMG population.  Moreover, the modest significance of the line detections makes their individual line ratios very uncertain.
Instead, to constrain both diagnostic line ratios for typical emission-line-detected SMGs we construct stacked mean spectra.  

For the spectral stacking, sources are further restricted to those with reliable
redshifts needed for stacking by selecting $Q \leq 2.1$. Individual
spectra are continuum-subtracted, shifted to the rest frame, and
normalised by their far-infrared luminosities to prevent the brightest
sources from dominating the stack. We also constructed stacks  normalised  by H$\alpha$ luminosity or stellar mass, but the spectra were quantitatively similar.  We stack the spectra according to
the different source classifications: Star-forming, Intermediate, or
AGN, in order to assess systematic differences in the stacked spectral
properties as a function of the source classification.

%
%
\begin{figure}
\centering
	\includegraphics[width=1\linewidth]{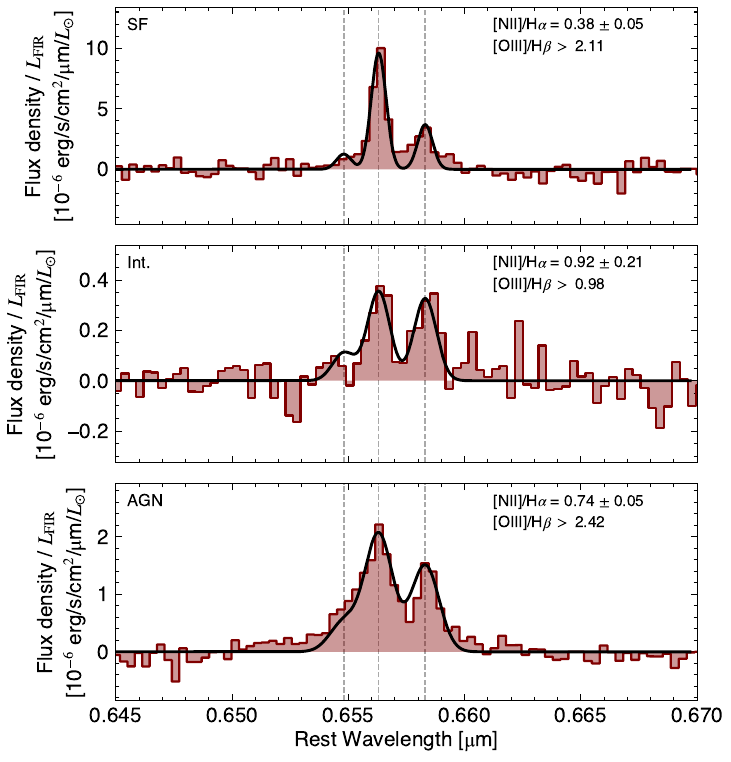}
    \caption{Mean stacked H$\alpha$+[N\,{\sc ii}] spectra of KAOSS
      SMGs as a function of the source classification (SF, Int, AGN).
      Spectra are normalised by the far-infrared luminosity $L_{\rm
        IR}$ to prevent the brightest sources from dominating.  Each
      panel is labelled with the measured [N\,{\sc ii}]/H$\alpha$ and
      [O\,{\sc iii}]/H$\beta$ emission ratios (or limits), determined
      from Gaussian profiles fits to the narrow components at their
      native resolution.  The wavelength axis is shown in the rest
      frame, binned to velocity-equivalent channel widths of
      150\,km\,s$^{-1}$ for presentation purposes.  }

    \label{fig:stacks}
\end{figure}

Figure~\ref{fig:stacks} presents the stacked H$\alpha$+[N\,{\sc ii}]
spectra and resulting measurements of the [N\,{\sc ii}]/H$\alpha$ line
ratios and [O\,{\sc iii}]/H$\beta$ ratio limits (H$\beta$ is not
detected in any of the three stacked spectra).  The star-forming
sample has line ratios for [N\,{\sc ii}]/H$\alpha$ of
0.38\,$\pm$\,0.05 and $>$\,2.11 for [O\,{\sc iii}]/H$\beta$, while the
Intermediate class has 0.92\,$\pm$\,0.21 and $>$\,0.98 and the sources
classed as hosting AGN have 0.74\,$\pm$\,0.05 and $>$\,2.42.

As expected, the ionisation ratios are lower in the star-forming
stacked spectrum compared to elevated [N\,{\sc ii}]/H$\alpha$ ratio for the AGN
stacked spectrum, broadly supporting the consistency of our
multi-diagnostic classification scheme.  Indeed, relative to the
\citet{Kewley_2013} division between star-forming and AGN regimes at
$z\sim$\,2.2 these line ratios place the star-forming subset in the
star-forming region, the AGN in the AGN region and Intermediate on the
dividing line (albeit with lower limits on [O\,{\sc iii}]/H$\beta$
that are consistent with all three classes falling in the AGN region).

The large uncertainties on the stack of the Intermediate sources
reflect both the small number of sources, but also the significant
diversity in their emission line ratios.  The only strong correlation
we find between elevated [N{\sc ii}]/H$\alpha$ ratios and
the various AGN indicators discussed in Section~\ref{sec:agn} is with
radio excess, which is the main AGN indicator for the Intermediate
sample.  It is this correlation which drives the higher ratio in the
Intermediate sources, likely pointing to a shock enhancement of their
[N{\sc ii}] emission \citep[e.g.,][]{Annibali10} -- although whether
this arises from AGN or intense star formation is uncertain.

For the remainder of the analysis we include the Intermediate sources
with the star-forming systems in our analysis, flagging them in the
various plots to illustrate the similarity in their behaviour to the
star-forming class.  However, as they comprise less than 10 per cent of the
total sample the inclusion or removal of these systems does not alter
the reported median properties of the sample by more than the quoted
error bars and so does not quantitatively influence the conclusions.

\subsection{Fuel for star formation: Molecular gas masses}
\label{sec:gas_masses}

To understand the chemical enrichment and dust content of the KAOSS SMGs 
in terms of their evolutionary phase we need a measure of the cold gas mass in these systems,  as this provides the fuel for their intense star formation.  
The best tracers of the cold molecular gas are the CO transitions
\citep[e.g.,][]{Solomon_2005} and so we have gathered CO luminosities
for 13 KAOSS SMGs from the literature.  We supplement this  with eight SMGs which have 
published metallicity measurements in the literature
(mostly from \citealt{Lee_2025} and \citealt{Gillman_2026}), where
we have measured their CO luminosities from  
unpublished observations retrieved from the ALMA archive. In addition, we have included a further nine SMGs with both published
metallicities and CO-based gas masses available in the literature 
(the metallicities mostly come
from \citet{Shapley_2020} and \citet{Kiyota_2026}, and the CO
measurements from \citet{Aravena_2019} and \citet{Riechers_2020}).

In total this compilation comprises 30 ALMA-identified SMGs (a little under half
from KAOSS) with CO-based molecular gas measurements, metallicity
constraints, and dust masses, which we use in our analysis.  The
properties of the sample are reported in Table~\ref{tab:CO_table}.

The compiled sources span a redshift range of $z \sim $\,1.0--4.4 and
we note that while all have dust continuum detections indicating
significant dust masses typical of SMGs, $M_{\rm
  dust}\sim$\,10$^8$--10$^9$\,M$_\odot$, the literature samples are
heterogeneous in their selection, CO transition coverage, metallicity
calibration, and stellar mass estimates, and results should be
interpreted with this in mind.

For all compiled datasets, we assume that the total gas mass is well
approximated by the molecular gas mass, valid for $z \sim $\,2
galaxies \citep{Tacconi_2018}. We adopt the lowest available CO
transition measurements where possible in order to better trace the
total molecular gas reservoir. To ensure consistency across the
heterogeneous datasets, all CO measurements are converted to total
molecular gas masses using a uniform methodology and common CO-to-gas
conversion factor.

CO fluxes were converted to the CO(1--0) transition using line ratios
from \citet{Taylor_2025}, $r_{J,1} = L^\prime_{\rm CO(J\,-\,J-1)} /
L^\prime_{\rm CO(1\,-\,0)}$, with $r_{21}$\,$=$\,0.94 (based on their
{\sc radex} model), $r_{31}$\,$=$\,0.77\,$\pm$\,0.21,
$r_{41}$\,$=$\,0.72\,$\pm$\,0.15 and $r_{61}$\,$=$\,0.37\,$\pm$\,0.07.
These values are consistent with those given in
\citet{FriasCastillo_2023}. There is one source with a gas mass based
on the CO(6--5) line and estimates for the remainder of the sample are
evenly split across $J_{\rm up}=$\,1--4.  We converted the CO(1--0)
fluxes to line luminosities $L^\prime_{\rm CO}$ following
\citet{Solomon_2005}, and calculated total cold molecular gas masses
using
\begin{equation}
M_{\rm gas} = \alpha_{\rm CO} L^\prime_{\rm CO}\,\,M_\odot,
\end{equation}
where $\alpha_{\rm CO}$ is the CO-to-gas mass conversion factor in
units of M$_\odot$ (K km s$^{-1}$ pc$^2$)$^{-1}$, not to be confused
with the CO-to-H$_2$ factor which does not account for the Helium
abundance and is a factor of 1.36 lower.  We adopt $\alpha_{\rm CO} =
2$\,M$_\odot$ (K km s$^{-1}$ pc$^2$)$^{-1}$, a conservative
intermediate value between those typically assumed for high-redshift
star-forming discs \citep[$\alpha_{\rm CO} \sim 3$--4;
  e.g.,][]{Cassata20} and recent estimates for SMGs
\citep[$\alpha_{\rm CO} \sim 1$; e.g.,][]{Amvrosiadis_2025}, and apply
this to all compiled CO datasets and comparison high-redshift galaxy samples.

The CO measurements and derived molecular gas masses for the 30 SMGs
are presented in Table~\ref{tab:CO_table}.  The uncertainties on the
molecular gas masses from the archival ALMA observations represent the
observational uncertainties from the noise in the CO spectra, the line
width used to determine the velocity-integrated flux density and the
uncertainties on the line ratios, but not the systematic uncertainty
in the choice of $\alpha_{\rm CO}$.

We estimate molecular gas masses for the CO compilation in the range $M_{\rm gas} =
(0.3$--$25)\times10^{10}$\,M$_\odot$, with a median and bootstrap
error of $M_{\rm gas} = (4.9\pm0.7)\times10^{10}$\,M$_\odot$ assuming
$\alpha_{\rm CO} = 2$\,M$_\odot$ (K km s$^{-1}$ pc$^2$)$^{-1}$.  This
falls in the range of gas masses reported for other SMG samples after
allowing for differences in assumed $\alpha_{\rm CO}$.  For example, 
adopting $\alpha_{\rm CO}$\,$=$\,2 then \citet{FriasCastillo_2023}
find a characteristic gas mass of $(21 \pm 4)\times10^{10}\,{\rm
  M}_\odot$ from their CO(1--0) survey, while \citet{Birkin_2021} and
\citet{Kiyota_2026} report somewhat lower values of $(13 \pm
1)\times10^{10}\,{\rm M}_\odot$ and $(2.8 \pm 1.8)\times10^{10}\,{\rm
  M}_\odot$ respectively, based on surveys of mid-$J_{\rm up}$ CO
lines. The differences primarily reflect the relative $870$-$\upmu$m
flux densities of the different samples, where samples with brighter 870-$\upmu$m flux densities tend to have proportionally higher gas masses due to the scaling between 870-$\mu$m flux density and dust mass and dust and gas mass \citep[e.g.,][]{Dudzeviciute_2020,Birkin_2021}.

Finally, we can compare the molecular and ionised gas kinematics For
the subset of KAOSS sources with reliable CO line widths that are
classed as star forming.  From this small sample we derive a median
ratio of H$\alpha$ to mid-$J_{\rm up}$ CO FWHM of 0.90\,$\pm$\,0.15,
indicating that the bulk dynamical motions of the molecular and
ionised gas in these systems are similar.

%
%
%
%
\section{Results \& Discussion}
\label{sec:results_discussion}

The analysis presented in Section~\ref{sec:analysis} provides
information about the stellar, gas, dust, kinematic and chemical
properties of KAOSS SMGs, allowing us to investigate how these
strongly star-forming systems fit within broader models of galaxy
evolution. Specifically by measuring metallicities and combining them
with dust and molecular gas constraints, we can assess the efficiency
of metal enrichment, dust growth, and gas consumption in SMGs, and
test whether their ISM properties are consistent with an evolutionary
link to massive, early-type galaxies at the present day.

It is useful in the following discussion to remember that the KAOSS
spectroscopic sample is fundamentally a dust-mass-selected sample,
with selection biases introduced through the need for the detection of
bright rest-frame optical emission lines (almost exclusively H$\alpha$ and/or [O{\sc iii}]) falling in the coverage of
the KMOS spectra necessary to derive a reliable redshift.
Specifically the sample is increasingly incomplete for the fainter $K$-band sources with higher $A_V$ at redshifts of $z\gtrsim$\,2.6, as discussed in Section~\ref{sec:incompleteness}  and also in the next subsection.  The latter
bias reduces the number of sources detected at $z\gtrsim$\,2.6 (see Figure~\ref{fig:sample}), which
includes a higher proportion of the brighter 870-$\mu$m galaxies.  The
higher redshift sources that are selected through their [O{\sc iii}]
emission tend to have lower $A_V$ and higher star-formation rates, and
perhaps as a consequence lower stellar mass (thus higher specific
star-formation rates) than those at $z\lesssim$\,2.0--2.6.

\subsection{Redshift distribution and clustering of the KAOSS SMGs}
\label{sec:spectroscopic_properties}

Figure~\ref{fig:sample} shows the spectroscopic redshift distribution
of the 88 KAOSS SMGs with reliable spectroscopic redshifts (${\rm S/N}
> $\,3) in the upper panel. The redshift distribution of KAOSS spans
$z \sim $\,0.6--3.7, with a median and bootstrap uncertainty of $z =
$\,2.22\,$ \pm $\,0.06 (16$^{\rm th}$--84$^{\rm th}$ percentile range of
1.61--2.53).

The median redshift for our sample is consistent with the reported
peak in submillimetre galaxy activity around cosmic noon
\citep[e.g.,][]{Chapman_2005,Simpson_2014}, as well as the median of
$z=2.4\pm0.1$ measured for 52 SMGs with spectroscopic redshifts by
\citet{Danielson_2017} and $z=2.55^{+0.12}_{-0.24}$ for a mix of
predominantly spectroscopic redshifts from \citet{McKay26}, with all
three samples having similar median 870-$\mu$m flux densities of
$S_{\rm 870\mu m}\sim$\,3--4\,mJy.

In contrast, the photometric redshift distribution for the AS2UDS
sample (see Figure~\ref{fig:sample}) has a higher median redshift of
$z \sim 2.61\pm0.08$ \citep{Dudzeviciute_2020}. This offset is driven
by two factors.  First the KAOSS target selection, that prioritised
sources that are brighter in the near-infrared ($K_{\mathrm{AB}} <
$\,25) which biases the sample to lower redshift, and secondly the
relative paucity of strong emission lines in the $H\! K$ window for
dust-obscured sources at $z\gtrsim$\,2.6.  

To understand the influence of these  biases  a subset
of the AS2UDS SMGs are selected that are matched in $K$-band
brightness and 870-$\mu$m flux density to the spectroscopic KAOSS
sample (after first removing the KAOSS targets from the AS2UDS sample)
and plotted in the top panel of Figure~\ref{fig:sample}.  The observed
KAOSS spectroscopic sample shows a reasonable agreement with this
proxy which exhibits a median $z = 2.21\pm0.05$, apart from a slight
deficit at $z\sim$\,1.8 and less of a tail of sources at
$z\gtrsim$\,2.6, both of which are due to the absence of strong
rest-frame optical emission lines in the KMOS spectral window at these
redshifts.  This demonstrates that the spectroscopic KAOSS sample has
a redshift distribution that is broadly representative of an SMG
sample with similar $K$-band and $S_{\rm 870\mu m}$ selection.

Next, we search for associations of SMGs in redshift in each of the
fields using a redshift window of $\Delta z =$\,0.017 corresponding to
$\sim$\,1500\,km\,s$^{-1}$ in the rest frame at the median redshift of
the sample.  This uncovers twelve possible pairs (nine in UDS, two in GOODS-S),
two triples (both in UDS) and then potential associations with four
members at $z=$\,2.29 with $\sigma=$\,450\,$\pm$\,130\,km\,s$^{-1}$
(AS2UDS0287.1, 0445.0, 0608.0 and 0621.0), five members at $z=$\,2.19
with $\sigma=$\,1300\,$\pm$\,400\,km\,s$^{-1}$ (AS2UDS0027.0, 0116.0,
0292.0, 0311.0 and 0370.0); six members at $z=$\,1.61 with
$\sigma=$\,210\,$\pm$\,50\,km\,s$^{-1}$ (GDS0023.0, 0033.0, 0035.0,
0046.0, 0053.0 and 0065.0) and seven members at $z=$\,2.32 with
$\sigma=$\,820\,$\pm$\,150\,km\,s$^{-1}$ (AS2UDS0153.0, 0244.0,
0262.0, 0385.0, 0594.0, 0688.0 and 0703.0).

None of the possible groupings in the UDS field are strongly clustered
on the sky, with typical separations of $\sim$\,5--10\,Mpc, suggesting
that if these SMGs are tracing the same large-scale structures, they
likely lie in sheets or filaments \citep[cf.][]{Smail24}.  The
association of six SMGs in the GOODS-S field is more concentrated (in
part due to the smaller field), but also appears to be dynamically
colder, and corresponds to a $z=$\,1.61 X-ray detected cluster which
was first reported by \citet{Kurk09}. However,  we caution that it
is likely that most of these associations, even those with
apparently high membership, are  due to random chance.  
Simple simulations randomly selecting 60 redshifts
from a smooth gaussian function matching the KAOSS redshift 
distribution frequently produces apparent associations with 4--7 members
within $\Delta z =$\,0.017. 
This indicates that most of those
observed in the UDS field are likely to be random coincidences,
rather than reflecting true structures.

%
%
\begin{figure*}
    \centering
    \includegraphics[width=0.52\textwidth]{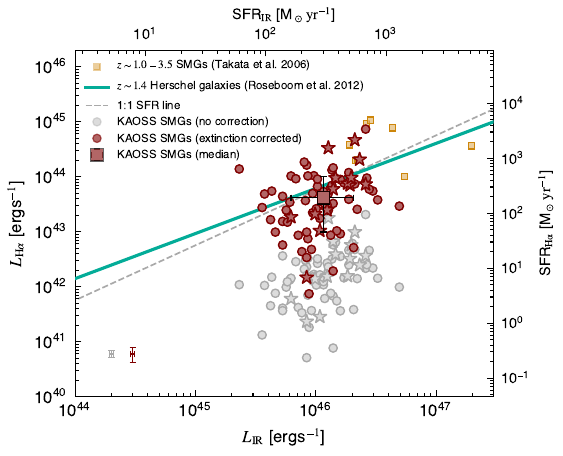}
    \hfill
    \includegraphics[width=0.47\textwidth]{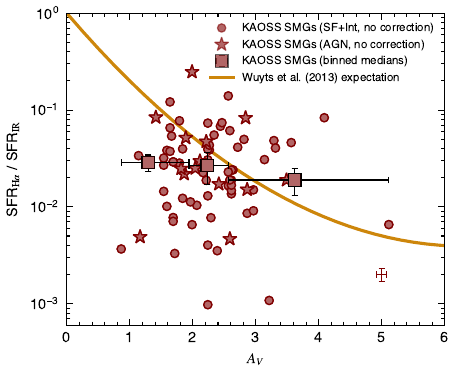}
    \caption{{\it Left:} H$\alpha$ luminosity versus {\sc
        magphys}-derived 8--1000\,$\mu$m infrared luminosity for KAOSS
      SMGs. The panel shows both uncorrected and extinction-corrected
      H$\alpha$ luminosities following \citet{Wuyts_2013}, adopting
      individual $V$-band attenuations, $A_V$, estimated from the {\sc
        magphys} SED fitting  for each galaxy.  SMGs which potentially host AGN 
      (Section~\ref{sec:agn}) are indicated with star
      symbols.  The typical error bar for each sample is shown in the
      lower left.  The median luminosity of the extinction-corrected
      KAOSS SMGs is shown as a square with error bars denoting the
      1-$\sigma$ scatter.  The top and right axes show the
      corresponding star-formation rates derived from $L_{\rm IR}$ and
      $L_{\rm H\alpha}$ using the relations of \citet{Kennicutt_2012}
      and \citet{Kennicutt_1998}, respectively. The dashed line
      indicates equality between the inferred star-formation rates.
      We show the $z \sim$\,1.0--3.5 SMGs from \citet{Takata_2006} and
      the fit to the relationship for $z \sim $\,1.4 {\it
        Herschel}-selected galaxies from \citet{Roseboom_2012} as a
      solid line.  {\it Right:} Ratio of star-formation rates derived
      from $L_{{\rm H}\alpha}$ and $L_{\rm IR}$ from the left-hand
      panel as a function of $A_V$.  The ratio expected from the
      extinction correction proposed by \citet{Wuyts_2013} is shown as
      a solid line.  Typical uncertainties are shown by the error bars
      plotted in the lower right.  The median H$\alpha$ to infrared
      derived star-formation ratios of KAOSS SMGs in equal-number bins
      in $A_V$ are shown with error bars denoting the bootstrap
      uncertainties in the ratios and the widths of the bins in $A_V$.
      These show roughly a factor of $\sim$\,40 difference between the
      two star-formation rate tracers.
    }
    \label{fig:kaoss_LHa_Ldust}
\end{figure*}

\subsection{Dust attenuation and star-formation tracers}
\label{sec:dust_sfr}

The far-infrared luminosities of the KAOSS galaxies derived from {\sc
  magphys} SED fitting provides robust measures of their obscured
star-formation rates \citep{Kennicutt_1998}. In contrast, their
\halpha\ luminosity traces instantaneous, ionisation-weighted star
formation from H\,{\sc ii} regions that are detectable at rest-frame
$\lambda \sim$\,0.6\,$\mu$m, and is thus sensitive to the dust
attenuation along the line of sight. Hence comparing these two tracers
for the same galaxies probes the amount and geometry of dust and star
formation within these systems.

The observed H$\alpha$ fluxes for the KAOSS SMGs are converted to
star-formation rates assuming the calibration of \citet{Kennicutt_1998}
converted to a \citet{Chabrier_2003} initial mass function.  For the
initial comparisons with the infrared star-formation rates in the left
panel of Figure~\ref{fig:kaoss_LHa_Ldust}, no extinction correction is
applied to the H$\alpha$ derived star-formation rates.  This
illustrates the significant attenuation of the H$\alpha$ emission of
these galaxies due to their strong dust extinction:
without a correction for dust attenuation the H$\alpha$ luminosities
of the KAOSS galaxies imply star-formation rates which are typically
0.024\,$\pm$\,0.004 of those indicated by their infrared emission.

The left panel of Figure~\ref{fig:kaoss_LHa_Ldust} also shows the
effect of applying extinction corrections following
\citet{Wuyts_2013}, in which the observed H$\alpha$ star-formation
rate includes an empirical,  non-linear prescription to estimate the 
additional dust extinction toward nebular H$\alpha$-emitting H{\sc ii} 
regions relative to the stellar continuum: 
\begin{equation}
{\rm SFR}_{\rm corr} = {\rm SFR}_{\rm H\alpha} \times 10^{A_g},
\end{equation}
where $A_g = 0.4\,(A_V + A_{\rm extra})$, with $A_{\rm extra} =
A_V\,(0.9 - 0.15\,A_V)$, and $A_V$ is taken from the {\sc magphys} SED
fits (these $A_V$ estimates combine information about the SED colour and
luminosity in the rest-frame UV/optical and energy-balance with the
observed infrared luminosity). This prescription accounts for an
additional attenuation of nebular emission relative to the stellar
continuum, yielding $A_g \sim$\,3.5 for the median $A_V\sim$\,2.2 of
the KAOSS SMGs.

Figure~\ref{fig:kaoss_LHa_Ldust} shows that the energy-balance
estimates of $A_V$ combined with this correction broadly accounts for
the difference between the average infrared and H$\alpha$ derived
star-formation rates, with the median for the sample now consistent
with the equivalence line (and also the relation found for
$z\sim$\,1.4 {\it Herschel}-selected galaxies by
\citealt{Roseboom_2012}).  However, the distribution exhibits an
order-of-magnitude dispersion, even after applying source-specific
extinction corrections based on the inferred {\sc magphys} attenuation
values.

To assess whether these corrections improve the consistency between
the rest-frame optical and infrared tracers of star formation, we
quantify the dispersion by measuring the scatter about the
best-fitting relation. Applying galaxy-by-galaxy $A_V$ corrections
marginally increases the scatter: $\sigma = 0.44 \pm 0.04$\,dex before
correction and $\sigma = 0.53 \pm 0.05$\,dex after.  If dust
attenuation was the dominant source of the dispersion and was
accurately described by the inferred global attenuation, galaxies with
higher $A_V$ would exhibit systematically larger offsets prior to
correction, while extinction corrections would tighten the
relation. The absence of such behaviour instead suggests that the
attenuation affecting the detected H$\alpha$ emission is to some
extent decoupled from that associated with the heavily obscured star
formation traced by the far-infrared emission, even when the former is
derived using an energy-balance code such as {\sc magphys}.

%
%
\begin{figure*}
\centering
	\includegraphics[width=0.8\linewidth]{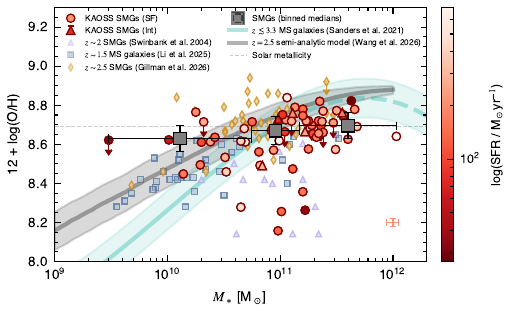}
    \caption{Mass--metallicity relation for the KAOSS SMGs, coded by
      their star-formation rates (colour bar).  Comparison samples
      include $z \sim $\,2--2.5 SMGs
      \citep{Swinbank_2004,Gillman_2026} and $z \sim $\,1.5
      main-sequence galaxies from KURVS \citep{Li_2025}.  The
      fundamental metallicity relation from \citet{Sanders_2021} is
      shown as a solid aqua line after projection into the
      mass--metallicity plane using the expected star-formation rates
      from the \citet{Schreiber_2015} main-sequence relation evaluated
      at the median stellar mass of the KAOSS SMG sample, with the
      shaded region indicating an approximate $\pm$\,0.1\,dex
      systematic uncertainty due to calibration differences (dashed
      regions show extrapolations beyond the mass range probed by
      \citealt{Sanders_2021}).  The mass--metallicity predicted by the
      semi-analytical model of \citet{Wang_2026} is shown as a
      grey solid line with 1-$\sigma$ confidence interval indicated by
      the shading.  The median metallicities of all SMGs (comprising
      KAOSS and the \citet{Swinbank_2004} and \citet{Gillman_2026} comparison samples) in equal-number bins of stellar
      mass are shown as larger squares with error bars indicating the
      range in stellar mass and the uncertainty in the mean for the
      metallicity.  The typical uncertainties for individual datapoints for the KAOSS SMGs is indicated by the error bar in the lower-right, and solar
      metallicity is shown by a dashed line
      \citep{AllendePrieto_2001}.  }  \label{fig:mass_metallicity}
\end{figure*}

%
%
\begin{figure}
\centering
    \includegraphics[width=1\linewidth]{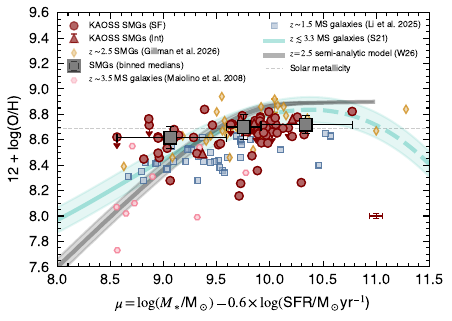}
    \caption{A projection of the fundamental metallicity relation
      showing metallicity as a function of the projected mass--SFR
      parameter $\mu = \log(M_\ast/M_\odot) -
      \alpha\,\log(\mathrm{SFR}/M_\odot\,\mathrm{yr}^{-1})$, assuming
      $\alpha = $\,0.6 from $z \sim $\,0--3.3 main-sequence galaxies
      \citep[][S21]{Sanders_2021}.  Comparison samples include
      $z\sim$\,2--2.5 SMGs \citep{Gillman_2026}, along
      with $z\sim$\,1.5 main-sequence galaxies from KURVS
      \citep{Li_2025} and $z \sim $\,3.5 main-sequence galaxies from
      \citet{Maiolino_2008}.  The best-fit fundamental metallicity
      relation from \citet{Sanders_2021}, evaluated using
      $\alpha=$\,0.6, is shown as a solid aqua line with a dashed
      region to show the extrapolation beyond the sample limits.  The
      shaded region indicates an approximate $\pm$\,0.1\,dex systematic
      uncertainty due to calibration differences, which also applies
      to the sources from \citet{Maiolino_2008}.  The fundamental
      metallicity relation predicted by the semi-analytical model of
      \citet{Wang_2026} is shown as a grey solid line with
      the 1-$\sigma$ confidence interval as shading.  The median
      metallicities of the SMGs (comprising  KAOSS and the \citet{Gillman_2026} sample) in equal-number bins of stellar mass are shown as
      larger squares with horizontal error bars showing the bin widths, and the vertical errors as the error on the mean.  The
      typical uncertainties on individual measurements for the KAOSS SMGs is indicated by the
      error bar in the bottom-right corner, and solar metallicity is
      shown by a dashed line.
    }  \label{fig:fundamental_mass_metallicity}
\end{figure}

To investigate this further, the right panel of
Figure~\ref{fig:kaoss_LHa_Ldust} presents the ratio of star-formation
rates derived from uncorrected H$\alpha$ and the infrared, ${\rm
  SFR}_{\rm H\alpha}/{\rm SFR}_{\rm IR}$, as a function of $A_V$.
Also shown is the expectation from the \citet{Wuyts_2013} attenuation
prescription.  This model predicts a systematic decline in ${\rm
  SFR}_{\rm H\alpha}/{\rm SFR}_{\rm IR}$ with increasing $A_V$ and it
appears to broadly track the median of the distribution, consistent
with the agreement in the median properties in the left panel after
applying this correction. However, the KAOSS SMGs exhibit a much
flatter trend with an approximately constant ratio of SFR$_{\rm
  H\alpha}$/SFR$_{\rm IR}$ of $\sim$\,0.02--0.03 as a function of the
SED-derived $V$-band attenuation.

For the systems with higher inferred $A_V$, which tend to be lower
redshift (overlapping the redshifts where the Wuyts function was
derived), the ${\rm SFR}_{\rm H\alpha}/{\rm SFR}_{\rm IR}$ roughly
follow the \citet{Wuyts_2013} prescription.  However, the lowest $A_V$
galaxies have much lower ${\rm SFR}_{\rm H\alpha}/{\rm SFR}_{\rm IR}$
ratios than the model predicts.  This suggests a dust geometry where
the continuum attenuation derived from the {\sc magphys} code, which
includes a contribution from energy-balance between dust-absorbed and
reradiated dust luminosity, only roughly traces the attenuation
suffered by H$\alpha$ emission, with the $A_V$ in the apparently
least-obscured sources potentially biased to lower values by a
frosting of low-$A_V$ starlight that skews the derived
attenuation. These lower-$A_V$ SMGs tend to lie at higher redshifts:
KAOSS SMGs at $z\geq$\,2.5 have a median $A_V=$\,1.8\,$\pm$\,0.2,
compared to $A_V=$\,3.0\,$\pm$\,0.6 for those at $z\leq$\,1.5.  
Note that there should not be a bias against
sources with high ${\rm SFR}_{\rm H\alpha}/{\rm SFR}_{\rm IR}$ ratios
in our survey as these systems are expected to have the
brightest emission lines.

The fact that applying galaxy-by-galaxy $A_V$ corrections does not
reduce the scatter between H$\alpha$- and infrared-derived
star-formation rates may reflect the multi-phase, clumpy dust geometry
expected in massive, gas-rich galaxies at high redshift.  Analysis of
the KMOS data cubes for a subset of spectroscopically resolved KAOSS
SMGs by \citet{Birkin_2024} revealed that much of the detected H$\alpha$
emission arises from spatially extended regions, some of which are physically
separated from the bulk of the star formation traced by the dust
continuum emission, which tends to be more compact
\citep[e.g.,][]{Simpson_2015,Hodge_2016,Gullberg_2019,Li26}. This indicates
that integrated H$\alpha$ line measurements combine contributions from
star-forming components with different levels of obscuration and
dynamical state.  The same holds for the estimated $V-$band
attenuations where emission from relatively unobscured starlight in
the ultraviolet could have an disproportionate influence on the
SED-based estimates of $A_V$.

This result has a practical consequence: H$\alpha$-based
star-formation rates and metallicities in SMGs should be treated as
weighted averages over the less-obscured gas, and may systematically
underestimate the true star-formation activity and metallicity of any
highly obscured components \citep{Chartab_2022}. The far-infrared
luminosity remains the most reliable integrated star-formation rate
indicator in these systems, while far-infrared fine structure lines
can provide insights into the metallicity of more obscured parts of
their gas reservoirs \citep[e.g.,][]{Nagao_2011,Decarli25}.

\subsection{Gas metallicities}
\label{sec:metallicity}

The gas-phase metallicity of the ISM, typically expressed via the Oxygen
abundance, O/H, provides an integrated measure of the net outcome of
competing processes of star formation
\citep[e.g.,][]{Tinsley_1980,Matteucci_1986}, gas accretion
\citep[e.g.,][]{Keres_2005,Dekel_2009}, and feedback
\citep[e.g.,][]{Muratov_2015}. As such, it forms the basis of key
scaling relations, including the mass--metallicity relation and its
redshift evolution
\citep[e.g.,][]{Tremonti_2004,Erb_2006,Zahid_2014,Sanders_2021}.

We determine gas-phase Oxygen abundances for the KAOSS SMGs using the
$[$N\,{\sc ii}]$\lambda6584/$H$\alpha$ ratio (N2), adopting the
empirical calibration of \citet{Curti_2017}.  Specifically,
metallicities are computed as
\begin{equation}
12 + \log(\mathrm{O/H}) = 8.743 + 0.462 \,\log\left(\frac{[{\rm N\,\textsc{ii}}]\lambda6584}{{\rm H}\alpha}\right).
\label{eg:metallicity}
\end{equation}
For SMGs with only upper limits on their [N\,{\sc ii}]/H$\alpha$
ratios, we adopt 3-$\sigma$ limits.

We emphasise that N2-based metallicities are subject to systematic
uncertainties of $\sim$\,0.1--0.2\,dex driven primarily by variations
in the ionisation parameter and the Nitrogen-to-Oxygen ratio
\citep[e.g.,][]{Kewley_2008,Steidel_2014,Hayden-Pawson22,Strom22},
although the latter factor may be less significant in higher stellar
mass systems \citep[e.g.,][]{Shapley_2015,Cataldi26}. Our analysis
therefore focuses  on relative trends and offsets, rather than
absolute metallicity values. In addition, we also caution that N2-based
metallicities saturate at high metallicity and moreover only trace the
less obscured ionised gas and are therefore potentially biased low if
more enriched gas lies in more heavily dust-obscured regions within
SMGs.\footnote{A related issue
arises when less dusty and typically less massive, star-forming companions lie 
close to the SMGs within the KMOS IFU field of view.  These may  bias the estimated
metallicity down due to their less-obscured line emission, as may be the case for 
AS2UDS0285.0 and AS2UDS0400.0 (the two SMGs with the lowest N2 in Figure~\ref{fig:mass_metallicity}, which both have much bluer companions in close proximity.} 
\citet{Chartab_2022} suggest a median offset of $\Delta (12+\log_{10}({\rm O/H})) = 0.27\pm 0.06$ between the
far-infrared and optical estimates of metallicity in local ULIRGs arising from this obscuration bias.

The mass--metallicity relation for KAOSS SMGs is shown in
Figure~\ref{fig:mass_metallicity}. At a fixed stellar mass the
galaxies span a broad range in metallicity, with a median and
bootstrap uncertainty of $12+\log_{10}({\rm O/H})= 8.66 \pm 0.02$
(16$^{\rm th}$--84$^{\rm th}$ percentile range 8.49--8.76), placing
the sample securely in the metal-rich regime.

Compared to $z \sim $\,1.5 main-sequence galaxies from the KURVS
survey \citep{Li_2025}, the KAOSS SMGs have systematically higher
stellar masses and show comparable or slightly elevated metallicities
at fixed mass, consistent with faster enrichment driven by their
higher star-formation rates. The KAOSS SMGs also have somewhat lower
metallicities at fixed mass than the $z\sim$\,2 SMGs of
\citet{Swinbank_2004} or the $z\sim$\,2.5 SMGs of
\citet{Gillman_2026}; the latter have a median metallicity
$\sim$\,0.1\,dex higher than the KAOSS sample at a mean redshift
separation of $\Delta z \sim $\,0.3, which may reflect mild chemical
evolution between the two epochs, although the offset lies within the
systematic uncertainties of the N2 diagnostic and differences in
sample selection.

Figure~\ref{fig:mass_metallicity} shows that when binned by stellar
mass, the median metallicities derived from all SMGs 
(including KAOSS and the \citet{Swinbank_2004} and \citet{Gillman_2026} comparison samples) indicate a modest increase in
metallicity with increasing stellar mass.  However, this trend appears flatter than the
projection of the fundamental metallicity relation for $z\sim$\,2
main-sequence galaxies from \citet{Sanders_2021}, although the two
overlap at stellar masses around $\sim$\,10$^{11}$\,M$\odot$.  In
contrast, the predictions of the semi-analytic model from \citet{Wang_2026}  are a better match to the SMGs at low stellar mass, but
over-predict the observed metallicity at higher stellar masses.

To assess how the high star-formation rates of the SMGs might be
influencing the comparison with the main-sequence fundamental
metallicity relation \citep[e.g.,][]{Mannucci_2010,LaraLopez_2010},
the KAOSS SMGs in Figure~\ref{fig:mass_metallicity} are additionally
colour-coded by star-formation rate.  As noted earlier, many of the
lower stellar mass SMGs in KAOSS have high specific star-formation
rates, and thus lie above the so-called ``main sequence'' (Figure~\ref{fig:main_sequence}), which may contribute to the weak variation of metallicity with stellar mass for
SMGs in Figure~\ref{fig:mass_metallicity}.

%
%
\begin{figure*}
\centering
	\includegraphics[width=1\linewidth]{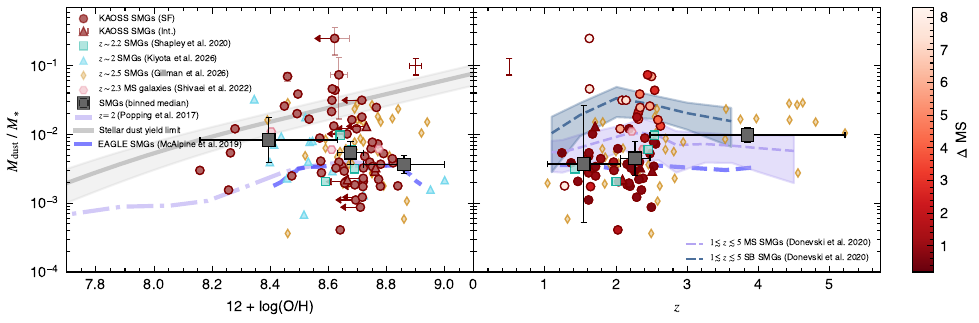}
    \caption{{\it Left:} Dust-to-stellar mass fraction as function of
      gas metallicity (estimated from N2) for KAOSS SMGs.  We also
      show $z \sim $\,2--2.5 SMGs from \citet{Shapley_2020},
      \citet{Kiyota_2026}, and \citet{Gillman_2026}, as well as main
      sequence galaxies at $z \sim $\,2.3 from \citet{Shivaei_2022}.  The median metallicities of all SMGs (comprising
      the KAOSS, \citet{Shapley_2020},  \citet{Kiyota_2026}, and \citet{Gillman_2026} samples) in equal-number bins of metallicity 
      are shown as larger squares with error bars indicating the
      range in metallicity and the uncertainty in the mean for 
      M$_{\rm dust}$\,/\,M$_\star$.  The dashed lines show the trend for submillimetre galaxies
      selected from the {\sc eagle} simulation \citep{Schaye_2015} by
      \citet{McAlpine_2019} with $z > $\,1 and $S_{\rm 850\mu
        m}$\,$\geq$\,1\,mJy, while the dot-dashed lines indicate the
      $z = $\,2 prediction of the semi-analytical model from
      \citet{Popping_2017}.  We show the theoretical upper
      threshold on the expected stellar dust yield by a grey line,
      with shading representing the  uncertainty due to
      variations in stellar yields, metallicity, and IMF assumptions.
      Individual error bars are shown (in order of increasing
      metallicity) for AS2COS0083.1, AS2UDS0109.0 and AS2UDS0425.0 to illustrate how their uncertainties compare to their locations above the
      theoretical envelope.  The typical uncertainty on individual
      KAOSS SMGs is indicated by an error bar in the upper right.
      {\it Right:} Dust mass fraction relative to stellar mass as a
      function of redshift for KAOSS SMGs, colour coded by offset from
      the main sequence relation from \citet{Schreiber_2015} at the
      respective redshift and stellar mass of the SMG.  
      The median metallicities of SMGs (comprising the
      KAOSS, \citet{Shapley_2020} and \citet{Gillman_2026} samples) in equal-number bins of metallicity are shown as larger squares with error bars indicating the
      range in metallicity and the uncertainty in the mean for 
      M$_{\rm dust}$\,/\,M$_\star$.  The blue
      dashed line show the trend for $z > $\,1 and $S_{\rm 850\mu
        m}$\,$\geq$\,1\,mJy submillimetre galaxies selected from the
      {\sc eagle} simulation by \citet{McAlpine_2019}.  We also show
      the observed trends for a similar sample of ALMA-detected dusty
      star-forming galaxies at $z=$\,1--5 from \citet{Donevski_2020}
      split into ``main sequence'' and ``starburst'' classes as dashed
      lines with shaded regions indicating the scatter.  The typical
      uncertainty on individual KAOSS SMGs is indicated by an error
      bar in the upper left.  In both panels, KAOSS SMGs classed as
      ``Intermediate'' (Section~\ref{sec:agn}) are indicated.  Median
      fractions of all SMGs in equal-number bins of metallicity and
      redshift are shown as larger squares.  }
    \label{fig:dust_stellar}
\end{figure*}

To better quantify the comparison to the fundamental metallicity
relation we follow the approach of \citet{Sanders_2021}, who used the
projected parameter
\begin{equation}
\mu = \log(M_\ast/\mathrm{M}_\odot) - \alpha \log(\mathrm{SFR}/\mathrm{M}_\odot\,\mathrm{yr}^{-1}),
\end{equation}
combining stellar mass and star-formation rate and found that a
projection with star-formation rate slope $\alpha = $\,0.6 minimised
scatter in the fundamental metallicity relation for $z \sim $\,0--3.3
main-sequence galaxies.  To test whether SMGs follow a similar
relation, we attempt to fit for $\alpha$ using the KAOSS sample by
minimising the scatter in metallicity.  
However, due to our limited sample size, large measurement uncertainties and the narrow dynamical range in our sample we are unable to robustly constrain $\alpha$. Instead we adopt $\alpha = $\,0.6 from \citet{Sanders_2021} and
show the associated projection of the fundamental metallicity relation
in Figure~\ref{fig:fundamental_mass_metallicity}. For comparison, we
include $z\sim$\,1.5 main-sequence KURVS galaxies from
\citet{Li_2025}, $z\sim$\,2--2.5 SMGs from
\citet{Gillman_2026}, and $z \sim$\,3.5 main-sequence galaxies from
\citet{Maiolino_2008}.   To illustrate the trend in the SMG population we plot the median metallicities of all SMGs, comprising  KAOSS and the \citet{Gillman_2026} sample, in equal-number bins of stellar mass.

In general the KAOSS SMGs in
Figure~\ref{fig:fundamental_mass_metallicity} follow a similar trend
to the comparison samples, although with larger scatter in inferred
metallicity at fixed $\mu$.  We also show the best-fit fundamental
metallicity relation from \citet{Sanders_2021}, evaluated with an
$\alpha=$\,0.6 projection.  Again the SMGs in equal-number bins of
$\mu$ show only a slight increase in metallicity with $\mu$, but they
are in better agreement with the projection from \citet{Sanders_2021}
within the calibration uncertainties, suggesting the offsets of the
SMG samples seen in Figure~\ref{fig:mass_metallicity}, especially at
lower masses, are potentially due to their typically high
star-formation rates.  Compared to the observations, the predictions
of the semi-analytic model from \citet{Wang_2026} still
over-predict the observed metallicities of SMGs at higher stellar
masses.

\subsection{Dust-to-stellar mass fractions}
\label{sec:dust_stellar}

Since dust is formed from metals, metallicity is one factor that
determines the maximum dust mass of a galaxy. To assess
this behaviour in SMGs, the dust mass fraction
$M_\mathrm{dust}/M_\ast$ is shown as a function of metallicity in the
left panel of Figure~\ref{fig:dust_stellar}.  For comparison we show $z\sim$\,2 main-sequence galaxies from
\citet{Shivaei_2022}, and $z\sim$\,2--2.5 SMGs from
\citet{Shapley_2020}, \citet{Kiyota_2026}, and \citet{Gillman_2026},
which have a similar distribution to the KAOSS SMGs.  Median dust
fractions for all the SMGs (KAOSS and comparison) are computed in
equal-number bins of metallicity.

The dust mass fraction remains roughly
constant with metallicity across $12 + \log(\mathrm{O/H}) \sim
$\,8.15--8.85 in Figure~\ref{fig:dust_stellar}. 
This behaviour suggests that KAOSS SMGs lie above the
critical metallicity threshold where ISM grain growth becomes
efficient and dust build-up is no longer significantly limited by
metal availability at higher stellar masses \citep{Galliano_2018}.
However, this behaviour is appears to be at odds with the (generally positive)
trend predicted at $z=$\,2 by the semi-analytical model of
\citet{Popping_2017}, although the model broadly agrees with the
observations at high metallicities. This may indicate that there is
more efficient dust growth relative to stellar mass at low
metallicities than expected in this model, or more likely it reflects
a difference between an effectively dust-mass-selected observational
sample and the theoretical model which is stellar mass selected.  We
illustrate the latter effect by plotting the median trend in
submillimetre selected galaxies with $z > $\,1 and $S_{\rm 850\mu
  m}$\,$\geq$\,1\,mJy from the {\sc eagle} simulation
\citep{McAlpine_2019}.  This  trend is also in reasonable agreement with
the observations.\footnote{We caution that there may be systematic
uncertainties in the derived quantities between the simulations and
observations.  These are illustrated by the study of
\citet{Dudzeviciute_2020} who estimated galaxy properties from {\sc
  magphys} fits to the model spectral energy distributions of galaxies
selected from {\sc eagle} and compared these to the simulation
quantities which are plotted here. This showed systematic offsets (in
the sense {\sc magphys/eagle}) at the level of $-0.38$\,dex in $M_{\rm
  dust}/M_\ast$; $-0.14$\,dex for $M_{\rm gas}/{\rm SFR}$;
$-0.12$\,dex for $M_{\rm gas}/M_{\rm dust}$; and no offset in $M_{\rm
  dust}/{\rm SFR}$.}

%
%
\begin{figure*}
\centering
	\includegraphics[width=0.67\linewidth]{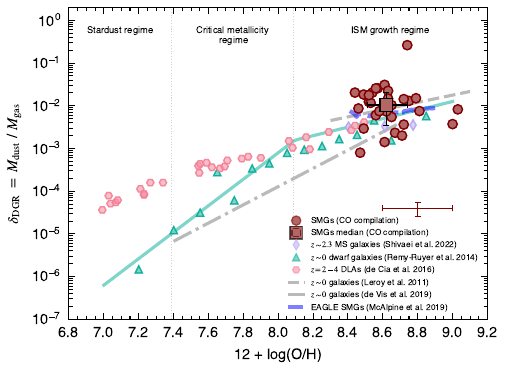}
    \caption{Dust-to-gas mass ratio as a function of gas-phase
      metallicity for the compiled dataset of SMGs with CO measurements (see
      Table~\ref{tab:CO_table}) assuming $\alpha_{\rm CO}=$\,2.  The
      typical uncertainties are shown by the error bar in the
      lower-right.  The median for the SMG CO compilation is shown as a square with
      error-bars denoting the 1-$\sigma$ scatter 
      (these are similar in magnitude to the
      systematic shift corresponding to adopting $\alpha_{\rm CO}\sim$\,1 or 4).  
      Comparison samples
      include stacks of $z \sim $\,2.3 main-sequence galaxies from
      \citet{Shivaei_2022}, $z \sim $\,0 dwarf galaxies from
      \citet{RemyRuyer_2014}, $z = $\,2--4 damped Ly$\alpha$ absorbers
      from \citet{deCia_2016}, and fits to $z \sim $\,0 galaxies from
      \citet{Leroy_2011} (gass masses from H\,{\sc i}+CO) and \citet{deVis_2019}
      (purely H\,{\sc i}-based gas mass).  The dashed blue lines show the trend for
      submillimetre galaxies selected from the {\sc eagle} simulation
      by \citet{McAlpine_2019}.  Systematic differences in gas-mass
      derivation should be considered when interpreting relative
      offsets between samples, including the choice of $\alpha_{\rm
        CO}$ where appropriate.  Dotted vertical lines separate the
      expected theoretical stardust, critical metallicity, and ISM
      growth regimes \citep{Galliano_2018}, where dust production
      efficiency changes with metallicity.  }
    \label{fig:dust_gas}
\end{figure*}

To try to place the observations in an absolute context, we compare the
observed dust fractions to the maximum dust-to-stellar mass ratio
expected from stellar sources alone. This limit is set by theoretical
dust yields from Supernovae and Asymptotic Giant Branch stars, which
depend on the IMF and metallicity
\citep[e.g.,][]{Mattsson_2014,Marassi_2019,Ventura_2020}, with
top-heavy IMFs enhancing the total dust production
\citep[e.g.,][]{Gall_2011}. Above a critical metallicity, additional
dust growth in the ISM is expected to dominate \citep{Inoue_2012}. We
therefore show a representative upper envelope in
Figure~\ref{fig:dust_stellar}, with the plotted error 
including systematic uncertainties associated with
stellar yields, metallicity dependence, and IMF variations.

The majority of the KAOSS SMGs in  the left-hand panel of Figure~\ref{fig:dust_stellar} lie
below  the theoretical dust mass fraction limit, indicating that their
inferred properties conform to this boundary.  Of the $\sim 10$ per cent which lie above the nominal limit, all but three of the 88 galaxies are consistent with the boundary after
allowing for the typical observational errors and the systematic uncertainties.
The individual measurement errors are plotted for the three outliers
(AS2COS0083.1, AS2UDS0109.0 and ASUDS0425.0), indicating that all but AS2COS0083.1 are also formally consistent  with the theoretical limit.   Although it remains possible that AS2COS0083.1 may have exceptionally efficient ISM dust growth, a
short-lived starburst phase, or a variation in the IMF that favours
more massive stars which would increase the total stellar dust yield, 
it is a single source and a larger sample is necessary to 
robustly test whether some SMGs have dust to stellar ratios inconsistent with theoretical models.

Understanding how dust content evolves over cosmic time provides
constraints on the efficiency of dust production and the build-up of
metals in massive star-forming galaxies. The right panel of
Figure~\ref{fig:dust_stellar} shows the dust mass fraction relative to
stellar mass as a function of redshift for the KAOSS SMGs.  Individual
sources span a wide range of dust mass fractions at fixed redshift,
suggesting a mix of physical conditions and evolutionary states.

The KAOSS SMGs in the right-hand panel of Figure~\ref{fig:dust_stellar} have similar
dust-to-stellar ratios as the $z \sim $\,2--2.5 SMGs from
\citet{Shapley_2020} and \citet{Gillman_2026}, and $z \sim $\,2.3
main-sequence galaxies from \citet{Shivaei_2022} which typically have
lower star-formation rates and stellar masses, although the most
active examples in the latter are SMGs.  To identify trends, median dust mass
fractions are computed in equal-number bins of redshift, combining all the
SMG samples.  The binned median dust-to-stellar mass ratios shows no
statistically significant trend with
redshift.  In comparison the median track
for the {\sc eagle} submillimetre galaxies with $S_{\rm 850\mu
  m}$\,$\geq$\,1\,mJy from \citet{McAlpine_2019} matches the
observations at $z\sim$\,2, but it falls below the median point at higher
redshifts, although this is less significant once allowance is made 
for potential systematic offsets
between observations and model predictions.

For comparison, we also show observed trends for a similar sample of
ALMA-identified submillimetre galaxies in the COSMOS field from
\citet{Donevski_2020}.  These are separated into main-sequence and
starburst subsets and so we also colour the individual KAOSS SMGs by
their respective offset from the main sequence relation from
\citet{Schreiber_2015} at their redshift and stellar mass.  This shows
reasonable agreement, with the bulk of the SMGs, which lie close to
the main-sequence at their redshifts, also lying close to the
main-sequence trend from \citet{Donevski_2020}, while the subset of
SMGs lying significantly above the main-sequence  fall close
to their ``starburst'' trend.
This reflects the known trends of higher dust
masses and typically slightly lower stellar masses in dust-mass-selected samples of SMGs as a function
of offset above the ``main sequence'', \citep[see e.g.,][]{Donevski_2020}.

\subsection{Dust-to-gas ratios}
\label{sec:dust_gas_ratio}

The dust-to-gas mass ratio, $\delta_{\rm DGR} = M_{\rm dust}/M_{\rm
  gas}$, reflects the fraction of metals locked into dust grains and
provides insight into the balance between stellar dust production, ISM
grain growth, and dust destruction processes.

From the compiled dataset of CO-based molecular gas measurements
described in Section~\ref{sec:gas_masses}, we measure a median and
bootstrap error of $\delta_{\rm DGR} $\,$=$\,$ (9.4 \pm
3.5)\times10^{-3}$ (or equivalently a gas-to-dust ratio of
107\,$\pm$\,30).  Accounting for the difference in our adopted
$\alpha_{\rm CO}$\,$=$\,2 this agrees with the value of $\delta_{\rm
  DGR}\alpha_{\rm CO} $\,$\sim $\,0.016 (GDR/$\alpha_{\rm
  CO}$\,$=$\,63\,$\pm$\,7) derived by \citet{Birkin_2021}.  This value
characterises the typical dust-to-gas mass fraction for the
CO-detected subset and applied to the dust masses for the full
KAOSS SMG sample it indicates a median gas mass of
$M_{\rm gas} = (6.3\pm 1.8) \times 10^{10}$\,/M$_\odot$, which is
consistent with the CO-based estimate for the CO compilation sample in Section~\ref{sec:gas_masses}.

Figure~\ref{fig:dust_gas} shows $\delta_{\rm DGR}$ as a function of
gas-phase metallicity for the KAOSS SMGs with CO observations, along
with comparison samples of stacks of $z \sim $\,2.3 main-sequence
galaxies \citep{Shivaei_2022}, with the caution that these use dust
continuum to estimate both the dust and gas masses; $z \sim $\,0 dwarf
galaxies \citep{RemyRuyer_2014}; $z = $\,2--4 damped Ly$\alpha$
absorbers \citep{deCia_2016}; as well as parametric fits to $z \sim
$\,0 galaxies \citep{Leroy_2011,deVis_2019}.  We also plot the median
trend line for the $S_{\rm 850\mu m}$\,$\geq$\,1\,mJy submillimetre
galaxies selected from the {\sc eagle} simulation by
\citet{McAlpine_2019}.

The different dust production regimes from \citet{Galliano_2018} are
also shown on Figure~\ref{fig:dust_gas}.  These demonstrate that the
CO-detected SMGs occupy the high-metallicity regime above the critical
metallicity threshold at which grain growth in the ISM is expected to
dominate over stellar dust production.

The metallicities and dust-to-gas ratios of the SMGs show that they
lie in the same regime traced by the local group galaxies analysed by
\citet{Leroy_2011}, with the sample median falling on their trend
line.  The metallicity-based dust-to-gas ratios estimated for the
stacks of $z\sim$\,2.3 main-sequence galaxies by \citet{Shivaei_2022}
are also consistent with our observations.

The KAOSS galaxies overlap with the high-metallicity end of the
$z\sim$\,0 dwarf galaxy sample from \citet{RemyRuyer_2014}.  In
contrast, due to their much lower stellar masses the lower-metallicity
dwarf systems extend well below the critical threshold, exhibiting a
decline in their dust-to-gas ratios, which \citet{RemyRuyer_2014}
describe with a broken power law with a transition around $12 +
\log(\rm O/H) \sim 8.0$, below which stellar dust production dominates
and the dust-to-gas ratio drops steeply with declining
metallicity. The SMGs occupy exclusively the high-metallicity regime
above this transition, and their similar metallicity and dust-to-gas
ratios to the high-metallicity end of the local galaxy samples,
suggests that they share the same grain-growth-dominated dust
enrichment pathway, although the narrow metallicity range spanned by
the SMGs means we are unable to identify variation in dust-to-gas
ratio with metallicity within this high-redshift population.

In terms of theoretical simulations, the dust-to-gas ratios also track
the predicted variation with metallicity found for $S_{\rm 850\mu
  m}$\,$\geq$\,1\,mJy submillimetre-selected sources in the {\sc
  eagle} simulation \citep{McAlpine_2019}.  This suggests that the
dust production and grain growth mechanisms assumed in the simulations
are broadly correct, at least in the high-metallicity regime probed by
the SMGs.

%
%
\begin{figure*}
\centering
	\includegraphics[width=1\linewidth]{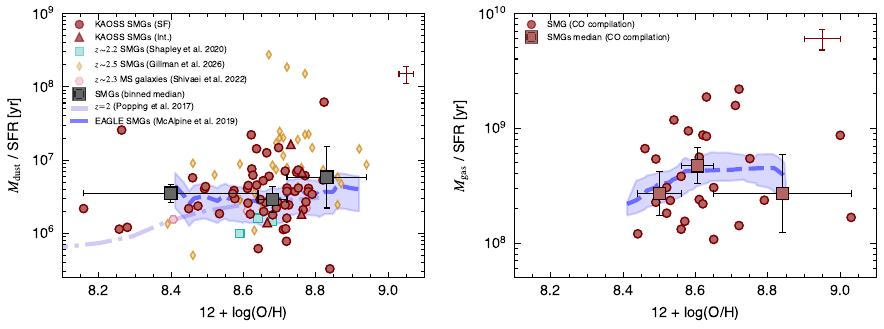}
    \caption{{\it Left:} Dust mass to star-formation rate as a
      function of gas-phase  metallicity (N2) for KAOSS SMGs.    We also show $z \sim $\,2.3 main sequence galaxies
      from \citet{Shivaei_2022}, $z \sim$\,2.2--2.5 SMGs from
      \citet{Shapley_2020} and \citet{Gillman_2026}.  Median ratios
      are calculated for the combined sample of SMGs (which comprise KAOSS, \citet{Shapley_2020} and \citet{Gillman_2026}) in equal number bins in metallicity and shown by the gray squares with the horizontal error denoting the range of metallicity in the bin, and the vertical errors showing the error on ther mean.  The dashed
      lines show the trend for submillimetre galaxies selected from
      the {\sc eagle} simulation by \citet{McAlpine_2019}, with the shaded region marking the 16$^{\rm th}$--84$^{\rm th}$ percentile range of the distribution.  The dot-dashed lines indicate the $z = $\,2 prediction of the
      semi-analytical model of \citet{Popping_2017}. The SMGs
      classed as Intermediate (``Int'') from Section~\ref{sec:agn} are
      identified. {\it Right:}
      Molecular gas mass relative to star-formation rate (i.e.,
      depletion time) for the compiled sample of SMGs with CO measurements  assuming $\alpha_{\rm CO}=$\,2.  This compilation comprises both  KAOSS and literature sources that have metallicity and CO-based gas mass measurements; see Section~\ref{sec:gas_masses} and Table A3.  Median gas
      depletion times for the SMGs in equal-bumber bins in metallicity are shown.  The
      typical uncertainty on individual galaxies is shown by an
      error bar in the upper right  of each panel.  We plot as a
      dashed line  the predicted trend  (and 16$^{\rm th}$--84$^{\rm th}$ percentile distribution width) in $M_{\rm gas}$/SFR with metallicity for galaxies selected from the {\sc eagle} simulation
      on the basis of their submillimetre flux densities (see
      \citealt{McAlpine_2019}).}
    \label{fig:dust_gas_sfr}
\end{figure*}

\subsection{Radiation field and gas depletion trends}
\label{sec:gas_depletion}

To investigate how efficiently the molecular gas reservoirs in SMGs
are converted into stars and dust, we next examine the radiation field
intensity ($\langle U \rangle$) and the gas depletion time
($M_{\rm gas}/{\rm SFR}$) as functions of metallicity.  The 
interstellar radiation field can be assessed through
$\langle U \rangle^{-1} \propto M_{\rm dust}/{\rm SFR} $,
where $M_{\rm dust}/{\rm SFR}$
also acts as a a proxy for characteristic dust temperature
\citep{Clemens_2013,Orellana_2017}.  Hence at a
fixed dust mass, a higher star-formation rate implies a stronger
radiation field heating the dust (and hence hotter dust).  Similarly,
the ratio $M_{\rm gas}/{\rm SFR}$ provides a characteristic depletion
timescale for the molecular gas component and, together with $M_{\rm
  dust}/{\rm SFR}$, probes the interplay between metal enrichment, ISM
growth processes, and star-formation efficiency in SMGs.  The gas
depletion timescale is also an important parameter for understanding
the visibility of bright submillimetre galaxies and hence to assess
the space density of any descendant populations.

The left panel of Figure~\ref{fig:dust_gas_sfr} shows the ratio of
dust mass to star-formation rate as a function of metallicity for the
KAOSS SMGs. Here we also include comparison samples of SMGs from
\citet{Shapley_2020} and \citet{Gillman_2026}, as well as main
sequence galaxies from \citet{Shivaei_2022}. The relatively flat trend
in the observations with metallicity indicates that $\langle U
\rangle$ does not vary strongly with metal enrichment once a moderate
metallicity is reached, suggesting that dust growth in the ISM tracks
star formation activity efficiently across this regime.  The binned
median trend of all the SMGs is in good agreement the predictions for
the submillimetre-selected sample from {\sc eagle} and the $z=$\,2
model from \citet{Popping_2017}.  However, we note that in the very lowest
metallicity SMGs there is a hint that they may tend towards lower $M_{\rm
  dust}/{\rm SFR}$ values (as predicted by the Popping et al.\ model),
implying elevated $\langle U \rangle$ at reduced enrichment levels,
consistent with less dust being available to reprocess the radiation
field per unit star formation activity.

The right panel of Figure~\ref{fig:dust_gas_sfr} shows the molecular
gas depletion timescale, $M_{\rm gas}/{\rm SFR}$, as a function of
metallicity, using the compiled dataset of CO-based molecular gas
measurements from Table~\ref{tab:CO_table}.  The binned median trend
in gas depletion timescale (or its inverse -- star-formation
efficiency) of the SMGs indicates a roughly constant gas depletion
timescale of $\sim$\,300\,Myrs for a fixed $\alpha_{\rm CO}=$\,2 (this would increase or decrease by a factor of two for an equivalent change in $\alpha_{\rm CO})$ across the metallicity range probed, indicating that the efficiency
with which molecular gas is converted into stars does not strongly
depend on metallicity once moderate enrichment has been
reached. Overall, this behaviour suggests that the elevated
star-formation efficiencies characteristic of SMGs are maintained
across a range of ISM enrichment conditions.

The observed gas depletion timescales (or star-formation efficiencies)
for the SMGs and their variation with metallicity are also broadly
consistent with the predictions for submillimetre-selected galaxies in
the {\sc eagle} simulation from \citet{McAlpine_2019}, as shown by the
track in Figure~\ref{fig:dust_gas_sfr}.  This indicates that the model
is reproducing the star-formation efficiency in these strongly
star-forming galaxies,  suggesting that the fiducial recipes used in {\sc eagle} to partition  the gas reservoir into molecular gas and to relate molecular gas surface density to  star formation surface density \citep[e.g.,][]{Somerville_2015} are a reasonable description of the processes happening within SMGs.

\subsection{Gas fractions and feedback}
\label{sec:gas_fractions}

The gas fraction, defined here as $\mu_{\rm gas} = M_{\rm
  gas}/M_{\ast}$, provides a complementary diagnostic to the
star-formation efficiency, tracing the balance between the available
fuel for star formation and the assembled stellar mass. In combination
with metallicity, $\mu_{\rm gas}$ probes the interplay between gas
accretion and ejection, enrichment, and stellar mass growth, and
therefore constrains the evolutionary state of massive star-forming
systems at $z\sim$\,2.

Molecular gas masses are inferred for the full KAOSS SMG sample by
converting their \magphys\ dust masses using the median dust-to-gas
ratio from the subset of SMGs with CO observations from
Table~\ref{tab:CO_table}.  The resulting gas fractions have a median
$\mu_\mathrm{gas} = $\,0.49$\pm 0.12$ (16$^{\rm th}$--84$^{\rm th}$
percentile range 0.21--2.6).\footnote{The median gas fraction for the
CO-detected SMGs is: $\mu_\mathrm{gas} = $\,0.61$\pm 0.12$ (16$^{\rm
  th}$--84$^{\rm th}$ percentile range 0.28--1.9). }  This is
consistent with the values derived for typically brighter SMGs at
$z\sim$\,2 in the CO survey from \citet{Birkin_2021}, when adopting
$\alpha_{\rm CO}$\,$=$\,2: $\mu_\mathrm{gas} = $\,0.56$\pm 0.11$.

The estimated gas fractions vary linearly with the assumed CO-to-gas
conversion factor, $\alpha_{\rm CO}$. While intermediate values
($\alpha_{\rm CO}\sim$\,3--4) have been suggested for high-redshift
discs \citep[e.g.,][]{Cassata20}, dynamical studies of SMGs tend to
favour lower values \citep[e.g.,][]{Amvrosiadis_2025, Boogaard26},
perhaps due to their compact, high-density gas reservoirs.  Varying
$\alpha_{\rm CO}$ across values typical of compact starbursts such as
ULIRGs: $\alpha_{\rm CO}\sim$\,1\,M$_\odot$ (K\,km\,s$^{-1}$
pc$^2$)$^{-1}$
\citep{Downes_1998,Solomon_2005,Tacconi_2006,Tacconi_2008}, or a Milky
Way-like value of $\alpha_{\rm CO}\sim$\,4, will  decrease or
increase the gas fractions by a factor of $\sim$\,2 respectively: 
$\mu_\mathrm{gas} = $\,0.28$\pm 0.06$ to $\mu_\mathrm{gas} = $\,1.1$\pm 0.2$.
However, we stress that high values of $\alpha_{\rm CO}\gtrsim$\,3--4
are inconsistent with kinematic limits on the enclosed mass on $\sim$\,5--10\,kpc scales in SMGs \citep[e.g.,][]{Amvrosiadis_2025}.

Comparing the SMGs to the equivalent sources from the {\sc eagle}
cosmological hydrodynamical simulation selected to lie at $z$\,$>$\,1
with $S_{\rm 850\mu m} \geq $\,1\,mJy \citep{McAlpine_2019}, shows
that they exhibit very similar gas fractions (within a 10\,kpc
aperture), with a median $\mu_\mathrm{gas} = $\,0.42\,$\pm$\,0.14 and
a somewhat narrower 16$^{\rm th}$--84$^{\rm th}$ percentile range of
0.27--0.70.

%
%
\begin{figure}
\centering
	\includegraphics[width=1\linewidth]{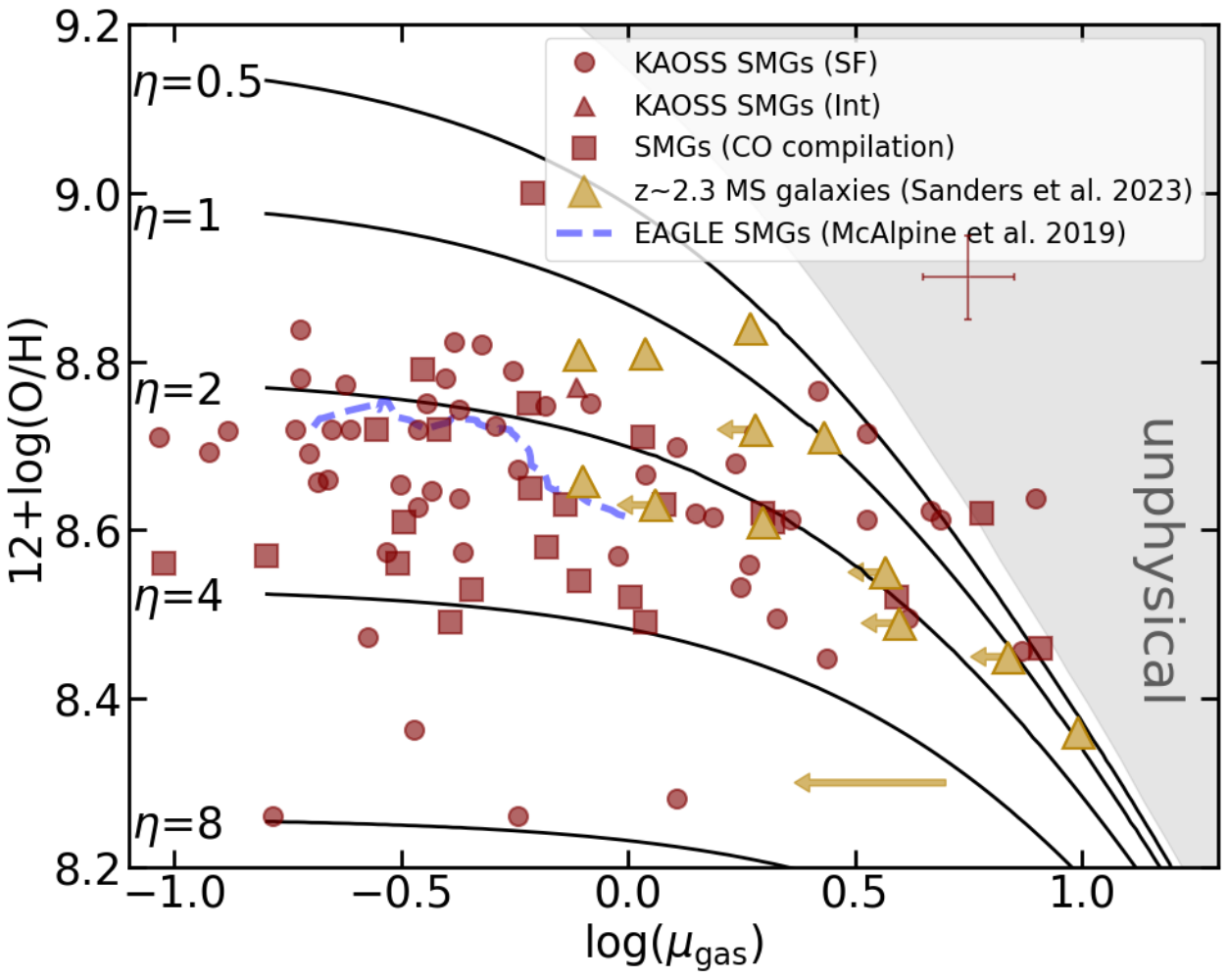}
    \caption{Distribution of the KAOSS SMG's metallicities as a function of 
    their gas fractions,
      $\mu_{\rm gas}$, following \citet{Sanders_2023}.
      Three samples are plotted: the SMGs with gas masses derived from
      CO in Section~\ref{sec:gas_masses}, the full KAOSS SMG sample
      with gas masses estimated from their dust masses
      and an assumed  gas-to-dust ratio, and the detections or limits on $z\sim$\,2.3
      star-forming galaxies from \citet{Sanders_2023}. The arrow at
      the bottom of plot shows the median shift in gas fraction for
      the latter sample when a uniform value of $\alpha_{\rm CO}=$\,2
      is adopted in place of the recipe used by \citet{Sanders_2023}.
      The dashed line shows the trend for the SMGs in the {\sc eagle}
      simulation from \citet{McAlpine_2019}.  The solid lines show
      predicted tracks for the gas regulator model of
      \citet{Lilly_2013} for different choices of the outflow mass
      loading factor $\eta$.  The unphysical region corresponds to
      $\eta <$\,0.  A typical error on the KAOSS points is shown in
      top-right. Shifting the assumed $\alpha_{\rm CO}=$\,2 up or down by a 
      factor of two would result in a corresponding shift of 
      all of the KAOSS points by 0.3 or $-0.3$ dex respectively, but this would have marginal impact on the derived  outflow mass loading factor. }
    \label{fig:mu_mol_Z}
\end{figure}

Figure~\ref{fig:mu_mol_Z} shows the distribution of SMGs as a function
of gas fraction, $\mu_{\rm gas}$, and metallicity.  The SMGs with gas
masses derived from CO are plotted, along with the full KAOSS SMG
sample where gas masses are estimated from the dust masses and the
median gas-to-dust ratio.  In addition  $z\sim$\,2.3 star-forming
galaxies from \citet{Sanders_2023} are shown.  Following that work, we
overlay on this plot
 tracks from the gas regulator model of \citet{Lilly_2013}.  The
different tracks correspond to different outflow mass loading factors,
$\eta$, with $\eta = \dot{M}_{\rm out}/{\rm SFR}$, where $\dot{M}_{\rm
  out}$ is the mass outflow rate from feedback-driven winds.
 
The median outflow mass loading factor derived for the CO compilation
sample is $\eta=$\,2.25\,$\pm$\,0.14, and $\eta=$\,2.7\,$\pm$\,0.4 for
the full KAOSS sample.  This compares to $\eta \sim$\,2 for the less
active and less massive galaxies in \citet{Sanders_2023}, although
changing their assumed metallicity-based $\alpha_{\rm CO}$ to a
uniform $\alpha_{\rm CO}=$\,2 would shift this estimate to higher
$\eta$ (see Figure~\ref{fig:mu_mol_Z}).  The trend of metallicity with
gas fraction for the submillimetre galaxies from {\sc eagle} provides
a reasonable description of the distribution for the KAOSS sample.

Using the dust-based gas masses for the full sample, we estimate a median
gas consumption timescale from  the on-going star
formation, $M_{\rm gas}/{\rm SFR}$, of 300\,$\pm$\,30\,Myrs (assuming $\alpha_{\rm CO}=$\,2), in agreement with the value for the CO compilation in Section~\ref{sec:gas_depletion}. However, including the  mass loading factor
for outflowing gas based on the simple gas
regulator model would reduce the gas depletion time
for the KAOSS SMGs, $M_{\rm gas}/({\rm SFR}+\dot{M}_{\rm out})$, to
$\sim 90\pm 30$\,Myrs (or $\sim 50$\,Myrs assuming $\alpha_{\rm CO}\sim$\,1), in the absence of significant gas accretion.

The mass loading of outflows is a key diagnostic between different
feedback prescriptions in theoretical simulations.  \citet{Mitchell20}
compare the variation of $\eta$ as a function of halo mass between six
semi-analytic and numerical galaxy formation models.  Assuming the
characteristic halo mass of $M_{\rm halo}
\sim$\,10$^{12.8}$\,M$_\odot$ for $z\sim$\,2 SMGs from
\citet{Stach_2021} and the median $\eta \sim $\,2.5 from
Figure~\ref{fig:mu_mol_Z} on galaxy scales, the comparisons in
\citet{Mitchell20} show good agreement with the predictions from {\sc
  eagle}, as well as the {\sc galform} semi-analytic model and the
L-galaxies model \citet{Henriques15}.  The other models they compare
to predict significantly lower mass loading factors, $\eta
\lesssim$\,1.  

Thus the observations of the metallicities and gas
fractions of the KAOSS SMGs suggest moderate mass loss from the
galaxies, potentially driven by their intense star formation.
However, the absence of detectable broad components in the emission
lines of these systems in Section~\ref{sec:agn} and the similarity
between their CO and optical emission line widths may indicate that
the typical wind velocities are comparable to the rotation velocities
of the galaxies and hence that this out-flowing material is unlikely
to escape the halos.  This has implications for the early metal
enrichment of (and entropy injection into)  the intracluster and intragroup
medium \citep{Mantz17,Flores21}.

%
%
\begin{figure*}
    \centering
    \includegraphics[width=1\textwidth]{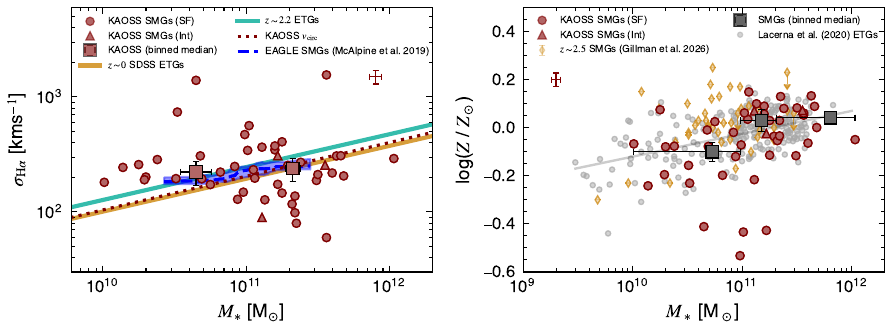}
    \caption{{\it Left:} Inclination-corrected integrated H$\alpha$
      line widths as a function of stellar mass for KAOSS
      SMGs. Dispersions are derived from the narrow H$\alpha$ emission
      line component and are crudely corrected for projection effects
      by dividing by $\sin(\langle i \rangle)$ where $\langle i
      \rangle = 57^\circ$, the expected mean inclination for randomly
      oriented discs \citep{Law_2009}.  We also show the median and
      bootstrap errors of the KAOSS SMGs above and below M$_\ast =
      10^{11}$\,M$_\odot$.  For comparison, we show the
      local $z\sim $\,0 stellar mass--velocity dispersion relation for
      early-type galaxies from SDSS \citep{Hyde_2009} and the same
      relation evolved to the median redshift of $z\sim$\,2.2 for the
      KAOSS sample using the redshift-dependent prescription of
      \citet{Cannarozzo_2020}.  We plot the predicted relation for SMG
      analogues selected from the {\sc eagle} cosmological simulations
      ($z > $\,1 and $S_{\rm 850\mu m}$\,$\geq$\,1\,mJy);
      \citealt{Schaye_2015,McAlpine_2019}) as a running median with
      1-$\sigma$ confidence shaded area. In both panels, KAOSS SMGs
      classed as Intermediate (Section~\ref{sec:agn}) are
      indicated. The typical random uncertainty on the KAOSS SMGs is
      indicated by an error bar in the top-right corner.  
      {\it Right:}
      Metallicity as a function of stellar mass for KAOSS SMGs in
      units of solar metallicity.  We also plot the $z\sim$\,2.5 SMGs
      from \citet{Gillman_2026} and we show the median metallicities
      of all SMGs in equal-number bins of stellar mass as large
      squares with error bars on the stellar masses indicating the
      width of the corresponding bin.  For comparison we plot the
      $z\sim $\,0 early-type galaxies (ETGs) from \citet{Lacerna_2020}
      and a linear fit to their trend as the solid line.  The typical
      uncertainty on the KAOSS SMGs is indicated by an error bar in
      the top-left.  }
    \label{fig:sigma_metallicity_mass}
\end{figure*}

\subsection{Gas kinematics}
\label{sec:kinematics}

We next examine how the observed velocity dispersions of the KAOSS
SMGs relate to their stellar masses in the context of established galaxy
scaling relations.  The intrinsic velocity dispersions are calculated
from the FWHM of the narrow \halpha\ Gaussian profile component of the
spectral fits which have been corrected for the instrumental resolution
(Table~\ref{tab:kaoss_redshifts}): $\sigma^{\rm obs}_{\rm
  H\alpha}={\rm FWHM}/2.35$.  The non-AGN-host KAOSS SMGs span an
order of magnitude in $\sigma^{\rm obs}_{{\rm H}\alpha}$, with a
median and bootstrap uncertainty of $\sigma^{\rm obs}_{{\rm H}\alpha}
= 200 \pm 13$\,km\,s$^{-1}$ (16$^{\rm th}$--84$^{\rm th}$ percentile
range 90--310\,km\,s$^{-1}$).

These integrated dispersions are corrected statistically for
inclination assuming a simple model for the kinematics of SMGs as
randomly inclined rotating discs, to give a measure which is comparable
to velocity dispersion expected from the virial theorem for a
dispersion-dominated descendant \citep[see][]{Amvrosiadis_2025}.  The
correction is a factor of $1/\sin(\langle i \rangle)$ where $\langle i
\rangle = 57^\circ$ is the expected mean inclination for randomly
oriented discs \citep{Law_2009}: $\sigma_{\rm H\alpha}=\sigma^{\rm
  obs}_{\rm H\alpha} / \sin(\langle i \rangle)$.  Resolved kinematic
analysis of a subset of KAOSS SMGs by \citet{Birkin_2024} supports
this approach, showing that many systems exhibit ordered velocity
gradients consistent with rotating discs, from which direct rotation
velocity measurements $V_\mathrm{rot}$ can be obtained.

The left panel of Figure~\ref{fig:sigma_metallicity_mass} places the
 KAOSS SMGs (corrected assuming an average inclination of $57^\circ$) in the velocity dispersion--stellar
mass plane alongside the local early-type galaxy relation from
\citet{Hyde_2009}, and the same relation evolved to $z \sim $\,2.2
following \citet{Cannarozzo_2020}\footnote{Adopting an evolution
parameter of $\zeta = $\,0.2 appropriate for the general early-type
galaxy population.}.

There is little variation in $\sigma_{{\rm H}\alpha}$ with stellar
mass (a linear fit gives a gradient of $0.05\pm 0.16$, consistent both with zero and the gradient of 0.28 for the $z\sim$\,0 early-type galaxies from \citet{Hyde_2009}), with the median velocity dispersion at $M_\ast >
$\,10$^{11}$\,M$_\odot$ agreeing with the local relation, at $\sim 0.9
\pm 0.1$ the expected $\sigma_{{\rm H}\alpha}$, but lying below the
$z\sim$\,2.2 predicted value.  While at $M_\ast <
$\,10$^{11}$\,M$_\odot$, the sample exhibit the opposite behaviour
with the median dispersion of the KAOSS SMGs lying $\sim 1.6 \pm 0.3$
times above the local relation, but in broad agreement with the
predicted trend at $z\sim$\,2.2.  Differences in the applicability of
the simple disc inclination correction as a function of mass may be in part
responsible for these offsets.

Figure~\ref{fig:sigma_metallicity_mass}  also shows the predicted distribution for KAOSS SMG analogues in the {\sc eagle} cosmological simulations  with $z > $\,1 and  $S_{\rm 850\mu m}\geq$\,1\,mJy \citep{McAlpine_2019}.  The KAOSS SMGs are in good agreement with the median velocity dispersions predicted by {\sc eagle} across the stellar mass range probed.

The KAOSS sample  exhibits substantial scatter of $\sim$\,50 per cent around either the local or evolved $M_\ast$--$\sigma$ relations.   This is likely to be primarily driven by the absence of source-specific corrections for inclination, which are expected to be of a similar
order of magnitude, but contributions from systems with disturbed kinematics may also increase the scatter.  
Indeed, the resolved kinematic analysis of a subset of the KAOSS SMGs by
\citet{Birkin_2024} indicated that 63\,$\pm$\,15 per cent of the
spatially resolved KAOSS sources they analysed had disc-like
kinematics with rotational to dispersion support ratios of $v_{\rm
  rot}/\sigma_0 \geq$\,1.5.  However, the remaining $\sim$\,40 per cent are
either apparently pressure-supported or display complex kinematics.
This diversity is expected for a population spanning a range of
evolutionary stages and merger configurations, and is broadly
consistent with {\it JWST} morphological studies which show $\sim$\,40
per cent of SMGs appear to be undisturbed discs in the rest-frame
optical, $\sim$\,40 per cent are disturbed discs or potential minor
mergers and the remaining $\sim$\,20 per cent are major mergers
\citep[e.g.,][]{Gillman_2024,McKinney25}.

\subsection{Metallicities and  chemical enrichment}
\label{sec:disc_metal}

Even though they lie at $z \sim $\,2--3, KAOSS SMGs appear to exhibit
near-solar metallicities (Section~\ref{sec:metallicity}), not
withstanding the limitations of the N2 metallicity indicator at these
redshifts \citep{Shapley_2015}.  One observational caveat applies to
these rest-frame optical measurements for SMGs: the N2 diagnostic
probes only the ionised gas that is not completely obscured by
dust. In these systems, in which dust attenuation towards the rest-frame
optically-detected stellar continuum is estimated to be $A_V \sim $\,2--4  
and where nebular attenuations are
expected to be correspondingly higher, the densest star-forming clumps
-- which are likely to be the most chemically enriched -- are
effectively invisible at rest-frame optical wavelengths
\citep[e.g.,][]{Simpson_2017}. The measured metallicities therefore represent
lower limits to the actual average Oxygen abundance of the
galaxy. True ISM-averaged metallicities in KAOSS SMGs are likely at or
above solar, strengthening the case for advanced chemical evolution at
$z \sim $\,2--4, as demonstrated by work with far-infrared
fine-structure lines
\citep[e.g.,][]{Nagao_2011,Rigopoulou_2018,Tadaki_2018,deBreuck_2019}.
These implied high metallicities may reflect the high star-formation
rates and short star-formation timescales characteristic of these
systems, which rapidly process large gas reservoirs and are expected
to distribute the nucleosynthetic products throughout their ISM via
supernova-driven outflows.

The right-hand panel of Figure~\ref{fig:sigma_metallicity_mass} 
compares the gas-phase metallicities of the KAOSS SMGs to the stellar metallicities of early-type galaxies at $z\sim$\,0 as a function of their stellar mass.
Present-day massive
early-type galaxies are observed to be metal-rich systems, with stellar
metallicities at or above solar \citep{Worthey_1992,Conroy_2014}.  The
binned median metallicities in the  SMGs, from KAOSS and \citet{Gillman_2026}, in
Figure~\ref{fig:sigma_metallicity_mass} are consistent with the linear
trend fit to the local early-type galaxies at the same stellar masses.

While gas-phase and stellar metallicities trace different components
and cannot be compared directly on a one-to-one basis, the similarity
in their distributions is consistent with SMGs forming the metal-rich
stellar populations that characterise massive early-type galaxies in
the local Universe.  The near-solar gas-phase metallicities of KAOSS
SMGs, which set a lower bound on the ISM-averaged enrichment level,
are therefore compatible with the chemical state expected for galaxies
that will evolve into present-day early-type galaxies. The relatively
narrow metallicity distribution of KAOSS SMGs ($\sigma \sim$\,
0.15\,dex at fixed stellar mass) may be further support for the
picture that SMGs represent a fairly uniform phase of rapid chemical
evolution, during which the ISM is rapidly enriched as the bulk of the
stellar mass is assembled, although the saturation of the N2
metallicity tracer is likely to play a part.  In the evolutionary context, is is also useful to note that the gas-phase metallicities found in the KAOSS SMGs are also similar to the stellar metallicities measured for massive ``quiescent'' galaxies at $z\sim $\,1--2 \citep{Estrada-Carpenter_2019,Carnall_2022,Beverage_2024}, consistent with the SMGs being the progenitors of this population.

\subsection{Comparisons with SMGs from the {\sc eagle} simulation}
\label{sec:disc_theory}

As was noted in the Introduction, the extreme nature of SMGs -- in terms of their 
high redshifts, high masses and high star-formation rates -- has meant that their
properties provide stringent tests of galaxy formation models  \citep[e.g.,][]{Baugh_2005,Hayward_2021,Lovell_2021}.   \citet{McAlpine_2019} analysed a range of 
predicted properties of sources from the {\sc eagle} simulation, based on {\sc skirt} post-processing, selected to have $S_{850\mu m}\geq $\,1\,mJy and $z>$\,1.  They compared these to constraints from a heterogeneous mix of observational studies.

We have analysed the same simulated galaxies used
in \citet{McAlpine_2019} and compared their predicted properties to those for the 
KAOSS SMGs.   These comparisons are shown in Figures~\ref{fig:dust_stellar}, \ref{fig:dust_gas}, \ref{fig:dust_gas_sfr}, \ref{fig:mu_mol_Z} and
\ref{fig:sigma_metallicity_mass}.  These comprise comparisons as a function of metallicity
of the ratios of dust-to-stellar mass, dust-to-gas,  dust-to-SFR, gas-to-SFR and gas-to-stellar mass, as well as the variation of velocity dispersion with stellar mass.  
The {\sc eagle} predictions for  submillimetre-selected galaxies appear to adequately
reproduce the observed trends in the dust, gas and metal properties
seen in the KAOSS sample.
As also noted by \citet{McAlpine_2019},  these $S_{\rm 850\mu m}\geq$\,1\,mJy galaxies lie in halos with masses of $\log_{10} M_{\rm halo} =$\,13.0$^{+0.15}_{-0.05}$, in agreement with the observational estimate of $\log_{10} M_{\rm halo}
=$\,12.8$^{+0.3}_{-0.4}$ from the AS2UDS survey by \citet{Stach_2021}, from which the bulk of the KAOSS sample is drawn.  In the simulations,
the descendants of the $S_{\rm 850\mu m}\geq$\,1\,mJy galaxies
typically reside in large groups or low-mass clusters with halo masses
of $\log_{10} M_{\rm halo} \sim$\,13.8 at $z\sim 0$, with all
present-day galaxies with stellar masses of $\log_{10} M_{\ast}
\geq$\,11.5 having an SMG predecessor \citep[see
  also][]{Dudzeviciute_2020}.  
  
While these observational comparisons suggest that many of the predicted properties of submillimetre-selected sources from {\sc eagle} appear to agree with the observed properties of SMGs from KAOSS,  we caution that the 
inferred volume densities of simulated SMGs at $z\gtrsim$\,1 in {\sc eagle}  \citep{McAlpine_2019} are lower than the observations, as are the number
counts of submillimetre sources \citep[e.g.,][]{Lovell_2021}. Further tuning is 
therefore necessary to match all the observations, with the most profitable route
being to look at mechanisms  to increase the rate at which dust is formed in the simulated galaxies (or reduce its destruction rate, \citet{Narayanan26}).

\subsection{SMGs as the progenitors of massive early-type galaxies}
\label{sec:etgs}

Finally, we briefly summarise the observational evidence that links  SMGs to  potential descendant populations.

Figure~\ref{fig:sigma_metallicity_mass} 
shows that the average velocity dispersion and stellar masses of the SMGs are consistent with those of present-day massive early-type galaxies (spheroids are the dominant local population at these masses, e.g., \citealt{Kelvin_2014,Moffett_2016}), which have space densities of order $\sim$\,10$^{-4}$\,Mpc$^{-3}$,
approximately matching the duty-cycle corrected space density of SMGs \citep[e.g.,][]{Dudzeviciute_2020}.   Figure~\ref{fig:sigma_metallicity_mass} also shows that the gas-phase metallicities  of the KAOSS SMGs closely trace the trend of  metallicity with stellar mass in  local early-type galaxies  \citep{Lacerna_2020}.   This indicates that these
systems already possess chemically enriched interstellar media comparable to that which formed the stellar populations of present-day early-type galaxies with similar stellar masses.  

The comparable dynamical properties, stellar masses and metallicities of
SMGs and massive $z\sim$\,0 early-type galaxies adds to a growing body
of evidence that submillimetre galaxies possess many of the characteristics expected for their progenitors.  These include their 
high redshifts, as a proxy for mass-weighted $z\sim$\,0 age
\citep[e.g.][]{Simpson_2014,Dudzeviciute_2020}; space densities \citep[e.g.,][]{Chapman_2005,Miettinen_2017,Dudzeviciute_2020}; 
high star-formation rates and correspondingly short formation times; high stellar masses
\citep[e.g.,][]{Miettinen_2017,Dudzeviciute_2020}; high dynamical masses
\citep[e.g.,][]{Birkin_2024,Amvrosiadis_2025}; large halo masses
\citep[e.g.,][]{Hickox_2011,Wilkinson_2017,Stach_2021}; compact stellar sizes and high central stellar
densities \citep[e.g.,][]{Hodge_2016,Smail_2023,Gillman_2024}; and now high metallicities
(Figure~\ref{fig:sigma_metallicity_mass}).  

Given this substantial
weight of evidence, it is reasonable to conclude that submillimetre galaxies represent
the highly-obscured formation of the most massive and oldest galaxies
 in the Universe through a rapid process ($\mathcal{O}$ $\sim$\,100\,Myrs) that builds the bulk of
their stellar populations via a critically unstable, massive gas
disc at $z\sim$\,2--3, which is subsequently reconfigured into a
spheroidal form.

\section{Conclusions}
\label{sec:conclusions}

We have presented a spectroscopic survey of 394 ALMA-identified
submillimetre galaxies from the KAOSS ESO Large Programme, using VLT/KMOS
integral field spectroscopy targeting the UDS, ECDFS/GOODS-S, and
COSMOS fields.  Our findings are summarised as follows:

\begin{enumerate}

    \item Emission lines are detected in the spectra of 121 SMGs (31
      per cent). Applying a signal-to-noise threshold of ${\rm S/N} >
      $\,3, we construct a sample of 88 KAOSS SMGs with spectroscopic
      redshifts, classified as $Q = $\,1 (confident redshift, 35
      sources), $Q = $\,2 (clear lines but uncertain identification,
      35 sources), and $Q = $\,3 (tentative redshifts, 19 sources).
      The median redshift of this sample is $z = 2.22 \pm 0.06$ and
      agrees with previous spectroscopic SMG surveys, indicating that
      the KAOSS sample is representative of the broader SMG population
      at cosmic noon.

    \item Based on the {\sc magphys} multi-wavelength SED fits, the
      KAOSS SMGs have a median star-formation rate of ${\rm SFR} = 215
      \pm 17$\,M$_\odot$yr$^{-1}$ and stellar mass of
      $\log_{10}(M_\ast/$M$_\odot) = 11.1 \pm 0.1$. The majority are
      consistent with lying on the star-forming main sequence relation
      at their redshifts.

    \item We identify $\sim$\,20 per cent of the spectroscopic KAOSS
      SMGs as candidate AGN hosts using five independent diagnostics
      combining X-ray detection, mid-infrared excess, radio excess,
      broad emission-line width, or {\it JWST}/NIRCam point-source
      morphology.  Using these classifications to identify a purely
      star-forming population we still find a range in [N\,{\sc
          ii}]/H$\alpha$ values with $\sim$\,30 per cent consistent
      with [N\,{\sc ii}]/H$\alpha$\,$=$\,1 indicating chemical
      enrichment to solar metallicities and above.

    \item Without correction for dust attenuation the H$\alpha$
      derived star-formation rates for the SMGs are $\sim$\,2--3 per
      cent of those derived from their far-infrared luminosities.
      Correcting for dust attenuation, using their individual
      \magphys-derived $A_V$, the H$\alpha$ derived star-formation
      rates of the SMGs broadly recovers their far-infrared derived
      star-formation rates.  However, there is considerable scatter
      between the two estimates which we suggest demonstrates that,
      while it works on average, a simple foreground dust screen does
      not give a perfect description of the multi-component dust
      geometry in these systems and that far-infrared luminosity
      remains the most reliable star-formation rate indicator for
      these very dusty galaxies.

    \item Using the N2 indicator the median gas-phase metallicity of
      the SMGs is $12+\log({\rm O/H}) = 8.66 \pm 0.02$.  This is
      broadly consistent with the mass--metallicity relation and the
      fundamental metallicity relation at $z \sim $\,2. However, these
      estimated metallicities are likely to be lower limits to the
      true ISM-averaged enrichment, as the densest, most chemically
      evolved regions are probably opaque to rest-frame optical
      emission, implying true metallicities at or above solar.

    \item Dust mass relations ($M_\mathrm{dust}/M_\ast$,
      $M_\mathrm{dust}/\mathrm{SFR}$) show weak dependence on
      metallicity, while the dust-to-gas ratios ($\delta_{\rm DGR}$)
      are consistent with the ISM grain-growth regime predicted by
      dust evolution models. The inferred median gas fraction
      $\mu_\mathrm{gas} = 0.49$\,$\pm$\,0.12 (adopting $\alpha_{\rm CO}=$\,2) confirms that KAOSS SMGs
      are gas rich systems with short depletion times (although the
      precise values are sensitive to the assumed $\alpha_{\rm CO}$
      conversion factor).  The metallicity--gas fraction trend for the
      SMGs suggests moderately mass-loaded outflows, $\dot{M}_{\rm
        out}/{\rm SFR} \sim$\,2--3, within the framework of a gas
      regulator model.

We infer outflow mass loading factors of  $\eta = \dot{M}_{\rm out}/{\rm SFR}\sim $\,2.5 using the simple gas regulator model from \citet{Lilly_2013}.  This implies depletion times for the molecular gas reservoirs in the SMGs of $\sim 90\pm 30$\,Myrs for an assumed $\alpha_{\rm CO}=$\,2.   The large
    outflow rates for metal-enriched gas has implications for the early metal
enrichment of (and entropy injection into)  the intracluster and intragroup
medium \citep{Mantz17,Flores21}.

    \item The median ionised gas velocity dispersion for the SMGs is
      $\sigma^{\rm obs}_{{\rm H}\alpha} = 200 \pm 13$\,km s$^{-1}$
      (16$^{\rm th}$--84$^{\rm th}$ percentile range
      90--310\,km s$^{-1}$).  From a comparison of molecular and
      ionised gas kinematics for a subset of star-forming KAOSS
      sources we derive a median ratio of H$\alpha$ to mid-$J$ CO
      velocity dispersion of 0.90\,$\pm$\,0.15, suggesting that the
      bulk motions of the molecular and ionised gas in these systems
      are broadly similar.  Statistically correcting these estimates
      of the galaxy kinematics for inclination (assuming they are
      randomly orientated discs) places typical KAOSS SMGs on the local
      Faber--Jackson relation for early-type galaxies within the
      uncertainties, providing a direct dynamical link to the massive
      early-type galaxy population at $z\sim 0$.

    \item The median gas-phase metallicity estimates as a function of
      stellar mass for the star-forming KAOSS SMGs follow the stellar
      metallicity -- stellar mass trend for local early-type galaxies
      indicating the ISM enrichment in the SMGs is consistent with
      them evolving into local early-type galaxies.

\end{enumerate}

Taken together with prior evidence from the literature on SMG
redshifts, halo masses, stellar sizes,  dynamical masses, and space densities, we conclude that submillimetre galaxies likely represent the 
dominant formation channel of the most massive and oldest galaxies in the
Universe: local massive spheroids.  The submillimetre galaxies correspond to  
a phase of  highly-obscured, rapid formation of the the bulk of the descendant's stellar mass through critically unstable, massive gas discs at high redshift that are
subsequently reconfigured into a spheroidal form.

\section*{Acknowledgements}
We thank the Referee for their constructive comments which  improved the
content and clarity of this paper.
DJT acknowledges the support of Science and Technology Facilities
Council (STFC) studentship (ST/X508354/1). All Durham co-authors
acknowledge STFC consolidated grant ST/X001075/1. UD and BG
acknowledge support from Villum Fonden under project grant 53120.  FXA
acknowledges the support from the National Natural Science Foundation
of China (12303016), the Natural Science Foundation of Jiangsu
Province (BK20242115) and Yunnan Revitalization Talent Support Program
Young Talent Project.  The KMOS data is based on observations
collected at the European Southern Observatory under ESO programme
1103.A-0182.  This paper also makes use of the following ALMA data:
ADS/JAO.ALMA\#2018.1.01871, \#2019.1.01528, \#2019.1.01537,
\#2019.1.01537, \#2021.1.01500, \#2023.1.00367 \#2024.A.00007.  ALMA
is a partnership of ESO (representing its member states), NSF (USA)
and NINS (Japan), together with NRC (Canada), NSTC and ASIAA (Taiwan),
and KASI (Republic of Korea), in cooperation with the Republic of
Chile. The Joint ALMA Observatory is operated by ESO, AUI/NRAO and
NAOJ. The National Radio Astronomy Observatory is a facility of the
National Science Foundation operated under cooperative agreement by
Associated Universities, Inc.  This work is also based in part on
observations made with the NASA/ESA/CSA {\it James Webb Space
  Telescope}.  The {\it JWST} data were obtained from the Mikulski
Archive for Space Telescopes at the Space Telescope Science Institute,
which is operated by the Association of Universities for Research in
Astronomy, Inc., under NASA contract NAS 5-03127.  This study has made
extensive use of NASA’s Astrophysics Data System Bibliographic
Services.  This research has made use of the NASA/IPAC Infrared
Science Archive, which is funded by the National Aeronautics and Space
Administration and operated by the California Institute of Technology.
Extensive use was made of {\sc topcat} \citep{Taylor05}.

\section*{Data Availability}

The spectroscopic redshifts, emission-line measurements, and derived
physical properties presented in this paper are available in
machine-readable form via the online journal.  The KMOS data cubes for
the full KAOSS sample can be obtained through the ESO Science Archive
at \url{https://archive.eso.org/eso/eso_archive_main.html}.  The ALMA
imaging data underlying this work is available from the ALMA Science
Archive at \url{https://almascience.eso.org}.  Some of the
observations analysed in this work were made with the NASA/ESA/CSA
{\it James Webb Space Telescope} and are drawn from the PRIMER survey
in UDS and COSMOS, and from the JADES survey in ECDFS/GOODS-S field
(DOI: 10.17909/z7p0-8481 and DOI: 10.3847/1538-4365/ae3163
respectively).  All datasets are publicly available through the
Mikulski Archive for Space Telescopes (MAST):
\url{https://mast.stsci.edu}. The JADES imaging products, including
reduced NIRCam mosaics and associated catalogues, can be accessed
through \url{https://jades-survey.github.io/scientists/data.html}.
Some of the data products presented herein were retrieved from the
DAWN {\it JWST} Archive (DJA). DJA is an initiative of the Cosmic Dawn
Center (DAWN), which is funded by the Danish National Research
Foundation under grant DNRF140.

\bibliographystyle{mnras}
\bibliography{paper}

\appendix
\setcounter{table}{0}
\renewcommand{\thetable}{A\arabic{table}}
\setcounter{figure}{0}
\renewcommand{\thefigure}{A\arabic{figure}}

%
%
\begin{figure*}
\centering
	\includegraphics[width=1\linewidth]{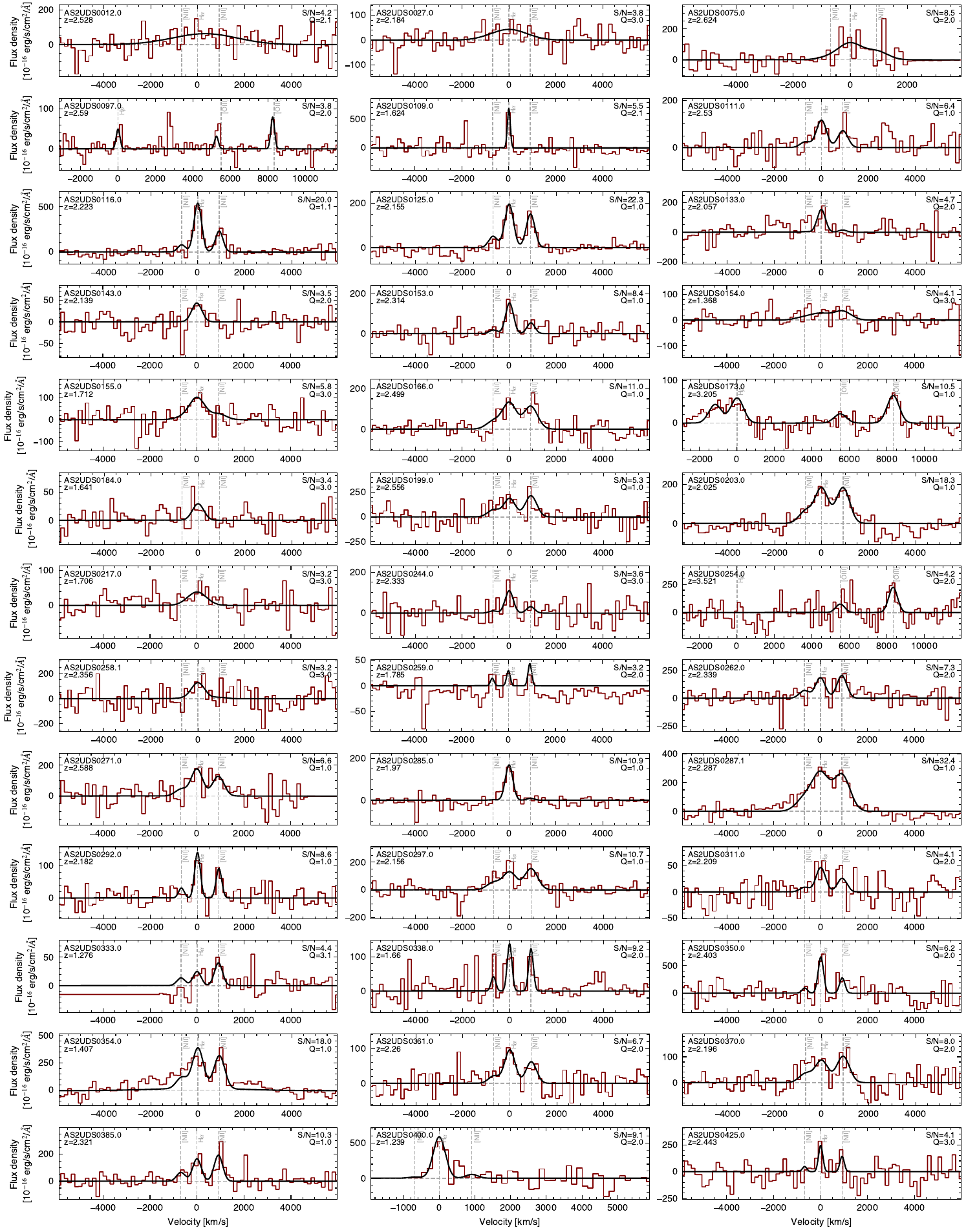}
    \caption{KMOS integrated spectra of KAOSS SMGs with reliable
      redshifts (${\rm S/N} > 3$ or $Q<3$, excluding the two [S{\sc
          iii}] sources), sorted by ID and extracted using optimised
      apertures (0.6--1.4$''$ diameter). Solid curves show the
      best-fitting H$\alpha$+[N\,\textsc{ii}] or
      H$\beta$+[O\,\textsc{iii}] models where detected. Key emission
      lines are indicated by dashed lines, and each panel is annotated
      with the source ID, spectroscopic redshift, S/N, and quality
      flag.}
    \label{fig:kaoss_all_spectra}
\end{figure*}
\begin{figure*}
\ContinuedFloat
\centering
    \includegraphics[width=1\linewidth]{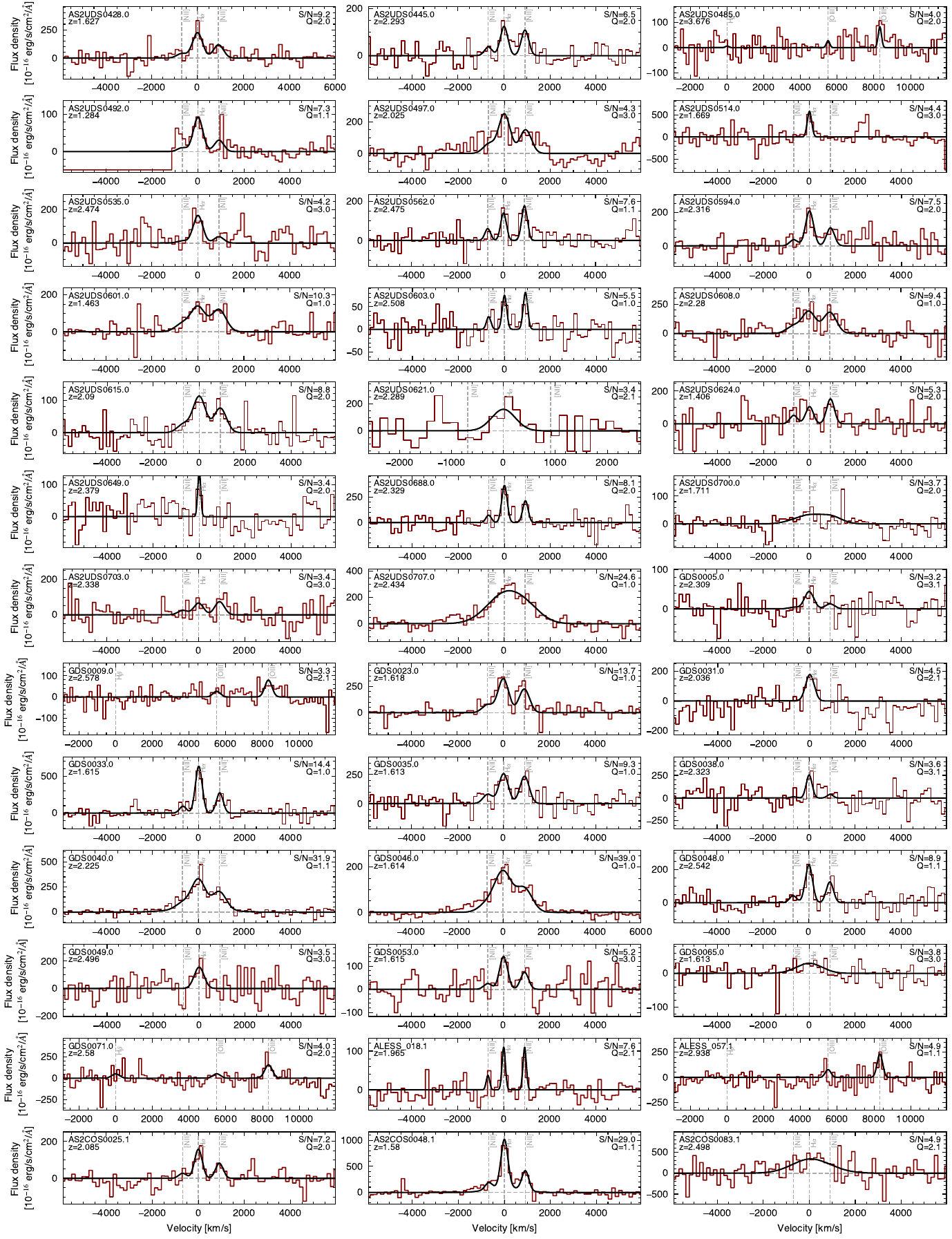}
    \caption[]{Continued.}
\end{figure*}
\begin{figure*}
\ContinuedFloat
\centering
    \includegraphics[width=1\linewidth]{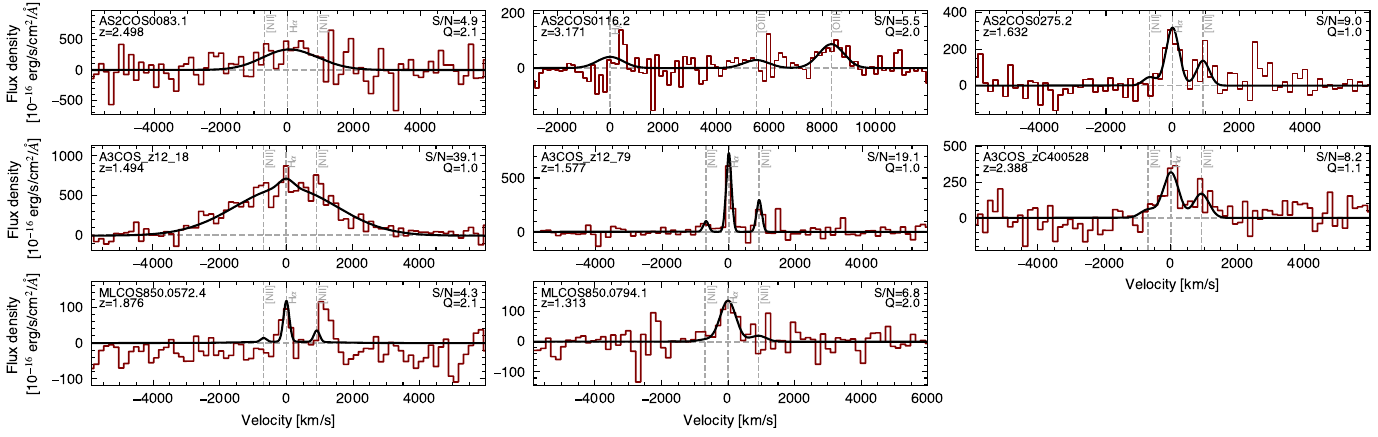}
    \caption[]{Continued. }
\end{figure*}

%
%
\begin{figure*}
\centering
	\includegraphics[width=1\linewidth]{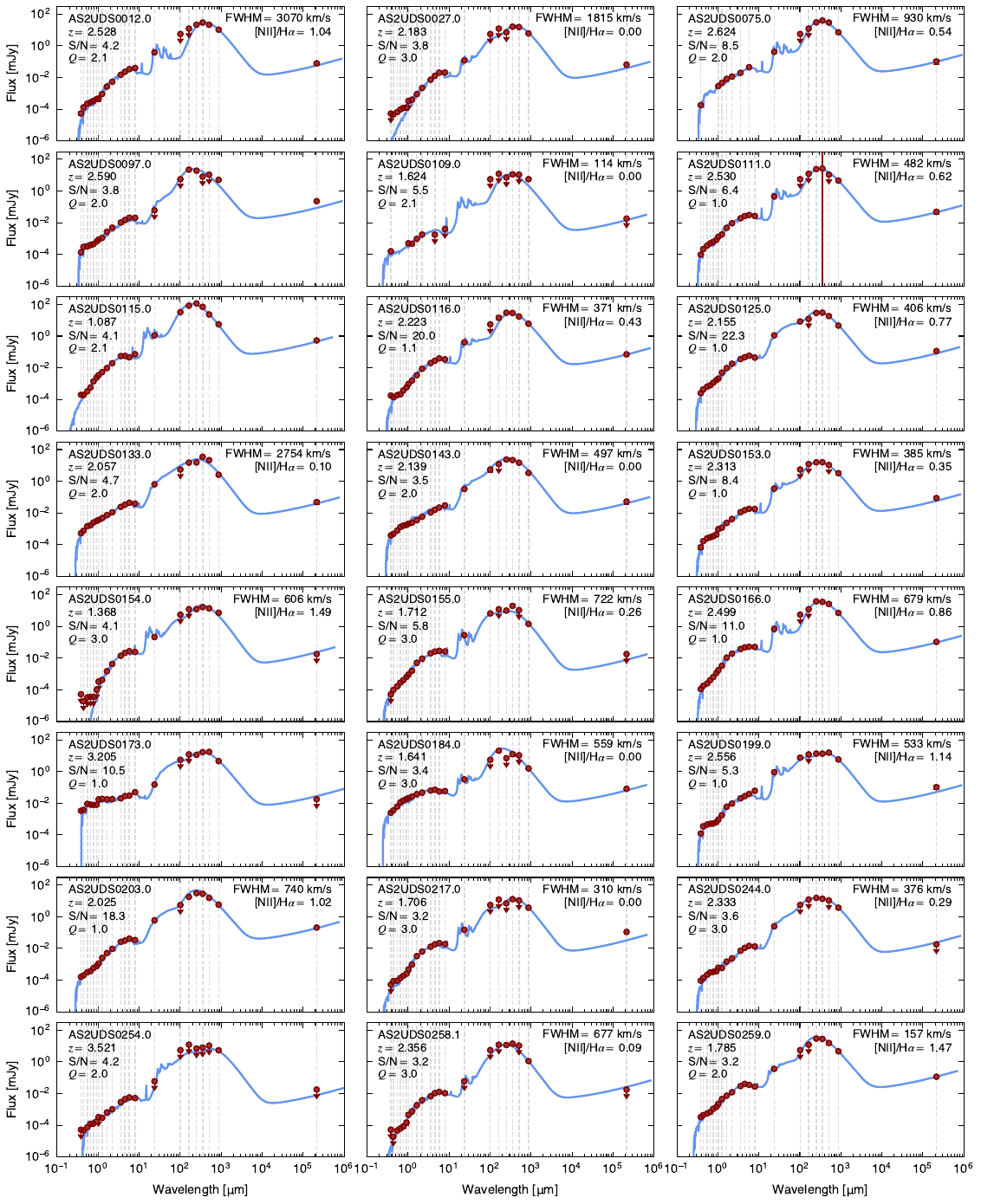}
    \caption{Spectral energy distributions for KAOSS SMGs with reliable spectroscopic redshifts (${\rm S/N} > 3$), shown with their \textsc{magphys} best-fitting models constrained by spectroscopic redshifts. Each panel lists the source ID, KAOSS spectroscopic redshift, S/N, and quality flag $Q$, and (where H$\alpha$ is detected) the H$\alpha$ FWHM and [N\,\textsc{ii}]/H$\alpha$ ratio. 
    For UDS sources, we use photometry from Subaru, CFHT, UKIRT/UKIDSS, \textit{Spitzer}/IRAC+MIPS, \textit{Herschel}/PACS+SPIRE, ALMA, and the VLA. 
    For COSMOS sources, we adopt photometry from Subaru, CFHT, UltraVISTA, \textit{Spitzer}/IRAC+MIPS, \textit{Herschel}/PACS+SPIRE, ALMA, and the VLA. 
    For ECDFS/GOODS-S sources, photometry is taken from MUSYC, TENIS, \textit{HST}/WFC3, \textit{JWST}/NIRCam, \textit{Spitzer}/IRAC+MIPS, \textit{Herschel}/PACS+SPIRE, ALMA, and the VLA.
    }
    \label{fig:kaoss_seds}
\end{figure*}
\begin{figure*}
\ContinuedFloat
\centering
	\includegraphics[width=1\linewidth]{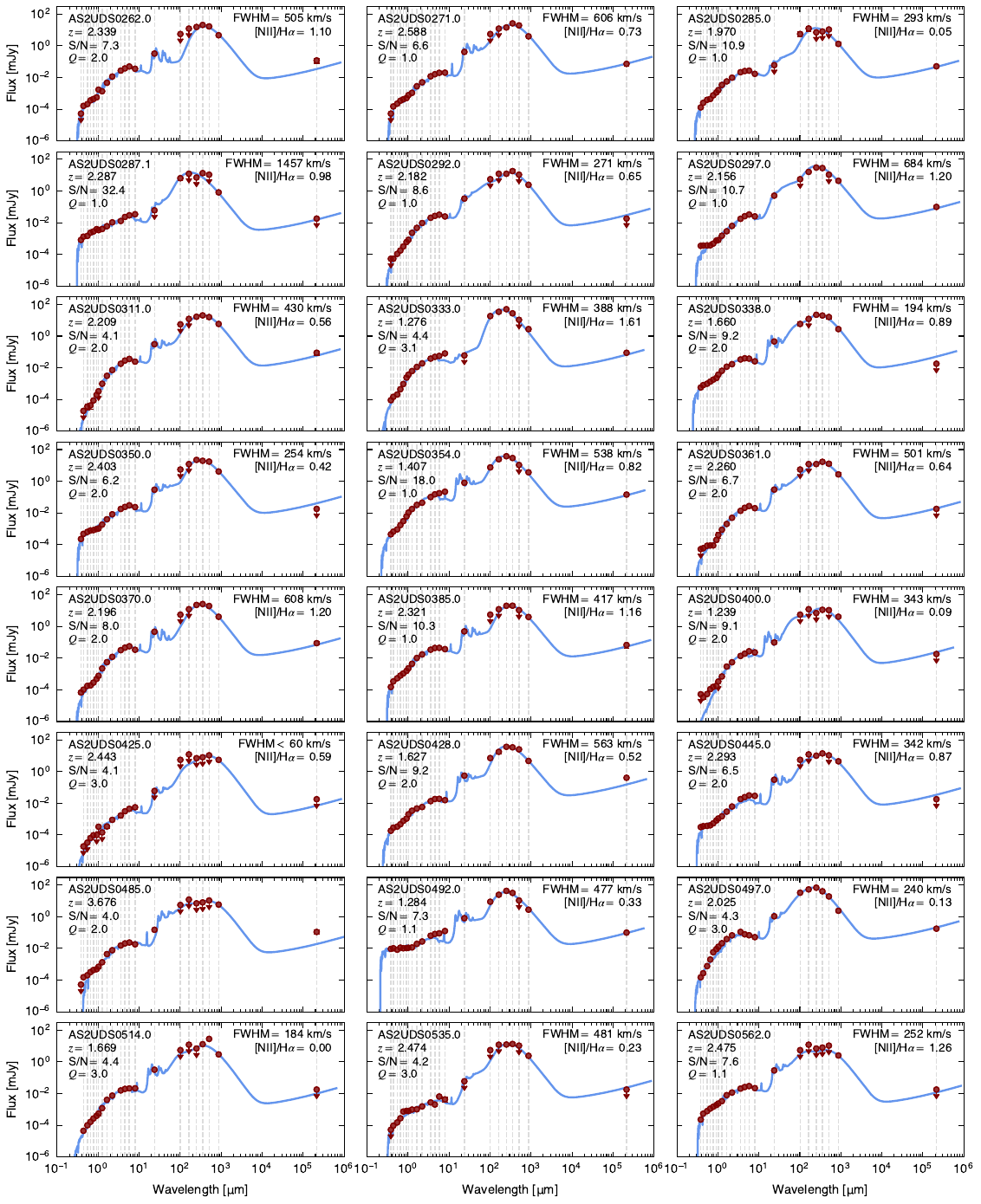}
    \caption[]{Continued.}
\end{figure*}
\begin{figure*}
\ContinuedFloat
\centering
	\includegraphics[width=1\linewidth]{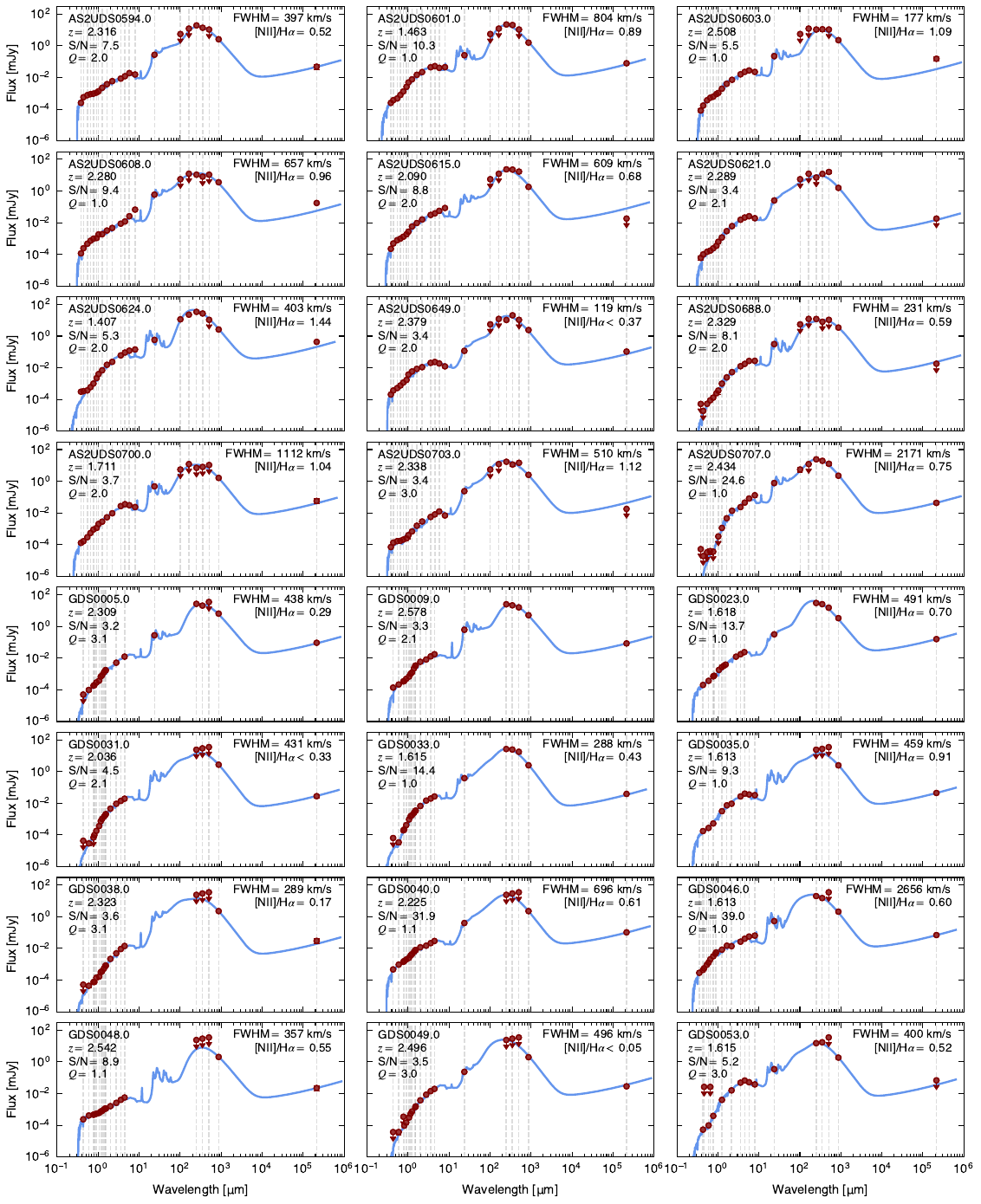}
    \caption[]{Continued.}
\end{figure*}
\begin{figure*}
\ContinuedFloat
\centering
	\includegraphics[width=1\linewidth]{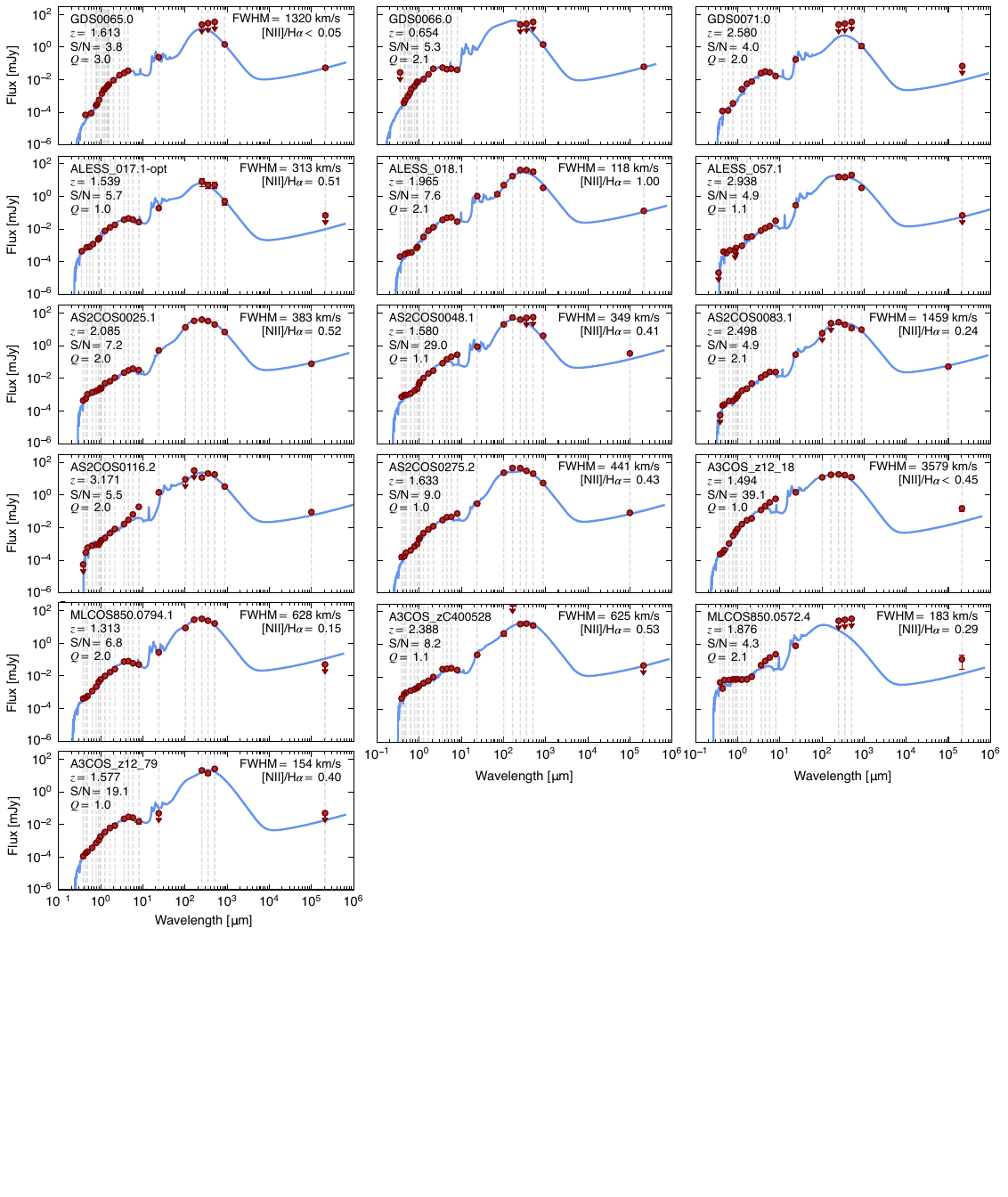}
    \caption[]{Continued.}
\end{figure*}

\FloatBarrier

%
%
\renewcommand{\arraystretch}{1.2}
\begin{landscape}
\begin{table}
\centering
\caption{Summary of KAOSS SMGs with reliable spectroscopic redshifts.
The columns give: 1)   source identifier; 2) Right Ascension; 3 Declination; 4) $870$-$\upmu$m flux density; 5) the main emission line used for the spectroscopic identification; 6)   spectroscopic redshift; 7)  quality flag, $Q$, quantifying the confidence of the emission-line detection and identification; 8)  combined signal-to-noise ratio of the detected emission line(s); 9)  FWHM of the line  (narrow-line component if broad is present); 10) H$\alpha$ line flux; 11)  [N\,{\sc ii}]/H$\alpha$ line ratio; 11) {\sc magphys} star-formation rate; 12)  {\sc magphys} stellar mass; and 13) {\sc magphys} dust mass.}
\label{tab:kaoss_redshifts}

\begin{tabular}{lccccccccccccc}
\hline\hline
ID & RA & Dec. &  $S_{870}$ &  Line & $z^a$ &  $Q^b$ &  S/N$^a$ & FWHM$^a$ & H$\alpha$ Flux$^a$ & [N{\sc ii}]/H$\alpha^a$ &  $\log_{10}$(SFR) & $\log_{10}$($M_\ast$)     &  $\log_{10}$($M_{\rm dust}$)           \\
  & (J2000) & (J2000) &  (mJy) &    &   &   &    & (km s$^{-1}$) & (10$^{-17}$\,erg\,s$^{-1}$\,cm$^{-2}$) &  &  (M$_\odot$\,yr$^{-1}$) &  (M$_\odot$)      &   (M$_\odot$)           \\
  \hline
AS2UDS0012.0 & 02:18:03.57 & $-$04:55:27.25 & 10.32 & H$\alpha$ & 2.528 & 2.1 & 4.2 & $3070\pm730$ &  $7.0\pm1.7$ & $1.04\pm0.25$ & $2.58_{-0.02}^{+0.02}$ & $11.56_{-0.01}^{+0.02}$ & $9.45_{-0.10}^{+0.10}$ \\
AS2UDS0027.0 & 02:19:09.95 & $-$05:00:08.36 & 6.02 & H$\alpha$ & 2.183 & 3.0 & 3.8 & $1820\pm480$ &  $5.8\pm1.5$ & $<0.80$ & $2.19_{-0.05}^{+0.09}$ & $11.28_{-0.04}^{+0.07}$ & $9.36_{-0.07}^{+0.03}$ \\
AS2UDS0075.0 & 02:19:16.21 & $-$05:26:08.60 & 7.13 & H$\alpha$ & 2.624 & 2.0 & 8.5 & $930\pm110$ &  $8.2\pm1.0$ & $0.54\pm0.06$ & $2.85_{-0.02}^{+0.04}$ & $10.99_{-0.02}^{+0.07}$ & $9.11_{-0.07}^{+0.07}$ \\
AS2UDS0097.0& 02:19:28.29 & $-$05:12:21.41 & 5.02 & [O{\sc iii}] & 2.590 & 2.0 & 3.8 & $1080\pm290$ & --- & --- & $2.13_{-0.02}^{+0.02}$ & $10.11_{-0.02}^{+0.02}$ & 8.49$^{+0.02}_{-0.02}$ \\
AS2UDS0109.0 & 02:16:18.39 & $-$05:22:20.01 & 5.53 & H$\alpha$ & 1.624 & 2.1 & 5.5 & $110\pm20$ &  $6.1\pm1.1$ & $<0.55$ & $1.53_{-0.36}^{+0.02}$ & $9.48_{-0.33}^{+0.01}$ & $8.87_{-0.20}^{+0.11}$ \\
AS2UDS0111.0 & 02:17:38.88 & $-$05:05:28.10 & 4.48 & H$\alpha$ & 2.530 & 1.0 & 6.4 & $480\pm80$ &  $4.9\pm0.8$ & $0.62\pm0.10$ & $2.40_{-0.02}^{+0.14}$ & $11.33_{-0.15}^{+0.02}$ & $8.87_{-0.07}^{+0.08}$ \\
AS2UDS0115.0 & 02:18:02.85 & $-$05:00:30.94 & 5.53 & [S{\sc iii}] & 1.087 & 2.1 & 4.1 & --- & --- & --- & $2.71_{-0.02}^{+0.02}$ & $10.70_{-0.01}^{+0.02}$ & 9.09$^{+0.07}_{-0.18}$  \\
AS2UDS0116.0 & 02:17:20.02 & $-$05:13:06.03 & 6.04 & H$\alpha$ & 2.223 & 1.1 & 20.0 & $370\pm20$ &  $15.4\pm0.8$ & $0.43\pm0.02$ & $2.52_{-0.02}^{+0.02}$ & $11.49_{-0.02}^{+0.01}$ & $9.10_{-0.08}^{+0.08}$ \\
AS2UDS0125.0 & 02:17:27.15 & $-$05:11:57.89 & 4.60 & H$\alpha$ & 2.155 & 1.0 & 22.3 & $410\pm20$ &  $6.3\pm0.3$ & $0.77\pm0.03$ & $2.60_{-0.13}^{+0.01}$ & $11.68_{-0.28}^{+0.02}$ & $8.95_{-0.10}^{+0.09}$ \\
AS2UDS0133.0$^\|$ & 02:17:28.26 & $-$05:25:38.59 & 2.57 & H$\alpha$ & 2.057 & 2.0 & 4.7 & $2750\pm590$ &  $4.5\pm1.0$ & $0.10\pm0.02$ & $2.65_{-0.06}^{+0.02}$ & $10.65_{-0.02}^{+0.01}$ & $8.73_{-0.01}^{+0.05}$ \\
AS2UDS0143.0 & 02:16:35.34 & $-$05:06:43.91 & 3.33 & H$\alpha$ & 2.139 & 2.0 & 3.5 & $500\pm140$ &  $1.6\pm0.5$ & $<0.87$ & $2.43_{-0.14}^{+0.08}$ & $10.32_{-0.10}^{+0.23}$ & $8.82_{-0.09}^{+0.07}$ \\
AS2UDS0153.0  & 02:17:37.93 & $-$05:15:51.04 & 3.21 & H$\alpha$ & 2.313 & 1.0 & 8.4 & $380\pm50$ &  $4.7\pm0.6$ & $0.35\pm0.04$ & $2.46_{-0.02}^{+0.06}$ & $10.51_{-0.01}^{+0.06}$ & $8.73_{-0.12}^{+0.10}$ \\
AS2UDS0154.0 & 02:16:34.92 & $-$05:05:57.27 & 7.25 & H$\alpha$ & 1.368 & 3.0 & 4.1 & $610\pm150$ &  $1.2\pm0.3$ & $1.49\pm0.36$ & $1.43_{-0.16}^{+0.07}$ & $11.63_{-0.06}^{+0.10}$ & $9.22_{-0.05}^{+0.05}$ \\
AS2UDS0155.0 & 02:18:11.11 & $-$05:21:59.42 & 1.43 & H$\alpha$ & 1.712 & 3.0 & 5.8 & $720\pm120$ &  $5.0\pm0.9$ & $0.26\pm0.05$ & $2.13_{-0.02}^{+0.02}$ & $11.11_{-0.02}^{+0.02}$ & $8.51_{-0.14}^{+0.11}$ \\
AS2UDS0166.0$^*$  & 02:18:42.67 & $-$04:59:32.16 & 7.12 & H$\alpha$ & 2.499 & 1.0 & 11.0 & $680\pm60$ &  $7.4\pm0.7$ & $0.86\pm0.08$ & $2.63_{-0.02}^{+0.12}$ & $11.71_{-0.01}^{+0.09}$ & $9.08_{-0.09}^{+0.06}$ \\
AS2UDS0173.0 & 02:17:32.39 & $-$05:12:51.03 & 4.59 & H$\beta$ & 3.205 & 1.0 & 10.5 & $710\pm70$ &  --- & --- & $2.67_{-0.02}^{+0.02}$ & $10.60_{-0.01}^{+0.02}$ & $8.89_{-0.11}^{+0.11}$ \\
AS2UDS0184.0 & 02:18:05.13 & $-$05:04:52.69 & 1.57 & H$\alpha$ & 1.641 & 3.0 & 3.4 & $560\pm160$ &  $1.0\pm0.3$ & $<0.89$ & $2.45_{-0.19}^{+0.40}$ & $11.10_{-0.01}^{+0.22}$ & $8.34_{-0.07}^{+0.08}$ \\
AS2UDS0199.0$^*$  & 02:19:22.90 & $-$05:14:58.92 & 5.78 & H$\alpha$ & 2.556 & 1.0 & 5.3 & $530\pm100$ &  $9.0\pm1.7$ & $1.14\pm0.22$ & $2.45_{-0.02}^{+0.02}$ & $11.38_{-0.02}^{+0.02}$ & $9.24_{-0.21}^{+0.06}$ \\
AS2UDS0203.0 & 02:17:38.68 & $-$05:03:39.57 & 5.76 & H$\alpha$ & 2.025 & 1.0 & 18.3 & $740\pm40$ &  $8.4\pm0.5$ & $1.02\pm0.06$ & $2.16_{-0.02}^{+0.02}$ & $11.20_{-0.02}^{+0.02}$ & $8.99_{-0.02}^{+0.02}$ \\
AS2UDS0217.0 & 02:19:27.04 & $-$05:09:51.70 & 3.70 & H$\alpha$ & 1.706 & 3.0 & 3.2 & $310\pm100$ &  $2.3\pm0.7$ & $<0.94$ & $1.88_{-0.21}^{+0.01}$ & $10.98_{-0.06}^{+0.02}$ & $9.10_{-0.07}^{+0.05}$ \\
AS2UDS0244.0 & 02:18:20.93 & $-$05:25:56.26 & 3.73 & H$\alpha$ & 2.333 & 3.0 & 3.6 & $380\pm100$ &  $3.5\pm1.0$ & $0.29\pm0.08$ & $2.24_{-0.02}^{+0.02}$ & $10.29_{-0.02}^{+0.02}$ & $8.88_{-0.26}^{+0.10}$ \\
AS2UDS0254.0 & 02:19:04.42 & $-$04:57:14.14 & 5.38 & [O{\sc iii}] & 3.521 & 2.0 & 4.2   & $570\pm140$ & --- & --- & $2.41_{-0.47}^{+0.03}$ & $10.33_{-0.41}^{+0.03}$ & 9.19$^{+0.15}_{-0.17}$  \\
AS2UDS0258.1$^\|$ & 02:16:57.61 & $-$05:16:56.13 & 1.12 & H$\alpha$ & 2.356 & 3.0 & 3.2 & $680\pm210$ &  $6.6\pm2.1$ & $0.09\pm0.03$ & $2.14_{-0.09}^{+0.14}$ & $11.01_{-0.10}^{+0.08}$ & $8.20_{-0.12}^{+0.10}$ \\
AS2UDS0259.0 & 02:17:36.11 & $-$05:15:20.14 & 4.67 & H$\alpha$ & 1.785 & 2.0 & 3.2 & $160\pm50$ &  $0.4\pm0.1$ & $1.47\pm0.46$ & $2.27_{-0.02}^{+0.02}$ & $11.35_{-0.02}^{+0.02}$ & $9.00_{-0.02}^{+0.02}$ \\
AS2UDS0262.0  & 02:15:58.78 & $-$04:58:40.99 & 4.62 & H$\alpha$ & 2.339 & 2.0 & 7.3 & $510\pm70$ &  $7.2\pm1.0$ & $1.10\pm0.15$ & $2.23_{-0.01}^{+0.05}$ & $11.55_{-0.02}^{+0.01}$ & $9.07_{-0.09}^{+0.09}$ \\
AS2UDS0271.0 & 02:17:52.64 & $-$05:12:03.62 & 3.92 & H$\alpha$ & 2.588 & 1.0 & 6.6 & $610\pm90$ &  $8.5\pm1.3$ & $0.73\pm0.11$ & $2.64_{-0.02}^{+0.02}$ & $10.68_{-0.02}^{+0.14}$ & $8.89_{-0.10}^{+0.10}$ \\
AS2UDS0285.0$^\P$ & 02:17:46.28 & $-$04:54:39.63 & 1.31 & H$\alpha$ & 1.970 & 1.0 & 10.9 & $290\pm30$ &  $4.4\pm0.4$ & $0.05\pm0.00$ & $2.12_{-0.10}^{+0.06}$ & $10.98_{-0.08}^{+0.10}$ & $8.46_{-0.14}^{+0.15}$ \\
AS2UDS0287.1$^*$  & 02:17:27.67 & $-$05:15:02.68 & 0.81 & H$\alpha$ & 2.287 & 1.0 & 32.4 & $1460\pm40$ &  $16.5\pm0.5$ & $0.98\pm0.03$ & $2.50_{-0.04}^{+0.02}$ & $10.45_{-0.09}^{+0.02}$ & $7.89_{-0.05}^{+0.15}$ \\
AS2UDS0292.0 & 02:17:17.43 & $-$05:13:48.11 & 2.41 & H$\alpha$ & 2.182 & 1.0 & 8.6 & $270\pm30$ &  $3.0\pm0.3$ & $0.65\pm0.08$ & $2.33_{-0.12}^{+0.05}$ & $11.34_{-0.04}^{+0.04}$ & $8.63_{-0.15}^{+0.14}$ \\
AS2UDS0297.0 & 02:17:32.56 & $-$05:11:56.47 & 4.36 & H$\alpha$ & 2.156 & 1.0 & 10.7 & $680\pm60$ &  $6.2\pm0.6$ & $1.20\pm0.11$ & $2.15_{-0.02}^{+0.10}$ & $11.20_{-0.02}^{+0.13}$ & $8.77_{-0.02}^{+0.12}$ \\
AS2UDS0311.0 & 02:17:52.44 & $-$05:10:56.62 & 5.82 & H$\alpha$ & 2.209 & 2.0 & 4.1 & $430\pm100$ &  $1.7\pm0.4$ & $0.56\pm0.14$ & $2.32_{-0.12}^{+0.07}$ & $11.60_{-0.05}^{+0.07}$ & $9.11_{-0.12}^{+0.10}$ \\
AS2UDS0333.0 & 02:18:06.83 & $-$04:59:17.47 & 2.76 & H$\alpha$ & 1.276 & 3.1 & 4.4 & $390\pm90$ &  $0.5\pm0.1$ & $1.61\pm0.37$ & $2.79_{-0.02}^{+0.02}$ & $11.06_{-0.01}^{+0.02}$ & $8.31_{-0.07}^{+0.08}$ \\
AS2UDS0338.0 & 02:16:22.37 & $-$05:04:49.86 & 2.75 & H$\alpha$ & 1.660 & 2.0 & 9.2 & $190\pm20$ &  $2.0\pm0.2$ & $0.89\pm0.10$ & $2.23_{-0.02}^{+0.02}$ & $11.34_{-0.02}^{+0.01}$ & $8.85_{-0.12}^{+0.11}$ \\
AS2UDS0350.0 & 02:16:00.10 & $-$04:59:38.30 & 4.13 & H$\alpha$ & 2.403 & 2.0 & 6.2 & $250\pm40$ &  $14.1\pm2.3$ & $0.42\pm0.07$ & $2.34_{-0.02}^{+0.02}$ & $10.94_{-0.02}^{+0.02}$ & $8.89_{-0.09}^{+0.10}$ \\
AS2UDS0354.0 & 02:18:37.77 & $-$04:58:50.75 & 3.65 & H$\alpha$ & 1.407 & 1.0 & 18.0 & $540\pm30$ &  $11.4\pm0.6$ & $0.82\pm0.05$ & $2.28_{-0.02}^{+0.02}$ & $11.70_{-0.02}^{+0.02}$ & $8.74_{-0.12}^{+0.09}$ \\
AS2UDS0361.0 & 02:17:43.75 & $-$05:03:14.11 & 2.70 & H$\alpha$ & 2.260 & 2.0 & 6.7 & $500\pm70$ &  $3.9\pm0.6$ & $0.64\pm0.10$ & $2.04_{-0.02}^{+0.02}$ & $11.29_{-0.02}^{+0.01}$ & $8.76_{-0.16}^{+0.13}$ \\
AS2UDS0370.0 & 02:17:56.73 & $-$04:52:38.94 & 4.05 & H$\alpha$ & 2.196 & 2.0 & 8.0 & $610\pm80$ &  $4.1\pm0.5$ & $1.20\pm0.15$ & $2.34_{-0.02}^{+0.03}$ & $11.66_{-0.04}^{+0.01}$ & $8.91_{-0.05}^{+0.07}$ \\
\hline\hline
\end{tabular}

\end{table}
\end{landscape}
\begin{landscape}
\begin{table}
\ContinuedFloat
\centering
\caption{Continued.}

\begin{tabular}{lccccccccccccc}
\hline\hline
ID & RA & Dec. &  $S_{870}$ &  Line & $z^a$ &  $Q^b$ &  S/N$^a$ & FWHM $^a$ & H$\alpha$ Flux$^a$ & [N{\sc ii}]/H$\alpha^a$ &  $\log_{10}$(SFR) & $\log_{10}$($M_\ast$)     &  $\log_{10}$($M_{\rm dust}$)           \\
  & (J2000) & (J2000) &  (mJy) &    &   &   &    & (km s$^{-1}$) & (10$^{-17}$\,erg\,s$^{-1}$\,cm$^{-2}$) &  &  (M$_\odot$\,yr$^{-1}$) &  (M$_\odot$)      &   (M$_\odot$)           \\
  \hline
AS2UDS0385.0 & 02:19:00.97 & $-$04:41:07.65 & 3.93 & H$\alpha$ & 2.321 & 1.0 & 10.3 & $420\pm40$ &  $5.5\pm0.5$ & $1.16\pm0.11$ & $2.42_{-0.02}^{+0.07}$ & $11.50_{-0.08}^{+0.03}$ & $8.85_{-0.09}^{+0.08}$ \\
AS2UDS0400.0$^\P$ & 02:17:22.21 & $-$05:32:37.09 & 4.07 & H$\alpha$ & 1.239 & 2.0 & 9.1 & $340\pm40$ &  $12.3\pm1.3$ & $0.09\pm0.01$ & $1.54_{-0.29}^{+0.09}$ & $11.22_{-0.07}^{+0.12}$ & $8.95_{-0.09}^{+0.05}$ \\
AS2UDS0425.0 & 02:17:05.19 & $-$05:28:14.84 & 5.46 & H$\alpha$ & 2.443 & 3.0 & 4.1 & $60\pm10$ &  $3.0\pm0.7$ & $0.59\pm0.14$ & $2.13_{-0.10}^{+0.10}$ & $10.42_{-0.28}^{+0.31}$ & $9.29_{-0.07}^{+0.06}$ \\
AS2UDS0428.0 & 02:19:11.09 & $-$04:56:33.47 & 4.67 & H$\alpha$ & 1.627 & 2.0 & 9.2 & $560\pm60$ &  $7.1\pm0.8$ & $0.52\pm0.06$ & $2.39_{-0.08}^{+0.02}$ & $10.38_{-0.16}^{+0.04}$ & $9.04_{-0.06}^{+0.03}$ \\
AS2UDS0445.0 & 02:17:54.20 & $-$05:01:31.81 & 4.45 & H$\alpha$ & 2.293 & 2.0 & 6.5 & $340\pm50$ &  $3.7\pm0.6$ & $0.87\pm0.13$ & $2.15_{-0.02}^{+0.02}$ & $10.75_{-0.01}^{+0.02}$ & $9.00_{-0.18}^{+0.19}$ \\
AS2UDS0485.0 & 02:18:08.12 & $-$05:31:25.42 & 5.83 & [O{\sc iii}] & 3.676 & 2.0 & 4.0 & $200\pm50$  & --- & --- & $2.65_{-0.01}^{+0.16}$ & $11.55_{-0.06}^{+0.07}$ & 9.12$^{+0.18}_{-0.19}$  \\
AS2UDS0492.0 & 02:18:09.54 & $-$05:02:00.25 & 2.76 & H$\alpha$ & 1.284 & 1.1 & 7.3 & $480\pm70$ &  $2.4\pm0.3$ & $0.33\pm0.05$ & $2.19_{-0.19}^{+0.02}$ & $10.12_{-0.19}^{+0.01}$ & $8.78_{-0.08}^{+0.11}$ \\
AS2UDS0497.0 & 02:18:20.10 & $-$05:21:55.21 & 2.37 & H$\alpha$ & 2.025 & 3.0 & 4.3 & $240\pm60$ &  $3.3\pm0.8$ & $0.13\pm0.03$ & $2.85_{-0.02}^{+0.02}$ & $12.03_{-0.02}^{+0.02}$ & $8.64_{-0.02}^{+0.02}$ \\
AS2UDS0514.0 & 02:18:10.26 & $-$05:21:55.09 & 2.97 & H$\alpha$ & 1.669 & 3.0 & 4.4 & $180\pm40$ &  $8.1\pm1.8$ & $<0.68$ & $1.95_{-0.02}^{+0.02}$ & $11.04_{-0.02}^{+0.01}$ & $9.05_{-0.08}^{+0.04}$ \\
AS2UDS0535.0 & 02:18:13.31 & $-$05:30:29.08 & 2.42 & H$\alpha$ & 2.474 & 3.0 & 4.2 & $480\pm110$ &  $6.6\pm1.6$ & $0.23\pm0.05$ & $2.21_{-0.20}^{+0.02}$ & $10.14_{-0.15}^{+0.02}$ & $8.55_{-0.12}^{+0.16}$ \\
AS2UDS0562.0$^*$ & 02:18:50.34 & $-$04:46:34.80 & 2.54 & H$\alpha$ & 2.475 & 1.1 & 7.6 & $250\pm30$ &  $3.3\pm0.4$ & $1.26\pm0.17$ & $2.32_{-0.07}^{+0.05}$ & $11.13_{-0.07}^{+0.05}$ & $8.85_{-0.13}^{+0.12}$ \\
AS2UDS0594.0 & 02:16:39.20 & $-$05:08:24.61 & 2.58 & H$\alpha$ & 2.316 & 2.0 & 7.5 & $400\pm50$ &  $6.5\pm0.9$ & $0.52\pm0.07$ & $2.02_{-0.02}^{+0.02}$ & $10.30_{-0.02}^{+0.01}$ & $8.63_{-0.06}^{+0.06}$ \\
AS2UDS0601.0 & 02:19:16.27 & $-$05:16:46.52 & 1.58 & H$\alpha$ & 1.463 & 1.0 & 10.3 & $800\pm80$ &  $5.7\pm0.6$ & $0.89\pm0.09$ & $1.99_{-0.05}^{+0.03}$ & $11.25_{-0.03}^{+0.03}$ & $8.57_{-0.09}^{+0.07}$ \\
AS2UDS0603.0 & 02:19:14.92 & $-$05:17:21.31 & 2.26 & H$\alpha$ & 2.508 & 1.0 & 5.5 & $180\pm30$ &  $1.4\pm0.3$ & $1.09\pm0.20$ & $2.31_{-0.07}^{+0.02}$ & $11.11_{-0.02}^{+0.02}$ & $8.58_{-0.11}^{+0.12}$ \\
AS2UDS0608.0 & 02:19:30.13 & $-$04:56:03.90 & 3.52 & H$\alpha$ & 2.280 & 1.0 & 9.4 & $660\pm70$ &  $9.8\pm1.0$ & $0.96\pm0.10$ & $2.53_{-0.14}^{+0.02}$ & $10.48_{-0.09}^{+0.02}$ & $8.92_{-0.11}^{+0.09}$ \\
AS2UDS0615.0 & 02:16:00.49 & $-$05:06:57.73 & 1.79 & H$\alpha$ & 2.090 & 2.0 & 8.8 & $610\pm70$ &  $5.1\pm0.6$ & $0.68\pm0.08$ & $2.41_{-0.01}^{+0.04}$ & $11.22_{-0.02}^{+0.07}$ & $8.56_{-0.09}^{+0.09}$ \\
AS2UDS0621.0 & 02:17:03.31 & $-$05:31:29.66 & 1.56 & H$\alpha$ & 2.289 & 2.1 & 3.4 & $530\pm160$ &  $6.6\pm1.9$ & $<0.88$ & $2.39_{-0.02}^{+0.02}$ & $11.37_{-0.01}^{+0.02}$ & $8.46_{-0.12}^{+0.15}$ \\
AS2UDS0624.0 & 02:16:24.30 & $-$05:12:37.06 & 2.61 & H$\alpha$ & 1.407 & 2.0 & 5.3 & $400\pm80$ &  $2.3\pm0.4$ & $1.44\pm0.27$ & $2.35_{-0.02}^{+0.02}$ & $11.44_{-0.02}^{+0.01}$ & $8.63_{-0.05}^{+0.15}$ \\
AS2UDS0649.0 & 02:17:31.94 & $-$04:59:23.28 & 2.42 & H$\alpha$ & 2.379 & 2.0 & 3.4 & $120\pm30$ &  $1.7\pm0.5$ & $<0.89$ & $2.38_{-0.16}^{+0.02}$ & $11.23_{-0.02}^{+0.08}$ & $8.59_{-0.15}^{+0.08}$ \\
AS2UDS0688.0 & 02:16:36.96 & $-$04:46:15.52 & 3.44 & H$\alpha$ & 2.329 & 2.0 & 8.1 & $230\pm30$ &  $7.9\pm1.0$ & $0.59\pm0.07$ & $2.26_{-0.10}^{+0.10}$ & $11.32_{-0.04}^{+0.02}$ & $8.92_{-0.16}^{+0.14}$ \\
AS2UDS0700.0 & 02:17:22.68 & $-$05:18:18.80 & 1.62 & H$\alpha$ & 1.711 & 2.0 & 3.7 & $1110\pm300$ &  $1.9\pm0.5$ & $1.04\pm0.28$ & $1.93_{-0.02}^{+0.02}$ & $11.02_{-0.02}^{+0.02}$ & $8.55_{-0.16}^{+0.13}$ \\
AS2UDS0703.0 & 02:16:32.19 & $-$05:03:31.06 & 2.52 & H$\alpha$ & 2.338 & 3.0 & 3.4 & $510\pm150$ &  $2.6\pm0.8$ & $1.12\pm0.33$ & $2.32_{-0.08}^{+0.02}$ & $10.25_{-0.10}^{+0.04}$ & $8.64_{-0.10}^{+0.10}$ \\
AS2UDS0707.0 & 02:19:11.60 & $-$05:15:09.42 & 2.23 & H$\alpha$ & 2.434 & 1.0 & 24.6 & $2170\pm90$ &  $21.2\pm0.9$ & $0.75\pm0.03$ & $2.52_{-0.20}^{+0.03}$ & $11.95_{-0.02}^{+0.06}$ & $8.41_{-0.08}^{+0.09}$ \\
GDS0005.0 & 03:32:28.52 & -27:46:58.10 & 6.39 & H$\alpha$ & 2.309 & 3.1 & 3.2 & $440\pm140$ &  $1.6\pm0.5$ & $0.29\pm0.09$ & $2.51_{-0.02}^{+0.08}$ & $10.82_{-0.02}^{+0.12}$ & $9.12_{-0.02}^{+0.07}$ \\
GDS0009.0  & 03:32:35.71 & $-$27:49:16.40 & 5.09 & [O{\sc iii}] & 2.578 & 2.1 & 3.3 & $470\pm140$  & --- & --- & $2.65_{-0.07}^{+0.03}$ & $11.10_{-0.04}^{+0.02}$ & 8.91$^{+0.07}_{-0.09}$  \\
GDS0023.0 & 03:32:37.74 & $-$27:50:00.40 & 3.32 & H$\alpha$ & 1.618 & 1.0 & 13.7 & $490\pm40$ &  $10.7\pm0.8$ & $0.70\pm0.05$ & $1.87_{-0.02}^{+0.02}$ & $10.92_{-0.02}^{+0.02}$ & $8.65_{-0.02}^{+0.20}$ \\
GDS0031.0 & 03:32:18.59 & $-$27:51:34.40 & 2.72 & H$\alpha$ & 2.036 & 2.1 & 4.5 & $430\pm100$ &  $5.6\pm1.2$ & $<0.66$ & $2.27_{-0.13}^{+0.17}$ & $11.38_{-0.05}^{+0.07}$ & $8.69_{-0.16}^{+0.16}$ \\
GDS0033.0 & 03:32:17.47 & $-$27:50:03.20 & 2.49 & H$\alpha$ & 1.615 & 1.0 & 14.4 & $290\pm20$ &  $13.4\pm0.9$ & $0.43\pm0.03$ & $2.22_{-0.08}^{+0.09}$ & $11.25_{-0.04}^{+0.06}$ & $8.69_{-0.08}^{+0.08}$ \\
GDS0035.0 & 03:32:22.01 & $-$27:42:43.70 & 2.47 & H$\alpha$ & 1.613 & 1.0 & 9.3 & $460\pm50$ &  $7.5\pm0.8$ & $0.91\pm0.10$ & $2.34_{-0.19}^{+0.20}$ & $11.05_{-0.04}^{+0.31}$ & $8.73_{-0.12}^{+0.12}$ \\
GDS0038.0 & 03:32:22.14 & $-$27:48:11.80 & 2.27 & H$\alpha$ & 2.323 & 3.1 & 3.6 & $290\pm80$ &  $5.9\pm1.7$ & $0.17\pm0.05$ & $2.17_{-0.02}^{+0.02}$ & $11.23_{-0.02}^{+0.01}$ & $8.49_{-0.09}^{+0.14}$ \\
GDS0040.0$^*$  & 03:32:31.46 & $-$27:46:23.50 & 2.26 & H$\alpha$ & 2.225 & 1.1 & 31.9 & $700\pm20$ &  $15.3\pm0.5$ & $0.61\pm0.02$ & $2.67_{-0.11}^{+0.04}$ & $10.95_{-0.05}^{+0.06}$ & $8.47_{-0.07}^{+0.05}$ \\
GDS0046.0 & 03:32:25.19 & $-$27:42:18.80 & 2.08 & H$\alpha$ & 1.613 & 1.0 & 39.0 & $2660\pm70$ &  $9.0\pm0.2$ & $0.60\pm0.02$ & $2.49_{-0.02}^{+0.02}$ & $10.81_{-0.01}^{+0.02}$ & $8.53_{-0.03}^{+0.26}$ \\
GDS0048.0  & 03:32:38.57 & $-$27:46:34.30 & 2.04 & H$\alpha$ & 2.542 & 1.1 & 8.9 & $360\pm40$ &  $7.0\pm0.8$ & $0.55\pm0.06$ & $1.77_{-0.02}^{+0.02}$ & $10.01_{-0.02}^{+0.01}$ & $8.65_{-0.17}^{+0.14}$ \\
GDS0049.0 & 03:32:12.90 & $-$27:52:09.20 & 1.98 & H$\alpha$ & 2.496 & 3.0 & 3.5 & $500\pm140$ &  $6.4\pm1.8$ & $<0.85$ & $2.36_{-0.23}^{+0.22}$ & $11.47_{-0.09}^{+0.05}$ & $8.41_{-0.10}^{+0.11}$ \\
GDS0053.0 & 03:32:47.71 & $-$27:50:38.40 & 1.86 & H$\alpha$ & 1.615 & 3.0 & 5.2 & $400\pm80$ &  $3.5\pm0.7$ & $0.52\pm0.10$ & $2.00_{-0.11}^{+0.02}$ & $11.61_{-0.04}^{+0.01}$ & $8.55_{-0.14}^{+0.12}$ \\
GDS0065.0 & 03:32:31.53 & $-$27:50:29.10 & 1.46 & H$\alpha$ & 1.613 & 3.0 & 3.8 & $1320\pm350$ &  $2.4\pm0.6$ & $<0.78$ & $1.98_{-0.13}^{+0.10}$ & $11.36_{-0.05}^{+0.07}$ & $8.41_{-0.09}^{+0.08}$ \\
GDS0066.0 & 03:32:10.75 & $-$27:48:07.10 & 1.44 & [S{\sc iii}] & 0.654 & 2.1 & 5.3 & ---  & --- & --- & $1.85_{-0.19}^{+0.08}$ & $10.54_{-0.06}^{+0.10}$ & 8.34$^{+0.15}_{-0.18}$ \\
GDS0071.0$^*$  & 03:32:13.66 & $-$27:47:54.00 & 1.16 & [O{\sc iii}] & 2.580 & 2.0 & 4.0 & $500\pm120$  & --- & --- & $1.82_{-0.02}^{+0.24}$ & $11.45_{-0.01}^{+0.02}$ & 8.20$^{+0.17}_{-0.18}$  \\
  \hline\hline
\end{tabular}
\end{table}
\end{landscape}
\begin{landscape}
\begin{table}
\ContinuedFloat
\centering
\caption{Continued.}

\begin{tabular}{lccccccccccccc}
\hline\hline
ID & RA & Dec. &  $S_{870}$ &  Line & $z^a$ &  $Q^b$ &  S/N$^a$ & FWHM $^a$ & H$\alpha$ Flux$^a$ & [N{\sc ii}]/H$\alpha^a$ &  $\log_{10}$(SFR) & $\log_{10}$($M_\ast$)     &  $\log_{10}$($M_{\rm dust}$)           \\
  & (J2000) & (J2000) &  (mJy) &    &   &   &    & (km s$^{-1}$) & (10$^{-17}$\,erg\,s$^{-1}$\,cm$^{-2}$) &  &  (M$_\odot$\,yr$^{-1}$) &  (M$_\odot$)      &   (M$_\odot$)           \\
  \hline
ALESS017.1-opt$^\dag$ & 03:32:07.305 & $-$27:51:20.60 & 0.55 & H$\alpha$ & 1.539 & 2.0 & 5.7 & $310\pm30$ &  $2.2\pm0.4$ & $0.51\pm0.09$ & $1.81_{-0.07}^{+0.07}$ & $11.10_{-0.05}^{+0.05}$ & $7.96_{-0.13}^{+0.13}$ \\
ALESS018.1 & 03:32:04.91 & $-$27:46:47.50 & 7.70 & H$\alpha$ & 1.965 & 2.1 & 7.6 & $120\pm20$ &  $1.3\pm0.2$ & $1.00\pm0.13$ & $2.58_{-0.02}^{+0.02}$ & $11.56_{-0.01}^{+0.02}$ & $9.16_{-0.09}^{+0.21}$ \\
ALESS057.1$^\ddag$ & 03:31:51.92 & $-$27:53:27.06 & 6.10 & [O{\sc iii}] & 2.938 & 1.1 & 4.9 &$350\pm70$  & --- & --- & $2.28_{-0.02}^{+0.02}$ & $10.26_{-0.02}^{+0.01}$ & 9.15$^{+0.21}_{-0.24}$  \\
AS2COS0025.1 & 10:00:39.25 & $+$02:22:21.07 & 6.93 & H$\alpha$ & 2.085 & 2.0 & 7.2 & $380\pm50$ &  $4.5\pm0.6$ & $0.52\pm0.07$ & $2.77_{-0.02}^{+0.02}$ & $10.69_{-0.02}^{+0.08}$ & $9.19_{-0.10}^{+0.02}$ \\
AS2COS0048.1 & 10:01:09.23 & $+$02:22:54.75 & 4.06 & H$\alpha$ & 1.580 & 1.1 & 29.0 & $350\pm10$ &  $19.9\pm0.7$ & $0.41\pm0.01$ & $2.66_{-0.02}^{+0.02}$ & $11.87_{-0.02}^{+0.02}$ & $8.60_{-0.12}^{+0.02}$ \\
AS2COS0083.1  & 09:59:39.78 & $+$01:47:12.50 & 9.62 & H$\alpha$ & 2.498 & 2.1 & 4.9 & $1460\pm300$ &  $41.3\pm8.4$ & $0.24\pm0.05$ & $2.60_{-0.02}^{+0.10}$ & $10.52_{-0.02}^{+0.11}$ & $9.36_{-0.03}^{+0.01}$ \\
AS2COS0116.2 & 10:01:57.67 & $+$01:44:47.14 & 3.30 & [O{\sc iii}] & 3.171 & 2.0 & 5.5 & $1140\pm210$  & --- & --- & $3.05_{-0.02}^{+0.02}$ & $10.96_{-0.02}^{+0.02}$ & 8.53$^{+0.02}_{-0.02}$  \\
AS2COS0275.2 & 09:59:48.41 & $+$01:44:38.54 & 5.39 & H$\alpha$ & 1.633 & 1.0 & 9.0 & $440\pm50$ &  $8.9\pm1.0$ & $0.43\pm0.05$ & $2.64_{-0.02}^{+0.04}$ & $10.95_{-0.02}^{+0.09}$ & $9.17_{-0.02}^{+0.04}$ \\
A3COS\_z12\_18$^\S$ & 09:59:37.48 & $+$01:55:01.93 & 1.57 & H$\alpha$ & 1.494 & 1.0 & 39.1 & $470\pm90$ &  $126.2\pm3.2$ & --- & $2.39_{-0.02}^{+0.02}$ & $11.82_{-0.02}^{+0.02}$ & $8.62_{-0.24}^{+0.24}$ \\
A3COS\_z12\_79 & 09:58:00.85 & $+$02:30:25.56 & 2.11 & H$\alpha$ & 1.577 & 1.0 & 19.1 & $150\pm10$ &  $8.2\pm0.4$ & $0.40\pm0.02$ & $2.16_{-0.06}^{+0.10}$ & $10.81_{-0.06}^{+0.02}$ & $9.05_{-0.31}^{+0.19}$ \\
A3COS\_zC400528 & 09:59:47.58 & $+$01:44:19.03 & 2.87 & H$\alpha$ & 2.388 & 1.1 & 8.2 & $620\pm80$ &  $13.8\pm1.7$ & $0.53\pm0.06$ & $2.58_{-0.15}^{+0.03}$ & $10.65_{-0.13}^{+0.13}$ & $8.81_{-0.27}^{+0.22}$ \\
MLCOS850.0572.4 & 10:00:22.69 & $+$02:42:10.33 & 1.80 & H$\alpha$ & 1.876 & 2.1 & 4.3 & $180\pm40$ &  $1.6\pm0.4$ & $0.29\pm0.07$ & $2.46_{-0.02}^{+0.07}$ & $10.84_{-0.41}^{+0.01}$ & $7.66_{-0.27}^{+0.55}$ \\
MLCOS850.0794.1 & 09:57:59.35 & $+$02:33:21.91 & 2.65 & H$\alpha$ & 1.313 & 2.0 & 6.8 & $630\pm90$ &  $4.1\pm0.6$ & $0.15\pm0.02$ & $2.20_{-0.04}^{+0.04}$ & $11.20_{-0.03}^{+0.01}$ & $8.70_{-0.14}^{+0.16}$ \\
\hline\hline
\end{tabular}


\renewcommand{\arraystretch}{1}
\vspace{0.5em}
\captionsetup{labelformat=notes}
\caption*{\textsuperscript{a}Measured from Gaussian profile fits to the KAOSS emission lines at native resolution (Narrow-line component where two are fitted).  FWHM is corrected for instrumental resolution.
\textsuperscript{b}The quality flag $Q$ is  based on the significance and coherence of the emission in the two-dimensional and extracted one-dimensional spectra (see Section~\ref{sec:line_id}); fractional values indicate cases where a literature redshift supports the line identification.
\textsuperscript{$*$}Identifies the six sources where the corresponding [O{\sc iii}]\,$\lambda$\,5007 or H$\alpha$ line is also detected at SNR\,$\geq$\,3.
\textsuperscript{$\dag$}Faint submillimetre source in the foreground of the bright SMG ALESS017.1.
\textsuperscript{$\ddag$}Disagrees with \citealt{Casey_2011} ($z=2.252$); $z=2.938$ preferred based on line identification and S/N.
\textsuperscript{$\S$}Exhibits an extremely broad H$\alpha$ profile (FWHM \,$ \gtrsim 4000$\,km~s$^{-1}$) such that the H$\alpha$ and [N\,{\sc ii}] contributions cannot be reliably separated.
\textsuperscript{$\P$}Ground-based optical/near-infrared imaging suggests a secondary, less obscured and lower mass companion may lie within the KMOS IFU and potentially influence the measured N2.
\textsuperscript{$\|$}Source exhibits low N2, this may indicate that an incorrect emission line identification.
}
\end{table}
\end{landscape}

%
%
\begin{table*}
\centering
\caption{Summary of the key properties of the KAOSS SMGs with reliable spectroscopic redshifts (${\rm S/N} > 3$ or $Q<3$) and the diagnostics used to identify potential AGN hosts.
Mid-infrared excess is visually identified to  account for potentially variable  PAH emission in the SED fit, while radio excesses are quantified according to $f_{\rm 1.4GHz}/f^{\rm fit}_{\rm 1.4GHz} > 3$.
For line detections other than H$\alpha$, no FWHM diagnostic classification is assigned. For H$\alpha$ detections, sources with a combined H$\alpha+$[N\,{\sc ii}] fit of ${\rm S/N} < 5$ are not assigned for the FWHM diagnostic since the fit is unable to reliably decompose the lines.
}
\label{tab:kaoss_agn_properties}

\begin{tabular}{lcccccccccc}
\hline\hline
ID  & $z^a$ & Line & $Q$ & S/N$^a$ & X-ray$^b$ & Mid-infrared$^c$ & Radio$^c$ & FWHM $^a$ & Pt Src$^d$ & Class \\
\hline
AS2UDS0012.0 & 2.528 & H$\alpha$ & 2.1 & 4.2 &\xmark&\xmark&\xmark& -- & -- & SF \\
AS2UDS0027.0 & 2.183 & H$\alpha$ & 3.0 & 3.8 & -- &\xmark&\xmark& -- & -- & SF \\
AS2UDS0075.0 & 2.624 & H$\alpha$ & 2.0 & 8.5 & -- & \xmark &\xmark&\xmark& -- & SF \\
AS2UDS0097.0 & 2.590 & [O{\sc iii}] & 2.0 & 3.8 & -- &\xmark&\xmark& -- & -- & SF \\
AS2UDS0109.0 & 1.624 & H$\alpha$ & 2.1 & 5.5 &\xmark&\xmark& \xmark &\xmark& -- & SF \\
AS2UDS0111.0 & 2.530 & H$\alpha$ & 1.0 & 6.4 &\xmark&\xmark&\xmark&\xmark&\xmark& SF \\
AS2UDS0115.0 & 1.087 & [S{\sc iii}] & 2.1 & 4.1 &\xmark&\xmark&\xmark& -- & -- & SF \\
AS2UDS0116.0 & 2.223 & H$\alpha$ & 1.1 & 20.0 &\xmark&\xmark&\xmark&\xmark&\xmark& SF \\
AS2UDS0125.0 & 2.155 & H$\alpha$ & 1.0 & 22.3 &\xmark&\xmark&\xmark&\xmark&\xmark& SF \\
AS2UDS0133.0 & 2.057 & H$\alpha$ & 2.0 & 4.7 & -- &\xmark&\xmark& -- & -- & SF \\
AS2UDS0143.0 & 2.139 & H$\alpha$ & 2.0 & 3.5 &\xmark&\xmark&\xmark& -- & -- & SF \\
AS2UDS0153.0 & 2.313 & H$\alpha$ & 1.0 & 8.4 &\xmark&\xmark&\xmark&\xmark&\xmark& SF \\
AS2UDS0154.0 & 1.368 & H$\alpha$ & 3.0 & 4.1 &\xmark&\xmark& \xmark & -- & -- & SF \\
AS2UDS0155.0 & 1.712 & H$\alpha$ & 3.0 & 5.8 &\xmark&\xmark& \xmark &\xmark& -- & SF \\
AS2UDS0166.0 & 2.499 & H$\alpha$ & 1.0 & 11.0 &\cmark &\xmark&\xmark&\xmark& -- & AGN \\
AS2UDS0173.0 & 3.205 & H$\beta$ & 1.0 & 10.5 &\cmark &\xmark& \xmark & -- &\cmark & AGN \\
AS2UDS0184.0 & 1.641 & H$\alpha$ & 3.0 & 3.4 &\xmark&\xmark&\xmark& -- & -- & SF \\
AS2UDS0199.0 & 2.556 & H$\alpha$ & 1.0 & 5.3 & -- & \cmark &\xmark&\xmark& -- & Int \\
AS2UDS0203.0 & 2.025 & H$\alpha$ & 1.0 & 18.3 &\xmark&\xmark&\xmark&\xmark& -- & SF \\
AS2UDS0217.0 & 1.706 & H$\alpha$ & 3.0 & 3.2 & -- &\xmark&\cmark & -- & -- & Int \\
AS2UDS0244.0 & 2.333 & H$\alpha$ & 3.0 & 3.6 & -- &\xmark& \xmark & -- & -- & SF \\
AS2UDS0254.0 & 3.521 & [O{\sc iii}] & 2.0 & 4.2 & -- &\xmark& \xmark & -- & -- & SF \\
AS2UDS0258.1 & 2.356 & H$\alpha$ & 3.0 & 3.2 &\xmark&\xmark& \xmark & -- &\xmark& SF \\
AS2UDS0259.0 & 1.785 & H$\alpha$ & 2.0 & 3.2 &\xmark&\xmark&\xmark& -- &\xmark& SF \\
AS2UDS0262.0 & 2.339 & H$\alpha$ & 2.0 & 7.3 & -- &\xmark&\cmark &\xmark& -- & Int \\
AS2UDS0271.0 & 2.588 & H$\alpha$ & 1.0 & 6.6 &\xmark&\xmark&\xmark&\xmark&\xmark& SF \\
AS2UDS0285.0 & 1.970 & H$\alpha$ & 1.0 & 10.9 & -- &\xmark&\xmark&\xmark& -- & SF \\
AS2UDS0287.1 & 2.287 & H$\alpha$ & 1.0 & 32.4 &\cmark &\xmark& \xmark &\cmark &\cmark & AGN \\
AS2UDS0292.0 & 2.182 & H$\alpha$ & 1.0 & 8.6 &\xmark&\xmark& \xmark &\xmark&\xmark& SF \\
AS2UDS0297.0 & 2.156 & H$\alpha$ & 1.0 & 10.7 &\xmark&\xmark&\xmark&\xmark&\xmark& SF \\
AS2UDS0311.0 & 2.209 & H$\alpha$ & 2.0 & 4.1 &\xmark&\xmark&\xmark& -- &\xmark& SF \\
AS2UDS0333.0 & 1.276 & H$\alpha$ & 3.1 & 4.4 &\xmark&\xmark&\xmark& -- & -- & SF \\
AS2UDS0338.0 & 1.660 & H$\alpha$ & 2.0 & 9.2 &\xmark&\xmark& \xmark &\xmark& -- & SF \\
AS2UDS0350.0 & 2.403 & H$\alpha$ & 2.0 & 6.2 & -- &\xmark& \xmark &\xmark& -- & SF \\
AS2UDS0354.0 & 1.407 & H$\alpha$ & 1.0 & 18.0 &\cmark &\cmark &\xmark&\cmark & -- & AGN \\
AS2UDS0361.0 & 2.260 & H$\alpha$ & 2.0 & 6.7 &\xmark&\xmark& \xmark &\xmark& -- & SF \\
AS2UDS0370.0 & 2.196 & H$\alpha$ & 2.0 & 8.0 & -- &\xmark&\xmark&\xmark& -- & SF \\
AS2UDS0385.0 & 2.321 & H$\alpha$ & 1.0 & 10.3 & -- &\xmark&\xmark&\xmark& -- & SF \\
AS2UDS0400.0 & 1.239 & H$\alpha$ & 2.0 & 9.1 & -- &\xmark& \xmark &\xmark& -- & SF \\
AS2UDS0425.0 & 2.443 & H$\alpha$ & 3.0 & 4.1 & -- &\xmark& \xmark & -- & -- & SF \\
AS2UDS0428.0 & 1.627 & H$\alpha$ & 2.0 & 9.2 & -- &\xmark&\xmark&\xmark& -- & SF \\
AS2UDS0445.0 & 2.293 & H$\alpha$ & 2.0 & 6.5 &\xmark&\xmark& \xmark &\xmark& -- & SF \\
AS2UDS0485.0 & 3.676 & [O{\sc iii}] & 2.0 & 4.0 & -- &\xmark&\cmark & -- & -- & Int \\
AS2UDS0492.0 & 1.284 & H$\alpha$ & 1.1 & 7.3 &\cmark &\cmark &\xmark&\xmark& -- & AGN \\
AS2UDS0497.0 & 2.025 & H$\alpha$ & 3.0 & 4.3 &\xmark&\xmark&\xmark& -- & -- & SF \\
AS2UDS0514.0 & 1.669 & H$\alpha$ & 3.0 & 4.4 &\xmark&\xmark& \xmark & -- & -- & SF \\
AS2UDS0535.0 & 2.474 & H$\alpha$ & 3.0 & 4.2 & -- &\xmark& \xmark & -- & -- & SF \\
AS2UDS0562.0 & 2.475 & H$\alpha$ & 1.1 & 7.6 & -- &\xmark& \xmark &\xmark& -- & SF \\
AS2UDS0594.0 & 2.316 & H$\alpha$ & 2.0 & 7.5 &\xmark&\xmark&\xmark&\xmark& -- & SF \\
AS2UDS0601.0 & 1.463 & H$\alpha$ & 1.0 & 10.3 & -- &\xmark&\xmark&\xmark& -- & SF \\
AS2UDS0603.0 & 2.508 & H$\alpha$ & 1.0 & 5.5 & -- &\xmark&\cmark &\xmark& -- & Int \\
\hline\hline
\end{tabular}

\end{table*}
\vspace{0.5em}
\begin{table*}
\ContinuedFloat
\centering
\caption{Continued.}

\begin{tabular}{lcccccccccc}
\hline\hline
ID  & $z^a$ & Line & $Q$ & S/N$^a$ & X-ray$^b$ & Mid-infrared$^c$ & Radio$^c$ & FWHM$^a$ & Pt Src$^d$ & Class \\
\hline
AS2UDS0608.0 & 2.280 & H$\alpha$ & 1.0 & 9.4 & -- &\cmark &\cmark &\xmark& -- & AGN \\
AS2UDS0615.0 & 2.090 & H$\alpha$ & 2.0 & 8.8 & -- &\cmark & \xmark &\xmark& -- & Int \\
AS2UDS0621.0 & 2.289 & H$\alpha$ & 2.1 & 3.4 & -- &\xmark& \xmark & -- & -- & SF \\
AS2UDS0624.0 & 1.407 & H$\alpha$ & 2.0 & 5.3 &\cmark &\cmark &\xmark&\xmark& -- & AGN \\
AS2UDS0649.0 & 2.379 & H$\alpha$ & 2.0 & 3.4 &\xmark&\xmark&\xmark& -- & -- & SF \\
AS2UDS0688.0 & 2.329 & H$\alpha$ & 2.0 & 8.1 & -- &\xmark& \xmark &\xmark& -- & SF \\
AS2UDS0700.0 & 1.711 & H$\alpha$ & 2.0 & 3.7 &\xmark&\xmark&\xmark& -- &\xmark& SF \\
AS2UDS0703.0 & 2.338 & H$\alpha$ & 3.0 & 3.4 &\xmark&\xmark& \xmark & -- & -- & SF \\
AS2UDS0707.0 & 2.434 & H$\alpha$ & 1.0 & 24.6 & -- &\cmark &\xmark&\cmark & -- & AGN \\
GDS0005.0 & 2.309 & H$\alpha$ & 3.1 & 3.2 &\xmark& \xmark &\xmark& -- &\xmark& SF \\
GDS0009.0 & 2.578 & [O{\sc iii}] & 2.1 & 3.3 &\xmark& \xmark &\xmark& -- &\xmark& SF \\
GDS0023.0 & 1.618 & H$\alpha$ & 1.0 & 13.7 &\xmark& \xmark &\xmark&\xmark&\xmark& SF \\
GDS0031.0 & 2.036 & H$\alpha$ & 2.1 & 4.5 &\xmark& \xmark &\xmark& -- &\xmark& SF \\
GDS0033.0 & 1.615 & H$\alpha$ & 1.0 & 14.4 &\xmark& \xmark &\xmark&\xmark&\xmark& SF \\
GDS0035.0 & 1.613 & H$\alpha$ & 1.0 & 9.3 &\xmark&\xmark&\xmark&\xmark& -- & SF \\
GDS0038.0 & 2.323 & H$\alpha$ & 3.1 & 3.6 &\cmark & \xmark & \xmark & -- &\xmark& AGN \\
GDS0040.0 & 2.225 & H$\alpha$ & 1.1 & 31.9 &\xmark& \xmark &\xmark&\cmark &\cmark & AGN \\
GDS0046.0 & 1.613 & H$\alpha$ & 1.0 & 39.0 &\cmark &\xmark&\xmark&\cmark & -- & AGN \\
GDS0048.0 & 2.542 & H$\alpha$ & 1.1 & 8.9 &\xmark& \xmark &\xmark&\xmark&\xmark& SF \\
GDS0049.0 & 2.496 & H$\alpha$ & 3.0 & 3.5 &\xmark& \xmark &\xmark& -- &\xmark& SF \\
GDS0053.0 & 1.615 & H$\alpha$ & 3.0 & 5.2 &\cmark &\xmark& \xmark &\xmark& -- & AGN \\
GDS0065.0 & 1.613 & H$\alpha$ & 3.0 & 3.8 &\xmark& \xmark &\xmark& -- &\xmark& SF \\
GDS0066.0 & 0.654 & [S{\sc iii}] & 2.1 & 5.3 &\xmark&\xmark&\xmark& -- & -- & SF \\
GDS0071.0 & 2.580 & [O{\sc iii}] & 2.0 & 4.0 &\xmark&\xmark& \xmark & -- & -- & SF \\
ALESS017.1-opt & 1.539 & H$\alpha$ & 2.0 & 5.7 &\cmark &\xmark&\xmark&\xmark&\xmark& AGN \\
ALESS018.1 & 1.965 & H$\alpha$ & 2.1 & 7.6 &\xmark&\xmark&\xmark&\xmark& -- & SF \\
ALESS057.1 & 2.938 & [O{\sc iii}] & 1.1 & 4.9 &\cmark & \cmark & \xmark & -- & -- & AGN \\
AS2COS0025.1 & 2.085 & H$\alpha$ & 2.0 & 7.2 &\xmark&\xmark&\xmark&\xmark&\xmark& SF \\
AS2COS0048.1 & 1.580 & H$\alpha$ & 1.1 & 29.0 &\cmark &\cmark &\xmark&\cmark & -- & AGN \\
AS2COS0083.1 & 2.498 & H$\alpha$ & 2.1 & 4.9 &\xmark&\xmark&\xmark& -- & -- & SF \\
AS2COS0116.2 & 3.171 & [O{\sc iii}] & 2.0 & 5.5 &\cmark & \cmark &\xmark& -- & -- & AGN \\
AS2COS0275.2 & 1.633 & H$\alpha$ & 1.0 & 9.0 &\cmark &\xmark&\xmark&\xmark& -- & AGN \\
A3COS\_z12\_18 & 1.494 & H$\alpha$ & 1.0 & 39.1 &\xmark&\cmark & \xmark &\cmark & -- & AGN \\
A3COS\_z12\_79 & 1.577 & H$\alpha$ & 1.0 & 19.1 &\xmark&\xmark& \xmark &\xmark& -- & SF \\
A3COS\_zC400528 & 2.388 & H$\alpha$ & 1.1 & 8.2 &\xmark&\xmark& \xmark &\xmark& -- & SF \\
MLCOS850.0572.4 & 1.876 & H$\alpha$ & 2.1 & 4.3 &\xmark&\cmark & \xmark & -- & -- & Int \\
MLCOS850.0794.1 & 1.313 & H$\alpha$ & 2.0 & 6.8 &\xmark&\xmark& \xmark &\xmark& -- & SF \\
\hline\hline
\end{tabular}

\captionsetup{labelformat=notes}
\caption*{
\textsuperscript{a} Measured from Gaussian fits to the KAOSS spectra.
\textsuperscript{b} X-ray classifications from \citet{Uematsu_2025} for COSMOS SMGs, or based on $L_{\rm FIR}/L_X\geq 0.004$ using X-ray fluxes taken from X-UDS \citep{Kocevski_2018} and CDFS 7Ms \citep{Luo_2017} for UDS and GOODS-S/ECDFS SMGs, respectively. $L_{\rm IR}$ measured  from the \textsc{magphys} SED fit.
\textsuperscript{c}  Excess emission relative to the best-fit \textsc{magphys} SED.
\textsuperscript{d} Point-source-like morphologies are based on visual inspection of
{\it JWST}/NIRCam imaging where coverage is available.}
\end{table*}

%
%
\begin{table*}
\label{lastpage}
\begin{center}
\centering
\caption{KAOSS and archival/literature SMG metallicities and gas properties. Columns are: 1) source ID;  2) N2-based metallicity; 3) metallicity reference; 4) CO transition; 5) spectroscopic redshift measured from CO; 6) CO flux; 7) CO reference; 8) Molecular gas mass assuming $\alpha_{\rm CO}$\,$=$\,2;  9) dust mass derived either from {\sc magphys} SED fitting for the KAOSS sources or scaled from measured sub/millimetre flux densities using the relationship derived by \citet{Dudzeviciute_2020}; and 10) stellar masses from {\sc magphys} or the CO literature source.   N2 and CO references are:  KAOSS, this work;   ALMA, ALMA archive;  A19, \citet{Aravena_2019}  B21, \citet{Birkin_2021};  B15, \citet{Bolatto_2015};  B20, \citet{Boogaard_2020};  C22, \citet{Chen_2022};  DA20, \citet{DAmato_2020};  FC23, \citet{FriasCastillo_2023};  G26, \citet{Gillman_2026};  HC19, \citet{HerreraCamus19};  K17, \citet{Kakkad17};  K26, \citet{Kiyota_2026};  L25, \citet{Lee_2025};  L09, \citet{Lehnert_2009};  McK26, \citet{McKay26};  P17, \citet{Popping_2017};  R20, \citet{Riechers_2020};  S20, \citet{Shapley_2020};  T23, \citet{Tadaki_2023}.}
\renewcommand{\arraystretch}{1.3}

\begin{tabular}{lccccccccc}
\hline\hline
ID &  $\!\!\!\!\!\!$12+$\log_{10}$(O/H)$\!\!\!\!\!\!$ & N2 ref.\  & Transition & $z_{\rm CO}$ & $S_{\rm CO}\Delta v$ & CO ref.\ & $\log_{10}(M_{\rm gas})$ & $\log_{10}(M_{\rm dust})$ & $\log_{10}(M_{\ast})$ \\
 &  & & & & (Jy km s$^{-1}$) & & (M$_\odot$) & (M$_\odot$) & (M$_\odot$)  \\
 \hline
AS2UDS0012.0 & $8.75\pm0.42$ & KAOSS & CO(1--0) & 2.520 & $0.36\pm0.07$ & FC23 & $11.34\pm0.08$ & $9.45_{-0.10}^{+0.10}$ & $11.56_{-0.01}^{+0.02}$\\
AS2UDS0116.0 & $8.57\pm0.09$ & KAOSS & CO(3--2) & 2.222 & $0.70\pm0.08$ & T23 & $10.69\pm0.12$ & $9.10_{-0.08}^{+0.08}$& $11.49_{-0.02}^{+0.01}$ \\
AS2UDS0492.0 &  $8.52\pm0.23$ & KAOSS & CO(2--1) & 1.278 & $1.10\pm0.23$ & B21 & $10.71\pm0.09$ & $8.78_{-0.08}^{+0.11}$& $10.12_{-0.19}^{+0.01}$ \\
AS2UDS0562.0 &  $8.79\pm0.23$ & KAOSS & CO(3--2) & 2.472 & $0.56\pm0.29$ & B21 & $10.68\pm0.22$ & $8.85_{-0.13}^{+0.12}$ & $11.13_{-0.07}^{+0.05}$\\
GDS0005.0 &  $8.49\pm0.53$ & KAOSS & CO(3--2) & 2.309 & $0.96\pm0.15$ & McK26 & $10.86\pm0.14$ & $9.12_{-0.00}^{+0.07}$ & $10.82_{-0.02}^{+0.12}$\\
GDS0031.0 &  $<8.44$ & KAOSS & CO(4--3) & 2.035 & $0.41\pm0.08$ & McK26 & $10.17\pm0.12$ & $8.69_{-0.16}^{+0.16}$ & $11.38_{-0.05}^{+0.07}$ \\
GDS0040.0 &  $8.65\pm0.05$ & KAOSS & CO(3--2) & 2.225 & $0.77\pm0.06$ & P17 & $10.73\pm0.12$ & $8.47_{-0.07}^{+0.05}$ & $10.95_{-0.05}^{+0.06}$ \\
GDS0048.0 &  $8.62\pm0.19$ & KAOSS & CO(1--0) & 2.543 & $0.09\pm0.01$ & R20 & $10.79\pm0.08$ & $8.65_{-0.17}^{+0.14}$ & $10.01_{-0.02}^{+0.01}$\\
ALESS017.1-opt &  $8.61\pm0.30$ & KAOSS & CO(2--1) & 1.538 & $0.61\pm0.08$ & B21 & $10.61\pm0.05$ & $7.90_{-0.20}^{+0.20}$ & $11.10_{-0.05}^{+0.05}$\\
ALESS018.1 &  $8.74\pm0.23$ & KAOSS & CO(4--3) & 1.964 & $0.10\pm0.02$ & McK26 & $9.53\pm0.12$ & $9.16_{-0.09}^{+0.21}$ & $11.56_{-0.01}^{+0.02}$\\
AS2COS0048.1 &  $8.56\pm0.06$ & KAOSS & CO(2--1) & 1.581 & $1.01\pm0.13$ & K17 & $10.85\pm0.06$ & $8.60_{-0.12}^{+0.00}$ & $11.87_{-0.02}^{+0.02}$\\
AS2COS0083.1 &  $8.46\pm0.35$ & KAOSS & CO(3--2) & 2.493 & $3.10\pm0.30$ & C22 & $11.43\pm0.11$ &$9.36_{-0.03}^{+0.01}$ & $10.52_{-0.02}^{+0.11}$\\
A3COS\_zC400528 &  $8.62\pm0.21$ & KAOSS & CO(3--2) & 2.380 & $1.11\pm0.05$ & HC19 & $10.95\pm0.12$ & $8.81_{-0.27}^{+0.22}$ & $10.65_{-0.13}^{+0.13}$\\
\hline 
{\it Archive sample}\\
GDS0009.0 &  $8.72\pm0.05$ & G26 & CO(4--3) & 2.578 & $0.64\pm0.08$ & DA20 & $10.55\pm0.12$ & $8.91_{-0.09}^{+0.07}$ & $11.10_{-0.04}^{+0.02}$ \\
GDS0025.0 &  $8.65\pm0.29$ & K26 & CO(1--0) & 2.696 & $0.09\pm0.02$ & R20 & $10.79\pm0.10$ & $8.80_{-0.08}^{+0.13}$  & ... \\
GDS.52510 &  $8.81\pm0.14$ & L25 & CO(2--1) & 1.615 & $0.66\pm0.14$ & ALMA & $10.68\pm0.14$ &$8.53_{-0.13}^{+0.10}$ & ... \\
GDS.74813 &  $8.47\pm0.17$ & L25 & CO(4--3) & 2.325 & $0.33\pm0.03$ & ALMA & $10.18\pm0.12$ & $7.29_{-0.10}^{+0.08}$ & ... \\
A3G\_22281 &  $8.63\pm0.36$ & G26& CO(3--2) & 2.565 & $0.30\pm0.04$ & ALMA & $10.43\pm0.12$ &$8.78_{-0.06}^{+0.05}$ & $10.57_{-0.06}^{+0.06}$\\
A3COS\_320337 &  $8.53\pm0.10$ & G26& CO(4--3) & 3.533 & $0.25\pm0.02$ & ALMA & $10.37\pm0.09$ &$8.64_{-0.06}^{+0.05}$ & $10.71_{-0.08}^{+0.08}$ \\
A3COS\_941026 &  $8.54\pm0.38$ & G26& CO(3--2) & 2.084 & $1.19\pm0.11$ & ALMA & $10.87\pm0.12$ & $9.18_{-0.03}^{+0.03}$ & $10.98_{-0.04}^{+0.04}$ \\
COSMOS.98850 &  $8.67\pm0.44$ & L25 & CO(4--3) & 2.303 & $1.12\pm0.06$ & ALMA & $10.70\pm0.10$ &$8.28_{-0.10}^{+0.08}$ & ... \\
\hline 
{\it Literature sample}\\
UDF4 &  $8.52\pm0.10$ & K26  & CO(1--0) & 2.453 & $0.02\pm0.01$ & R20 & $10.06\pm0.18$ & $8.31_{-0.08}^{+0.16}$& $10.06_{-0.24}^{+0.24}$  \\
UDF6 &  $8.58\pm0.51$ & S20 & CO(2--1) & 1.415 & $0.89\pm0.07$ & A19& $10.70\pm0.05$ & $8.55_{-0.06}^{+0.05}$ & $10.88_{-0.04}^{+0.04}$\\
UDF11 &  $8.49\pm0.17$ & S20 & CO(6--5) & 1.997 & $1.09\pm0.22$ & B20 & $10.52\pm0.12$ & $8.20_{-0.16}^{+0.10}$ & $10.91_{-0.04}^{+0.01}$\\
UDF13 &  $8.71\pm0.10$ & K26 & CO(1--0) & 2.583 & $<0.10$ & R20 & $<10.80$ & $8.10_{-0.08}^{+0.09}$ & $10.77_{-0.02}^{+0.02}$\\
UDF16 &  $8.72\pm0.10$ & K26  & CO(2--1) & 1.317 & $0.47\pm0.04$ & A19& $10.36\pm0.05$  & $7.90_{-0.06}^{+0.07}$& $10.78_{-0.02}^{+0.02}$ \\
C13 &  $9.00\pm0.15$ & K26 & CO(2--1) & 1.038 & $0.59\pm0.07$ & A19& $10.26\pm0.06$ & $7.81_{-0.11}^{+0.09}$ & $10.47_{-0.04}^{+0.04}$\\
C14a &  $8.61\pm0.10$ & K26  & CO(1--0) & 1.997 & $0.07\pm0.02$ & R20 & $10.45\pm0.13$ & $7.60_{-0.06}^{+0.10}$ & $10.13_{-0.02}^{+0.02}$\\
ALESS034.1 &  $8.63\pm0.25$ & G26 & CO(4--3) & 4.427 & $0.44\pm0.08$ & B21 & $10.76\pm0.13$ & $9.14_{-0.12}^{+0.09}$ & $10.69_{-0.03}^{+0.03}$\\
BX610 &  $8.56\pm0.09$ & L09 & CO(1--0) & 2.210 & $0.10\pm0.01$ & B15 & $10.68\pm0.08$ & $9.09_{-1.69}^{+0.31}$ & $11.19_{-0.05}^{+0.05}$\\
\hline\hline
\end{tabular}
\renewcommand{\arraystretch}{1}
\label{tab:CO_table}
\end{center}
\end{table*}
\end{document}